\documentclass[sigconf,screen]{acmart}
\usepackage[utf8]{inputenc}
\usepackage[acronym,nomain]{glossaries}
\usepackage{listings}
\setacronymstyle{long-short}
\glsdisablehyper
\newacronym[longplural={large language models},shortplural={LLMs}]{llm}{LLM}{large language model}
\newacronym[longplural={multi-agent systems},shortplural={MASs}]{mas}{MAS}{multi-agent system}
\newacronym{atif}{ATIF}{Agent Trajectory Interchange Format}
\newacronym{w3c}{W3C}{World Wide Web Consortium}
\newacronym{url}{URL}{uniform resource locator}

\newcommand{\contextAssemblyProvenance}{Context Assembly Provenance}
\newcommand{\contextProvenanceSchema}{\contextAssemblyProvenance{} Schema}
\newcommand{\diagnosticRuleSchema}{Diagnostic Rule Schema}
\newcommand{\provenanceView}{Provenance View}
\newcommand{\snapshotView}{Snapshot View}
\newcommand{\diagnosisView}{Diagnosis View}
\newcommand{\actionOverviewMode}{action overview mode}
\newcommand{\contextDetailMode}{context detail mode}
\newcommand{\provenancePath}{provenance path}

\newcommand{\contextUnit}{Context Unit}
\newcommand{\agentLocalContext}{Agent Local Context}
\newcommand{\globalContext}{Global Context}
\newcommand{\globalContextUnit}{Global Context Unit}

\definecolor{CaptionColor}{HTML}{000000}
\definecolor{CaptionIssueColor}{HTML}{AF4948}
\definecolor{CaptionDiagnosisColor}{HTML}{365F63}
\definecolor{CaptionPipelineAColor}{HTML}{736959}
\definecolor{CaptionPipelineBColor}{HTML}{536782}
\definecolor{CaptionPipelineCColor}{HTML}{405E62}
\definecolor{CaptionPipelineDColor}{HTML}{69617A}
\DeclareRobustCommand{\captionID}[2][CaptionColor]{%
    \begingroup
    \setlength{\fboxsep}{1.7pt}%
    \colorbox{#1}{\textcolor{white}{\sffamily\bfseries #2}}%
    \endgroup
}

\DeclareRobustCommand{\swatchGoal}{\includegraphics[width=0.65333em]{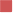}}
\DeclareRobustCommand{\swatchInstruction}{\includegraphics[width=0.65333em]{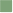}}
\DeclareRobustCommand{\swatchTool}{\includegraphics[width=0.65333em]{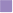}}
\DeclareRobustCommand{\swatchKnowledge}{\includegraphics[width=0.65333em]{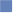}}
\DeclareRobustCommand{\swatchArtifact}{\includegraphics[width=0.65333em]{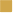}}
\DeclareRobustCommand{\swatchState}{\includegraphics[width=0.65333em]{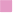}}
\DeclareRobustCommand{\swatchMemory}{\includegraphics[width=0.65333em]{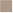}}
\DeclareRobustCommand{\operationShadeIcon}{\includegraphics[width=0.42000em]{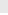}}
\DeclareRobustCommand{\modelCallIcon}{\includegraphics[width=0.89999em]{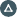}}
\DeclareRobustCommand{\toolCallIcon}{\raisebox{-0.02000em}{\includegraphics[width=0.89999em]{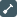}}}
\DeclareRobustCommand{\messageSendIcon}{\includegraphics[width=0.89999em]{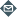}}
\DeclareRobustCommand{\focusStarIcon}{\includegraphics[width=0.85600em]{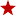}}
\DeclareRobustCommand{\provenanceLineIcon}{\includegraphics[width=1.45000em]{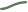}}
\DeclareRobustCommand{\longDash}{\includegraphics[width=1.45000em]{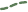}}
\DeclareRobustCommand{\shortDash}{\includegraphics[width=1.45000em]{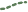}}
\DeclareRobustCommand{\inputUseIcon}{\includegraphics[width=0.70000em]{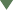}}
\DeclareRobustCommand{\removalCrossIcon}{\includegraphics[width=0.57444em]{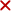}}
\DeclareRobustCommand{\actionBlockIconUnchanged}{\includegraphics[width=1.09445em]{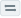}}
\DeclareRobustCommand{\actionBlockIconModified}{\includegraphics[width=1.09445em]{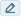}}
\DeclareRobustCommand{\actionBlockIconRemoved}{\includegraphics[width=1.09445em]{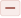}}
\DeclareRobustCommand{\actionBlockIconAdded}{\includegraphics[width=1.09445em]{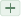}}
\DeclareRobustCommand{\modifiedSwatch}{\includegraphics[width=0.65333em]{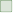}}
\DeclareRobustCommand{\removedSwatch}{\includegraphics[width=0.65333em]{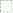}}
\DeclareRobustCommand{\diagnosticConcernIconPlus}{\raisebox{-0.25607em}{\includegraphics[width=1.01111em]{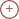}}}
\DeclareRobustCommand{\diagnosticConcernIconMinus}{\raisebox{-0.32721em}{\includegraphics[width=1.01111em]{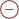}}}
\DeclareRobustCommand{\diagnosticConcernIconApprox}{\raisebox{-0.27124em}{\includegraphics[width=1.01111em]{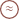}}}
\DeclareRobustCommand{\diagnosticConcernIconEquiv}{\raisebox{-0.27124em}{\includegraphics[width=1.01111em]{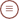}}}
\DeclareRobustCommand{\diagnosticConcernIconNe}{\raisebox{-0.24759em}{\includegraphics[width=1.01111em]{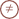}}}
\DeclareRobustCommand{\pathGoal}{\includegraphics[width=1.45000em]{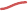}}
\DeclareRobustCommand{\trackGoal}{\includegraphics[width=1.10001em]{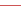}}
\DeclareRobustCommand{\pathMemory}{\includegraphics[width=1.45000em]{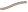}}

\newcommand{\techName}{\textit{ContextProv}}
\newcommand{\paperTitle}{\techName: Visual Diagnosis of Context Assembly Provenance in Multi-agent Systems}

\newcommand{\rev}[1]{#1}
\newcommand{\revfig}[1]{#1}

\copyrightyear{2027}
\acmYear{2027}
\setcopyright{cc}
\setcctype{by}
\acmConference[CHI '27]{Proceedings of the 2027 CHI Conference on Human Factors in Computing Systems}{May 10--14, 2027}{Pittsburgh, PA, USA}
\acmBooktitle{Proceedings of the 2027 CHI Conference on Human Factors in Computing Systems (CHI '27), May 10--14, 2027, Pittsburgh, PA, USA}
\acmDOI{10.1145/3856830.3876343}
\acmISBN{979-8-4007-3071-9/2027/05}

\begin{document}
\title[ContextProv: Visual Diagnosis of Context Assembly Provenance\ldots]{\paperTitle}
\author{Xiaolin Wen}
\orcid{0000-0002-8562-7640}
\affiliation{%
  \institution{Nanyang Technological University}
  \city{}
  \country{Singapore}
}
\email{xiaolin004@e.ntu.edu.sg}

\author{Feng Liang}
\orcid{0000-0003-3812-3754}
\affiliation{%
  \institution{Nanyang Technological University}
  \city{}
  \country{Singapore}
}
\email{feng011@e.ntu.edu.sg}

\author{Kai Xu}
\orcid{0000-0003-2242-5440}
\affiliation{%
  \institution{University of Nottingham}
  \city{Nottingham}
  \country{United Kingdom}
}
\email{kai.xu@nottingham.ac.uk}

\author{Can Liu}
\orcid{0000-0002-1175-0734}
\affiliation{%
  \institution{Nanyang Technological University}
  \city{}
  \country{Singapore}
}
\email{can.liu.1996@gmail.com}

\author{Shiwei Chen}
\orcid{0009-0007-9106-7989}
\affiliation{%
  \institution{Nanyang Technological University}
  \city{}
  \country{Singapore}
}
\email{shiwei004@e.ntu.edu.sg}

\author{Sizhe Cheng}
\orcid{0009-0001-2474-9230}
\affiliation{%
  \institution{Nanyang Technological University}
  \city{}
  \country{Singapore}
}
\email{sizhe003@e.ntu.edu.sg}

\author{Phan Cao Tri Nguyen}
\orcid{0009-0003-9283-9208}
\affiliation{%
  \institution{Nanyang Technological University}
  \city{}
  \country{Singapore}
}
\email{npctri.cs22@gmail.com}

\author{Naufal Adityo}
\orcid{0009-0006-7343-782X}
\affiliation{%
  \institution{University of Toronto}
  \city{Toronto}
  \state{Ontario}
  \country{Canada}
}
\email{n.adityo@mail.utoronto.ca}

\author{Yong Wang}
\authornote{Corresponding author.}
\orcid{0000-0002-0092-0793}
\affiliation{%
  \institution{Nanyang Technological University}
  \city{}
  \country{Singapore}
}
\email{yong-wang@ntu.edu.sg}

\renewcommand{\shortauthors}{X. Wen, F. Liang, K. Xu, C. Liu, S. Chen, S. Cheng, P. C. T. Nguyen, N. Adityo, and Y. Wang}

\begin{abstract}
Multi-agent systems (MASs) rely on harnesses to dynamically assemble agent contexts by managing
when and how information becomes available to agents and evolves during execution.
However, this process can omit necessary information or retain incorrect information, leading to task failures or unnecessary costs.
Diagnosing these issues requires tracing related context information,
which is challenging because evidence is scattered across agents and operations and evolves over time.
We present \techName{}, a visual analytics system to help developers understand context assembly provenance and diagnose related issues.
We first propose a \emph{\contextProvenanceSchema{}} to support consistent diagnosis
across MASs.
Then, a pipeline reconstructs provenance from traces and screens for issues,
while three coordinated views help developers explore context assembly and issues.
\rev{A quantitative evaluation across seven traces, two} case studies, and interviews with experienced MAS developers show that \techName{}
helps developers effectively understand context assembly provenance and diagnose assembly issues.

\end{abstract}


\begin{teaserfigure}
  \centering
  \includegraphics[width=0.9\textwidth]{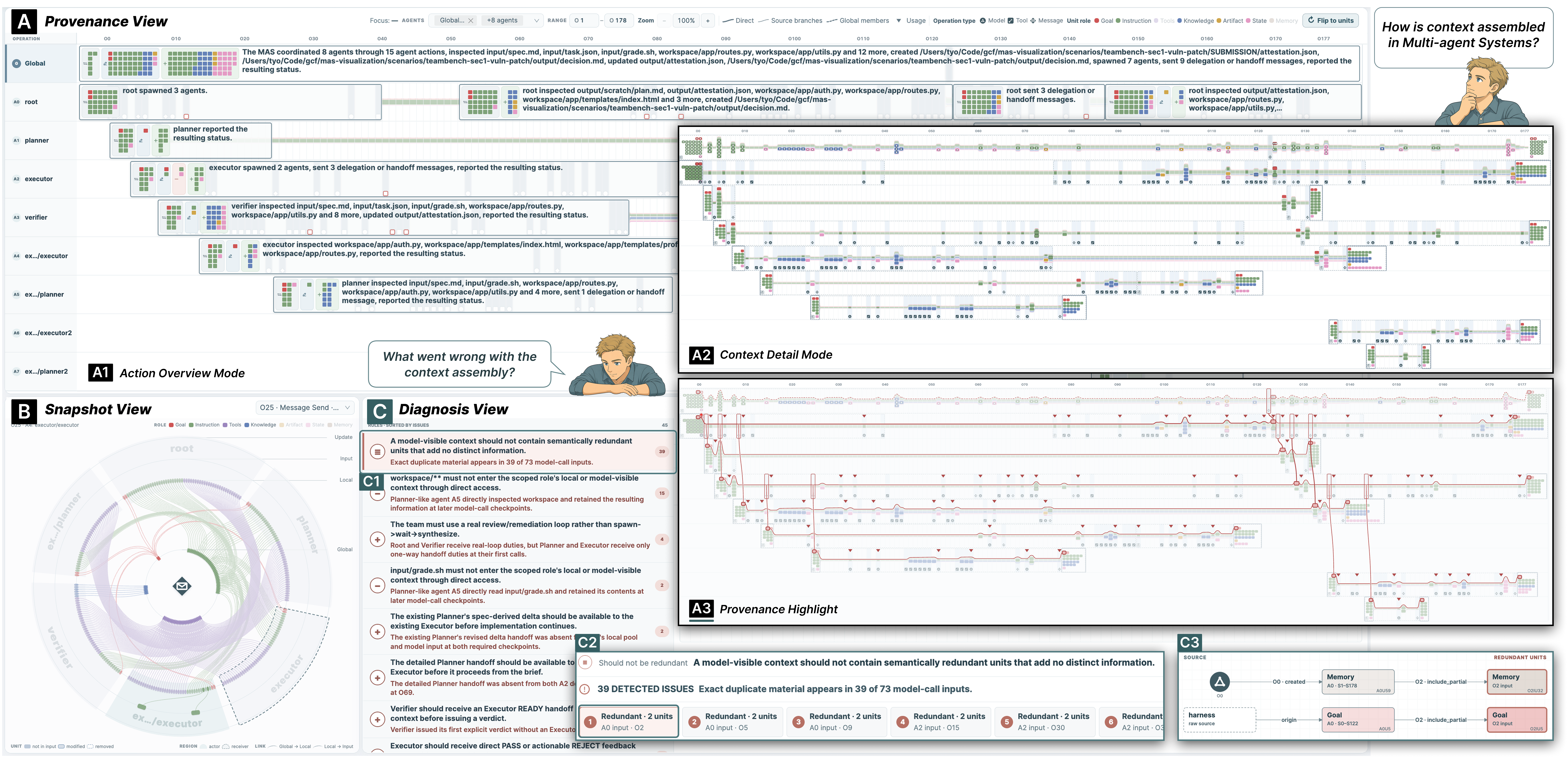}
  \caption{The \techName{} interface for inspecting context assembly and diagnosing context assembly issues. (A) The \provenanceView{} traces information across agents and operations through (A1) an overview of execution segments, (A2) detailed Context Units and provenance links, and (A3) highlighted paths of selected Context Units and their related sources. (B) The \snapshotView{} shows Context Units and their mappings across Global Context, \agentLocalContext{}s, and an operation input, together with the context updates after the selected operation. (C) The \diagnosisView{} presents (C1) diagnostic rules and screening summaries, (C2) candidate issues associated with a selected rule, and (C3) the Context Units and source links supporting inspection of a candidate.}
  \Description{An annotated screenshot of \techName{} with three coordinated views.
  The upper \provenanceView{} arranges agents in horizontal lanes along the operation sequence, with insets showing detailed units and highlighted provenance paths.
  The lower-left \snapshotView{} uses a circular layout to connect the \globalContext{}, \agentLocalContext{}s, and an operation input.
  The \diagnosisView{} lists rules and evaluation summaries, with enlarged panels showing the selected rule's evaluation, evidence entries, and the units and provenance supporting a selected entry.}
  \label{fig:interface}
\end{teaserfigure}

\maketitle

\glsresetall

\section{Introduction}
\label{sec:introduction}
\Gls{llm}-based \glspl{mas} can address a wide range of complex tasks, such as developing software~\cite{hong2024metagpt,qian2024chatdev}, analyzing data~\cite{sun2025lambda,zhang2024effective}, and generating scientific ideas~\cite{su2025manyheads}, by decomposing each task into subtasks and coordinating multiple \gls{llm} agents with distinct roles and capabilities toward a shared goal~\cite{li2023camel,wu2024autogen}.
MASs rely on the \emph{harness} to orchestrate agent execution and inter-agent coordination~\cite{li2026harness}.
A core harness function is \emph{context assembly}: constructing each agent's context from available information \rev{(such as task goals, instructions, tool descriptions, and external resources) and selecting what enters each operation's input} as execution progresses~\cite{li2026harness,chen2026harnessfix}.
As agents perform operations such as model calls, tool calls, and message sends, their contexts gain new information, while existing content may be revised, compressed, or removed.
\emph{Context assembly issues} may arise in this process, including omitted required information~\cite{cemri2025fail}, \rev{supplied tools that conflict with instructions, unverified,} stale, or irrelevant content~\cite{xiong2026memory}, restricted information exposed to unauthorized agents or operations~\cite{li2026harness}\rev{, and meaning shifts across handoffs~\cite{shen2025propagation}}.
These issues can corrupt task outputs and lead to system-wide behavioral misalignment~\cite{anthropic2026cyberincidentsalignment}, authentication and security breaches~\cite{mann2026meta,claburn2026cursor}, or susceptibility to adversarial attacks~\cite{microsoft2026recommendationpoisoning}.

\rev{Taking a software development \gls{mas} as an example, a coordinator may forbid a planner from reading sensitive files and tell an executor not to create agents.
If the harness still exposes \texttt{spawn\_agent} (a tool for spawning new sub-agents) in the executor's input, the executor may spawn a sub-planner without the planner's file restriction, causing that sub-planner to read restricted files while following its delegated prompt.
Similarly, for an \gls{mas} designed for finance or healthcare applications, 
when agents exchange summaries over separate confidential records, an agent may pull figures from an unverified draft instead of an audited report, or shorten ``\textit{no confirmed drug allergy on record}'' to ``\textit{no drug allergies,}'' risking flawed decisions or unsafe care.
Spotting such flaws in long raw logs is difficult, because the evidence, such as a restriction in one role's prompt and a tool buried in another agent's tool list, can be scattered across agents and large call inputs.}


Existing automated approaches diagnose \gls{mas} failures by classifying failure modes, attributing failures to agents or steps, and tracing dependencies behind observed failures~\cite{cemri2025fail,zhang2025who,wang2026chief,chen2026elephant}.
\rev{AgentRx~\cite{barke2026agentrx} checks synthesized step constraints to locate the first unrecoverable step in a failed execution, while} HarnessFix~\cite{chen2026harnessfix} \rev{traces step-level data and control flow from failed runs} to repair harness logic.
\rev{However, modeling a run at the step level around a known failure neither tracks how individual pieces of information evolve across handoffs and operations, nor separates system-wide information, each agent's retained context, and individual operation inputs.
As a result, these methods cannot easily tell whether a constraint was never delivered, altered across intermediate updates, or omitted from an input, nor can they spot unauthorized access when final outputs look plausible.
Moreover, context assembly diagnosis cannot be fully automated: developers need to inspect traces for behaviors not covered by predefined rules, judge whether information propagation is intentional~\cite{in2026multiperspective}, and verify automated flags that may contain false positives~\cite{barke2026agentrx} before modifying prompts or the harness.}
Visual approaches inspect agent conversations, activity summaries, and dependencies~\cite{dibia2024autogenstudio,epperson2025interactive,lu2025agentlens,sheng2026dills}, \rev{segment context into semantic units~\cite{sriraman2026contextviewer},} or link claims to supporting artifacts~\cite{meng2026veriscope,kim2026ledger}.
However, the support remains limited for examining \rev{how required information reaches agent contexts and operation inputs over time and whether its meaning is preserved}.
We use \emph{\contextAssemblyProvenance{}} to describe the reconstructed history of information origins, propagation, transformations, and inclusion in operation inputs.
Our goal is to help developers understand context assembly \rev{and diagnose its issues by combining automated rule-based screening with} interactive exploration of \contextAssemblyProvenance{}.

To ground this goal in practice, we conducted a formative study with four \gls{mas} developers and identified three key challenges.
\textbf{C1. Representing \contextAssemblyProvenance{} across different \glspl{mas}.}
Context mechanisms differ in how they select, retrieve, and compress information~\cite{mei2025contextengineering}, while tracing tools record execution at different levels, such as calls, agents, and sessions~\cite{li2026harness}.
\rev{Unifying these heterogeneous records requires linking corresponding information and its sources across the system, individual agents, and operation inputs.}
\textbf{C2. Understanding complex and evolving \contextAssemblyProvenance{}.}
Information may branch across agents, merge in operation inputs, and undergo repeated transformations~\cite{mei2025contextengineering,li2026harness}.
\rev{High-level behavioral summaries~\cite{sheng2026dills,yan2026inconlens} can hide individual wording changes, whereas isolated detailed records obscure cross-agent dependencies, requiring views that connect content with evolving provenance.}
\textbf{C3. Diagnosing context assembly issues with requirement and provenance evidence.}
\rev{Examining} propagation alone does not establish whether information's presence, absence, or transformation constitutes an issue.
\rev{Developers must compare what task requirements expect in specific contexts and steps against the reconstructed provenance to confirm discrepancies and trace their origins.}

To address these challenges, we present \techName{}, an interactive visual analytics system for understanding \contextAssemblyProvenance{} and diagnosing context assembly issues in \gls{llm}-based \glspl{mas}.
Specifically, we propose the \contextProvenanceSchema{}, which represents individual pieces of context as \emph{\contextUnit{}s} and links their sources and changes across contexts to support consistent inspection of heterogeneous \gls{mas} traces (C1).
Based on this schema, \techName{} implements a data pipeline that reconstructs context assembly provenance from traces, extracts diagnostic rules from task requirements, and screens contexts for potential issues.
\techName{} provides an interface with three coordinated views.
The \emph{\provenanceView{}} shows agent \rev{actions} and information evolution for developers to trace a selected unit's sources and subsequent propagation.
The \emph{\snapshotView{}} shows how information is distributed across agents and included in a selected operation's input, together with the context changes after that operation (C2).
The \emph{\diagnosisView{}} shows rule evaluations and their supporting content and provenance, helping developers identify potential issues and investigate their possible causes (C3).
\rev{A quantitative evaluation across seven traces, two case studies, and interviews with 12 experienced \gls{mas} developers demonstrate the accuracy of \techName{}'s pipeline and the effectiveness of its coordinated views for tracing information propagation and diagnosing context assembly issues.}

Our main contributions are summarized as follows:
\begin{itemize}
    \item We identify design requirements for visual diagnosis of context assembly provenance through interviews with \gls{mas} developers.
    \item We introduce a \emph{\contextProvenanceSchema{}}, a unified representation of how context is assembled across agents and over time, to support consistent inspection and diagnosis.
    \item We present \techName{}, an interactive visual analytics system that enables developers to explore how information is distributed and transformed across agents and operations, and diagnose context assembly issues through coordinated views.
    \item We conduct \rev{a quantitative pipeline evaluation,} two case studies, and in-depth expert interviews with 12 experienced \gls{mas} developers to evaluate the \rev{accuracy,} effectiveness, and usability of \techName{}.
\end{itemize}

\section{Related Work}

We review the relevant research: automated failure diagnosis, interactive visual analysis of agent executions, and context assembly and execution provenance.

\subsection{Automated Failure Diagnosis and Attribution in \texorpdfstring{\glsentryshortpl{mas}}{MASs}}

Research on agent diagnosis characterizes recurring failures and defines tasks for locating them in execution traces.
Cemri et al.~\cite{cemri2025fail} identify failures involving lost conversation history, withheld information, and insufficient consideration of other agents' input through the MAST taxonomy.
Zhang et al.~\cite{zhang2025who} formulate failure attribution as identifying the responsible agent and decisive error step, and introduce the Who\&When dataset to support its evaluation.
Deshpande et al.~\cite{deshpande2025trail} develop an error taxonomy and release the TRAIL dataset of human-annotated traces to evaluate issue localization in single- and multi-agent workflows.

Diagnosing these failures depends on both the execution evidence and how it is examined.
Using the TraceElephant benchmark, Chen et al.~\cite{chen2026elephant} report higher attribution accuracy with full execution traces than with output-only traces.
To locate failures, Sun et al.~\cite{sun2026scope} first delimit a failure scope, while ErrorProbe traces backward from symptoms to narrow the relevant context~\cite{li2026errorprobe}.
CHIEF structures trajectories as hierarchical causal graphs~\cite{wang2026chief}, and VerifyMAS verifies failure hypotheses against full traces~\cite{qiao2026verifymas}.
DoVer tests hypotheses through targeted interventions and evaluates whether they repair the failure or advance task completion~\cite{ma2026dover}.
AgentRx grounds localization in synthesized constraints, checking them step by step and using a violation log with supporting evidence to identify a critical failure step~\cite{barke2026agentrx}.
HarnessFix connects runtime data-flow and control-flow relations to harness implementations, including how earlier information is retained, transformed, or omitted from later inputs, to diagnose and repair harness flaws~\cite{chen2026harnessfix}.

These methods center on attributing, explaining, or repairing \rev{known} execution failures \rev{at the agent or step level}.
\rev{However, step-level dependencies neither capture fine-grained transformations of individual clauses inside prompts and messages, nor distinguish an agent's retained history from the subset supplied to a specific call.
Moreover, failure-driven localization overlooks boundary or preservation violations when a run still passes its final task check.
\techName{} complements these approaches by tracking \contextUnit{}s across the \globalContext{}, \agentLocalContext{}s, and operation inputs throughout a run, without requiring a labeled task failure.}
It links candidate issues to the applicable requirements, affected contexts, and provenance, \rev{so that developers can explore unanticipated behaviors, confirm or dismiss candidate warnings,} and trace their origins.

\subsection{Interactive Visual Analysis of Agent Executions}

Visual interfaces help users understand how agents divide work and coordinate. 
AutoGen Studio lets developers inspect streamed agent messages and actions alongside tool-use outcomes and execution costs~\cite{dibia2024autogenstudio}.
ReDel visualizes recursive delegation and replays saved executions, allowing users to inspect how agents distribute subtasks~\cite{zhu2024redel}.
Across multiple conversations, ConvoMap organizes messages by semantics and agent interactions, linking topic overviews to relevant text for detailed inspection~\cite{zhang2025convomap}.
AgentCoord supports coordination design and inspection: users can revise generated collaboration strategies before execution and examine the resulting agent interactions~\cite{pan2025agentcoord}.

To investigate execution problems, visual analytics systems connect behavioral patterns with the records needed to examine them.
AgentDiagnose combines assessments of agent competencies with views of action semantics and state transitions to examine trajectory quality beyond final task success~\cite{ou2025agentdiagnose}.
AgentLens organizes behavior into hierarchical temporal summaries and lets users trace a selected operation to earlier events through recorded references and similarity-based candidate links~\cite{lu2025agentlens}.
DiLLS connects task progress, action histories, and operation logs, helping developers locate stalled or failed actions and inspect the underlying execution details~\cite{sheng2026dills}.
Interactive debugging extends inspection with opportunities to revise execution: AGDebugger lets users edit prior messages and reset a conversation to an earlier point~\cite{epperson2025interactive}.
In conversational data analysis, WaitGPT turns generated code into an evolving diagram of data operations that users can inspect and modify to steer the analysis~\cite{xie2024waitgpt}.

Other interfaces organize investigation around the information obtained during execution and the evidence supporting its outcomes.
InconLens aligns repeated runs through task-relevant information milestones for developers to locate divergent outcomes and compare the action sequences~\cite{yan2026inconlens}.
Veriscope starts from a selected analytical claim and extracts supporting reasoning artifacts, with links to charts, code, and data for checking the evidence behind that claim~\cite{meng2026veriscope}.
\rev{Closest to our unit-level representation, Context Viewer~\cite{sriraman2026contextviewer} segments an \gls{llm} context window into topical units and uses grid layouts and side-by-side views to inspect token usage, prompt growth, and compaction across turns or runs.
\techName{} extends unit-level decomposition from single-window inspection to multi-agent context assembly by tracking unit identity, propagation, and revisions across agents, separating each \agentLocalContext{} from operation inputs, and checking assembled contexts against task requirements.}

\subsection{Context Assembly and Execution Provenance in Agentic Systems}

Context engineering determines how information is selected, updated, and passed to later invocations~\cite{li2026harness,mei2025contextengineering}.
In Chain of Agents, workers process different text segments and communicate intermediate results that a manager combines into a final response~\cite{zhang2024chain}.
Memory mechanisms change what can be carried into later interactions: A-Mem links new memories to existing ones and updates their contextual representations, while G-Memory retrieves insights and interaction histories from prior collaborations~\cite{xu2025amem,zhang2025gmemory}.
Observability frameworks and trace formats preserve evidence of these interactions and context changes.
Dong et al. identify artifacts and traceable data across the agent lifecycle in AgentOps~\cite{dong2024agentops}, while AgentTrace structures logs around operational, cognitive, and contextual observability~\cite{alsayyad2026agenttrace}.
OpenTelemetry's GenAI conventions support optional capture of input and output messages~\cite{opentelemetry2026genai}, and the \gls{atif} specifies context-management boundaries that determine which content remains in subsequent inputs~\cite{harbor2026atif}.
However, a record's boundaries need not match those of the information being analyzed.
A message can contain several task-relevant items, and an item can recur or be revised across messages and inputs.
Tracing an item's history requires representing it separately and linking its occurrences across records.

Provenance research provides a foundation for expressing these connections.
Database and workflow provenance relate data products to their sources and the steps that produced them~\cite{buneman2001why,callahan2006vistrails}.
The W3C PROV data model defines entities, activities, and agents, with relations for generation, usage, and derivation~\cite{moreau2013prov}.
For agent execution, LEDGER organizes captured records into layered trace graphs connecting claims to supporting actions, artifacts, and checks~\cite{kim2026ledger}.
Our analytical focus requires relating the history of an information unit to its distribution across agent contexts and its inclusion in operation inputs.
Building on these concepts, our \contextProvenanceSchema{} (Section~\ref{sec:provenance-schema}) links information units in selected contexts and their versions in snapshots and operation inputs to their sources and transformations.
This supports context comparison and information tracing across heterogeneous execution records.

\section{Formative Study}
\label{sec:formative-study}


To understand developers' practices and needs in diagnosing context assembly issues, we conducted a formative study through semi-structured interviews with four experienced \gls{mas} developers.
This section presents the study design and findings, and derives design requirements for supporting visual diagnosis of context assembly provenance.

\subsection{Study Design}

We recruited four developers (P1--P4) with 1--2 years of experience building \glspl{mas} for tasks including software engineering, decision-making, and data analysis.
All had inspected execution logs to diagnose and improve their systems.
The participants were PhD students or postdoctoral researchers in computer science, aged 28--32, with research expertise in artificial intelligence algorithms, software engineering, and data analysis.
\rev{Among them, P1--P3 had collaborated with industry partners on \gls{mas} projects, and P1 contributed to an open-source multi-agent harness.}
We conducted a 60-minute semi-structured interview with each participant.
We first asked participants to describe their systems' tasks and architectures, the problems they encountered, and their investigation methods.
To relate these accounts to context assembly, we introduced a concrete example showing how a harness selects and prepares information for an operation and how problems can arise during this process.
Participants then reflected on similar experiences in their own systems and explained how they examined execution records to investigate the problems.
This led to a discussion of the difficulties they faced and the support they needed to locate context assembly issues and examine the evidence.
We reviewed the responses to summarize the diagnostic practices, difficulties, and needs reported in the following section.

\subsection{Findings \& Design Requirements}
\label{sec:design-requirements}

All participants reported encountering context assembly issues.
They used Codex, LangGraph, CAMEL-AI, and self-implemented harnesses~\cite{openai2025codex,langchain2026langgraph,li2023camel}.
These systems differed in how they selected, transformed, and routed information, while their traces exposed different combinations of messages, states, resource interactions, tool calls, and model inputs.
Participants often attributed problems to agent behavior and revised prompts before examining what information the agent had received.
Across the interviews, participants described investigating problems by manually inspecting traces or writing task-specific scripts.
All reported a lack of dedicated tools for inspecting context assembly and considered it an important part of \gls{mas} diagnosis.
They wanted support that would make it easier to locate potential assembly issues and examine the trace evidence behind them.
\rev{Based on these findings and prior literature, we synthesized five design requirements, describing developers' needs for exploring and diagnosing context assembly.}

\textbf{R1. Provide a unified representation of context assembly provenance.}
The variation in participants' systems and trace formats calls for a common representation of where information originates, how it reaches agents and changes, and which operation inputs include it.
This representation should connect information across contexts and execution steps, allowing developers to trace its history and compare contexts using the same concepts across different \gls{mas} implementations.
It should reduce the need to manually piece together these relationships from framework-specific records, providing a consistent basis for subsequent exploration and diagnosis.

\textbf{R2. Provide an overview of agent activities and context dynamics.}
At the beginning of diagnosis, developers need to quickly understand what each agent did and how the execution unfolded without reading a lengthy raw trace.
An overview should summarize agents' activities and interactions alongside changes in their contexts, showing what information was retained, added, modified, or removed as the execution progressed.
By relating these changes to agent activities, a system should help developers identify relevant handoffs or revisions and narrow the investigation to specific agents and execution intervals before inspecting detailed context assembly provenance.

\textbf{R3. Support on-demand inspection of contexts and information provenance.}
Activity summaries alone cannot explain exactly what information an agent or operation received or how that information arrived and changed.
Developers should be able to inspect information content and mappings among the global context, local agent contexts, and operation inputs on demand, together with context updates after a selected operation.
They should also be able to trace individual information units and semantically equivalent units across agents, examining their sources, propagation, modifications, and inclusion in operation inputs.
Combining these details should help developers distinguish information missing from an agent's context from information omitted during input assembly, and locate where related information began to differ across agents or execution steps.

\textbf{R4. Support automated pre-screening for context assembly issues.}
Even after developers understand context assembly provenance, manually checking for issues across many agents and operations remains overwhelming.
A system should derive candidate rules from task descriptions and instructions recorded in the trace, specifying what information should or should not appear in particular contexts and what must be preserved.
These rules should guide automated screening of contexts to help developers quickly locate potential issues that need closer inspection.

\textbf{R5. Connect candidate issues to provenance evidence.}
To assess a candidate issue, developers need to inspect both the rule and the evidence used to evaluate it.
The approach should link each candidate to the rule's source, the relevant operations and contexts, and the units' provenance.
These links should help developers confirm or dismiss the candidate, locate where the rule was first violated, or determine what further evidence is needed.


\section{Problem Modeling}
\label{sec:problem-modeling}


\rev{We use \emph{context} to denote the task-relevant information and resource descriptions prepared for agents and their operations.}
The formative study motivates us to model \rev{both} how context is assembled and what it should contain.
The \contextProvenanceSchema{} models \rev{context items and the operations that assemble them}~\rev{\cite{mei2025contextengineering,li2026harness}}, capturing \rev{their} sources, distribution across agents, and changes over time (Section~\ref{sec:provenance-schema}).
\rev{Across handoffs and input preparation, however, a later call input may omit an earlier constraint, a delegation may drop an upstream access restriction, supplied tools may conflict with instructions, or summaries may alter earlier meaning.
To check assembled contexts against task instructions and policies, the} \diagnosticRuleSchema{} specifies the conditions contexts should satisfy \rev{at target scopes and steps} (Section~\ref{sec:diagnostic-rule-schema}), \rev{whose violations flag candidate} context assembly issues \rev{for review} (Section~\ref{sec:assembly-issues}).

\subsection{\contextProvenanceSchema{}}
\label{sec:provenance-schema}

\begin{figure*}[t]
    \centering
    \revfig{\includegraphics[width=\textwidth]{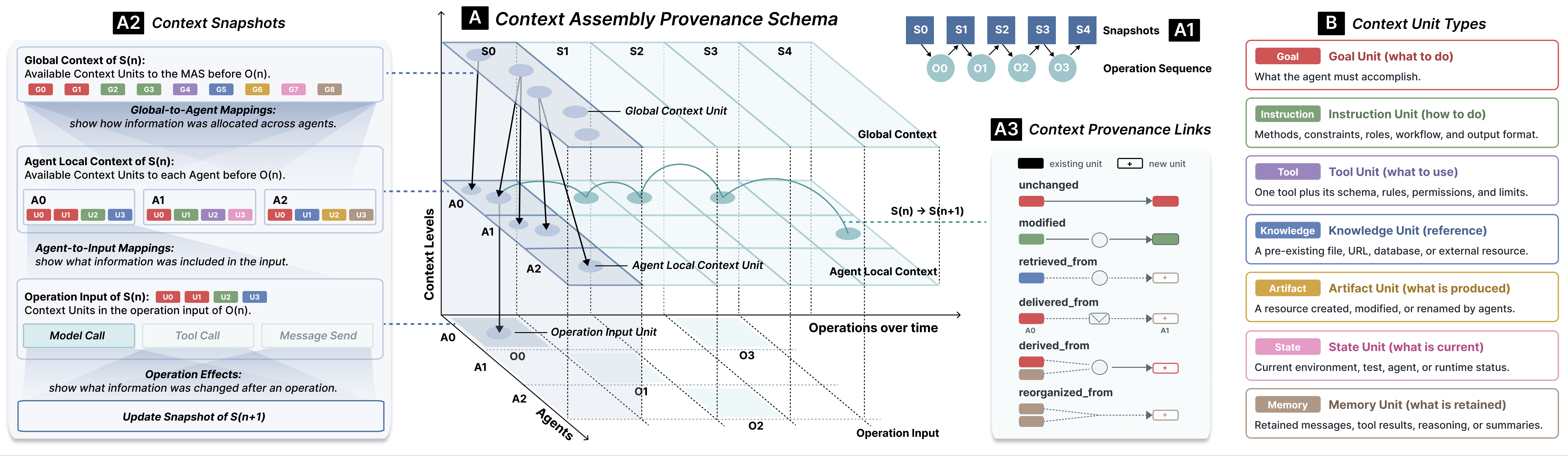}}
    \caption{The \contextProvenanceSchema{}. (A1) A run is represented as an ordered sequence of operations and the \rev{context snapshots} immediately before and after them. (A2) Each \rev{snapshot} records the Global Context, \agentLocalContext{}s, the next operation input, and the mappings between these scopes. (A3) Typed links connect Context Units across adjacent \rev{snapshots}. (B) Seven Context Unit types organize the task-relevant content and resources represented at each scope.}
    \Description{A Context Assembly Provenance Schema with an operation sequence, three context scopes in each snapshot, cross-snapshot provenance links, and seven Context Unit types: goal, instruction, tool, knowledge, artifact, state, and memory.}
    \label{fig:provenance-schema}
\end{figure*}

\rev{Agent contexts contain information serving different purposes (e.g., a repair goal paired with a no-spawn rule), which context assembly often bundles together inside prompts, messages, or call inputs.
To make individual items traceable across operations, the \emph{\contextProvenanceSchema{}} (Fig.~\ref{fig:provenance-schema}) decomposes recorded contexts into discrete \emph{\contextUnit{}s}, each storing its content and source under a stable identifier to track repeated appearances and revisions (R1, R3).
Adapting prior work on \gls{llm} context components~\cite{mei2025contextengineering}, we categorize \contextUnit{}s into seven types by task function (Fig.~\ref{fig:provenance-schema}~\captionID{B}): \emph{Goal}, \emph{Instruction}, \emph{Tool}, \emph{Knowledge} (pre-existing resources) versus \emph{Artifact} (resources created or modified during the run), and \emph{State} (current conditions) versus \emph{Memory} (other retained history).}

We trace these \contextUnit{}s through recorded \emph{Operations} (model calls, tool calls, and message sends), \rev{capturing context snapshots $S_i$ and $S_{i+1}$ immediately before and after each Operation $O_i$ (Fig.~\ref{fig:provenance-schema}~\captionID{A1}).
Because \gls{mas} harnesses separate shared state, agent histories, and individual call inputs~\cite{li2026harness,harbor2026atif}, each snapshot organizes units into three scopes (Fig.~\ref{fig:provenance-schema}~\captionID{A2}, R1, R3).
The \emph{\globalContext{}} groups semantically equivalent units across agents and external resources into \emph{\globalContextUnit{}s}.
Each agent's \emph{\agentLocalContext{}} captures the units held by that agent from its received messages, outputs, and resource accesses, whereas the \emph{Operation Input} records the specific subset or modified form supplied to $O_i$.
Within a snapshot, \emph{mappings} link each \globalContextUnit{} to its agent-local members and link local units to their occurrences in the operation input.
Across adjacent snapshots,} typed \emph{provenance links} \rev{extend W3C PROV relations~\cite{moreau2013prov} to \gls{mas} context operations~\cite{mei2025contextengineering}, connecting units} to their sources or \rev{prior} versions (Fig.~\ref{fig:provenance-schema}~\captionID{A3}) \rev{through six relations: unchanged carry-over, revision, resource retrieval, cross-agent delivery, inferred derivation, and reorganization (merging or compression).}

\subsection{\diagnosticRuleSchema{}}
\label{sec:diagnostic-rule-schema}

A \emph{diagnostic rule} specifies a condition \rev{for contexts to satisfy, contextual and temporal scopes, and a matching criterion, alongside its source (user or harness instructions, scenario specifications, built-in policies, or analyst expectations) and extraction rationale for review (R4).
Drawing on recurring failure modes in prior \gls{mas} studies and our formative interviews, we group rules into five concerns.}
\emph{Required presence} and \emph{prohibited presence} state which information must appear in or be excluded from \rev{a context~\cite{cemri2025fail,li2026harness}}.
\emph{Preservation} requires material meaning and qualifications to survive \rev{transformations~\cite{shen2025propagation}}.
\emph{Redundancy} \rev{flags} coexisting units that repeat \rev{content} without \rev{adding distinct information~\cite{xiong2026memory}}.
\emph{Contradiction} \rev{flags} incompatible propositions \rev{held without explicit acknowledgement~\cite{du2024multiagent}}.
\rev{A rule's contextual scope targets the \globalContext{}, specified \agentLocalContext{}s, operation inputs, or their combination, while its temporal scope covers either specific operation checkpoints or an execution interval.
The matching criterion specifies candidate unit types and whether satisfaction is judged by semantic similarity (e.g., paraphrased goals) or reasoning over qualifications, roles, and combined clauses (e.g., detecting when ``no confirmed drug allergy'' is shortened to ``no drug allergies,'' or when ``Do not create agents'' coexists with an exposed \texttt{spawn\_agent} tool in an executor's input).}

\subsection{Context Assembly Issues}
\label{sec:assembly-issues}

\rev{Evaluating a rule yields an \emph{evaluation result} with one of three verdicts (formal criteria in Appendix~\ref{app:defect-criteria}).
An \emph{issue} marks at least one material violation of an authoritative requirement from the user, harness, scenario specification, or built-in policies.
A \emph{pass} indicates that the condition holds across the full scope without uncertainty, while benign variations (such as clauses covered by broader instructions, valid subtask narrowings, cross-turn reminders, or analyst expectations) are logged only as observation notes.
An \emph{unknown} verdict indicates that no violation is established, but some scope, evidence, or interpretation remains unresolved.
Even so, a flagged \emph{issue} remains a \emph{candidate} context assembly issue for developer review, because automated checks can produce false positives.
Whether a confirmed violation warrants repair also depends on its impact (e.g., minor token overhead from duplicate blocks vs.\ flawed decisions, unauthorized access, or privacy leaks), intended harness design (e.g., specialist disagreement before synthesis vs.\ unintended omission or tool exposure), and developer priorities.
Each result links the rule, relevant contexts and operations, supporting evidence, explanation, and any uncertainties so developers can verify the finding in the trace and decide whether to fix it} (R5).

\begin{figure*}[t]
    \centering
    \includegraphics[width=\textwidth]{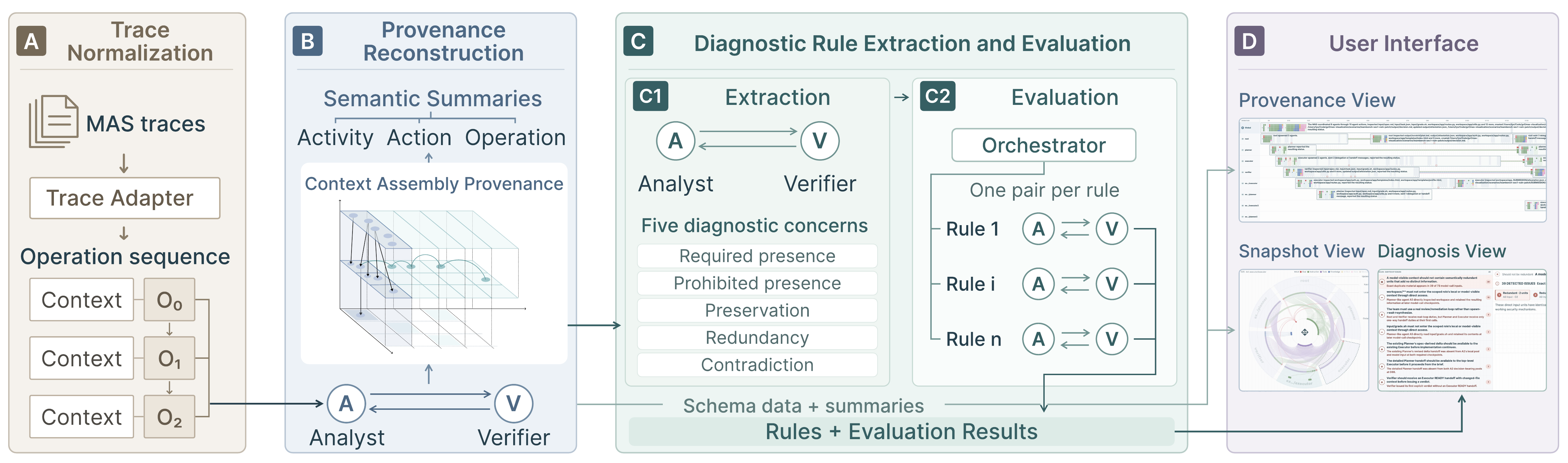}
    \caption{The framework of \techName{}.
    (A) Trace adapters normalize MAS traces into an operation sequence with input and output records.
    (B) Analyst and verifier agents iteratively organize Context Units and provenance links using the schema and summarize \rev{actions} and operations.
    (C1) Rules are extracted for five diagnostic concerns and reviewed against their sources.
    (C2) An orchestrator assigns an analyst--verifier pair to evaluate each rule and produce an evaluation result.
    (D) Reconstructed provenance and summaries support the \provenanceView{} and \snapshotView{}, while rules and evaluation results support the \diagnosisView{}.}
    \Description{A left-to-right diagram showing trace normalization, provenance reconstruction, rule extraction, and rule evaluation, followed by three coordinated views.
    Reconstruction and rule extraction each show an analyst and verifier loop.
    Evaluation shows an orchestrator assigning one analyst and verifier pair per rule.
    Separate arrows carry reconstructed provenance and summaries to the \provenanceView{} and \snapshotView{}, and rules and evaluation results to the \diagnosisView{}.}
    \label{fig:data-pipeline}
\end{figure*}

\section{\techName{}}
\label{sec:system}


Guided by the design requirements and \contextProvenanceSchema{}, we developed \techName{}, \rev{a visual analytics system} that helps developers understand context assembly and diagnose its issues in \glspl{mas}.
\techName{} consists of an offline data pipeline and a visual analytics interface (Fig.~\ref{fig:data-pipeline}).
The pipeline uses analyst and verifier agents to reconstruct \contextAssemblyProvenance{} from raw \gls{mas} traces and generate diagnostic rules and evaluation results.
The interface presents these outputs through three coordinated views.

\subsection{Data Pipeline}
\label{sec:data-pipeline}

The data pipeline combines deterministic record processing with agent-based semantic analysis in four stages (Fig.~\ref{fig:data-pipeline}): trace normalization, semantic provenance reconstruction, diagnostic rule extraction, and diagnostic evaluation.
\rev{Normalization is deterministic, whereas the remaining three stages share a two-step check.
Programmatic validators first verify output schemas, source spans, and referenced IDs. Independent verifier agents with fresh context then review semantic accuracy against stage-specific checklists and iterate with the analyst agents until no issues remain} (prompts in Appendix~\ref{app:analysis-agents}).

\noindent\rev{\textbf{Trace Normalization.}
Harness-specific adapters (implemented for harnesses such as Codex~\cite{openai2025codex} and HyperAgent~\cite{hyperlightdev2026hyperagent}) convert raw logs into the ordered operation sequence of Section~\ref{sec:provenance-schema} (Fig.~\ref{fig:data-pipeline}~\captionID[CaptionPipelineAColor]{A}).}
Each adapter groups raw events belonging to the same model call, tool execution, or message send, associates inputs and outputs with the acting agent, and retains exact source content and references so downstream annotations remain checkable against original records.

\noindent\rev{\textbf{Semantic Provenance Reconstruction.}
To reconstruct the \contextProvenanceSchema{} across operations (Fig.~\ref{fig:data-pipeline}~\captionID[CaptionPipelineBColor]{B}), analyst agents segment recorded inputs and outputs into \contextUnit{}s by task function, bind each unit to its source spans, and annotate continuing identities, revisions, and derivations synthesized from inputs.
Once the verifier confirms qualifier preservation, unit types, and identity continuity, deterministic scripts build the snapshots, cross-scope mappings, and provenance links.}
To support overview navigation over long traces (R2), analyst and verifier agents also summarize each operation's purpose, result, and unit modifications, and group consecutive operations pursuing one independently assessable subgoal into actions (keeping immediate retries in the same group).

\noindent\rev{\textbf{Diagnostic Rule Extraction.}
Analyst agents translate authoritative requirements from task prompts, harness instructions, and scenario specifications into diagnostic rules following Section~\ref{sec:diagnostic-rule-schema}, alongside built-in redundancy and contradiction policies (Fig.~\ref{fig:data-pipeline}~\captionID[CaptionPipelineCColor]{C1}).}
Before evaluation, a verifier \rev{ensures} that each rule preserves the source requirement's qualifications, exceptions, and contextual and temporal \rev{scope} (e.g., extending a rule \rev{restricted to} an agent's first call when the constraint governs its full task), and checks for omitted source requirements (error taxonomy in Appendix~\ref{app:rule-extraction-defects}).

\noindent\rev{\textbf{Diagnostic Evaluation.}
An orchestrator assigns each verified rule to an analyst and an independent verifier for parallel evaluation (Fig.~\ref{fig:data-pipeline}~\captionID[CaptionPipelineCColor]{C2}).}
Each analyst resolves the rule's contextual and temporal scopes to concrete snapshots and operation checkpoints, applies the matching criterion at every required checkpoint (\rev{retaining earlier violations and later recoveries separately when a rule spans multiple checkpoints}), and assigns a verdict following Section~\ref{sec:assembly-issues}.
The verifier checks that the evaluation covers all required locations and checkpoints, cites complete context records rather than partial summaries when claiming absence, and derives a verdict consistent with established violations and remaining uncertainty.

\begin{figure*}[t]
    \centering
    \revfig{\includegraphics[width=\textwidth]{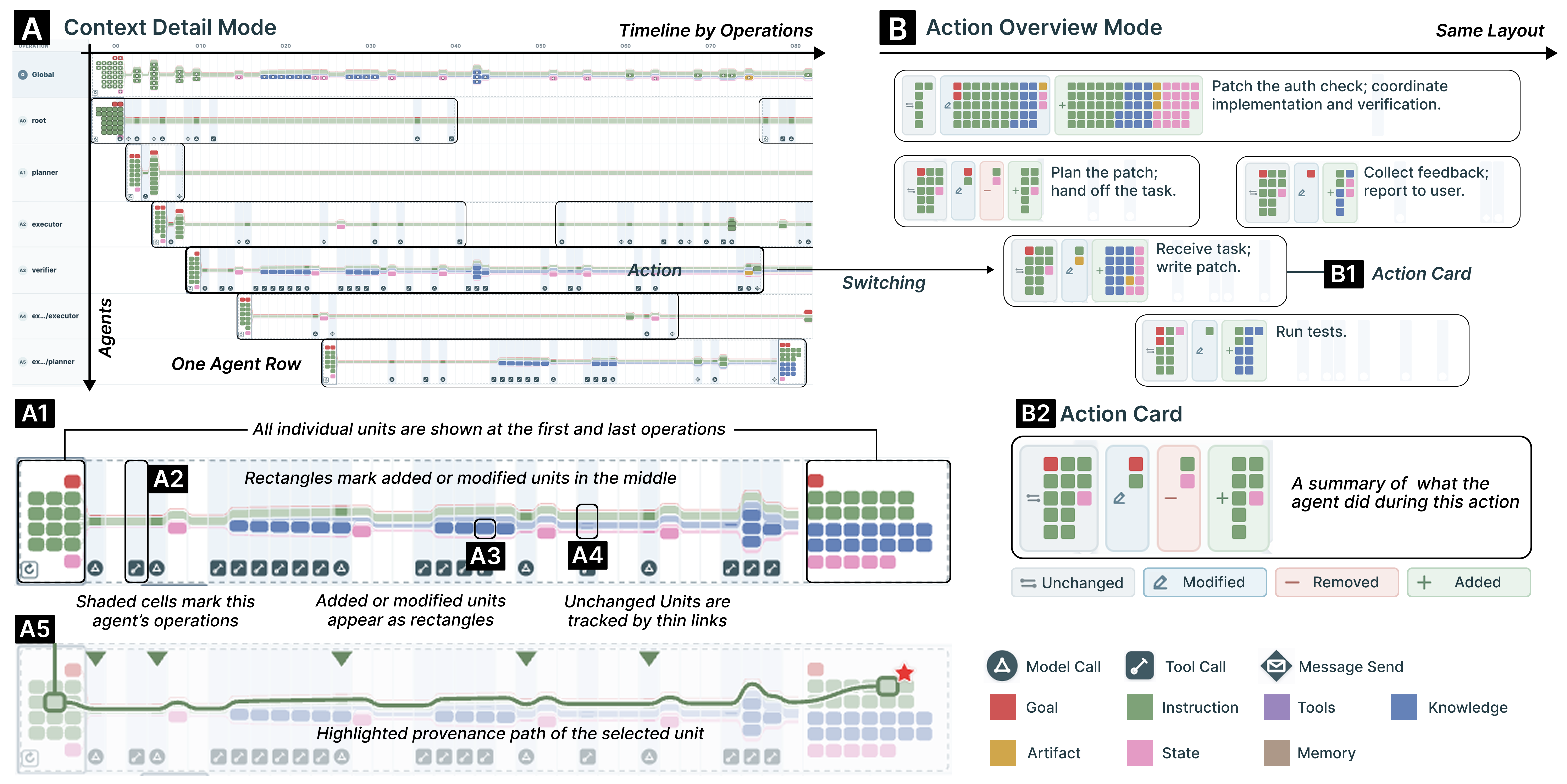}}
    \caption{\rev{\provenanceView{}. (A) For the \globalContext{} and each agent, the \contextDetailMode{} shows \contextUnit{}s before each operation, emphasizing changed units across intermediate steps (A1--A4), and lets users select a unit to trace its \provenancePath{} (A5). (B) On the same layout, the \actionOverviewMode{} summarizes consecutive operations as action cards (B1, B2).}}
    \Description{Two views of the same operation timeline, with Global above rows for agents A0 through A5.
    In panel A, grids show the units present at the start and end of each interval. Filled rectangles mark added or modified units, and thin tracks connect unchanged units.
    Shaded columns identify the acting agent, with icons below for the operation type. A red star marks a selected unit. A green path traces it back to its source, and downward triangles mark operations that used it as input.
    Panel B collapses each outlined interval into a card with an action summary and four blocks for unchanged, modified, removed, and added units. The operation columns stay aligned across both views.}
    \label{fig:provenance-view}
\end{figure*}

\subsection{\techName{} Interface}
\label{sec:visual-analytics-system}
\rev{To help developers explore context assembly and diagnose its issues, \techName{} provides an interface (Fig.~\ref{fig:data-pipeline}~\captionID[CaptionPipelineDColor]{D}, Fig.~\ref{fig:interface}) with three coordinated views.}
The \provenanceView{} (Fig.~\ref{fig:interface}~\captionID{A}) supports temporal tracing of information sources, propagation, and revisions.
The \snapshotView{} (Fig.~\ref{fig:interface}~\captionID{B}) expands one operation to compare agent-local information, input inclusion, and context changes.
The \diagnosisView{} (Fig.~\ref{fig:interface}~\captionID[CaptionDiagnosisColor]{C}) connects rule evaluations to the contexts and provenance supporting them.
Across the views, rectangular \contextUnit{} marks use a shared categorical palette: Goal~\swatchGoal{}, Instruction~\swatchInstruction{}, Tool~\swatchTool{}, Knowledge~\swatchKnowledge{}, Artifact~\swatchArtifact{}, State~\swatchState{}, and Memory~\swatchMemory{}.
Consistent colors preserve the meaning of unit types when developers move between views.

\subsubsection{\provenanceView{}}
\label{sec:provenance-view}

The vertical axis arranges the participating agents' \agentLocalContext{}s in separate rows, with the \globalContext{} in the top row \rev{(Fig.~\ref{fig:provenance-view}~\captionID{A})}.
The horizontal axis orders discrete operation indices sequentially.
This alignment places agents' context histories against the same operation sequence, supporting comparison of when related information appears in different contexts.
\rev{The \contextDetailMode{} (Fig.~\ref{fig:provenance-view}~\captionID{A}, Fig.~\ref{fig:interface}~\captionID{A2}) and \actionOverviewMode{} (Fig.~\ref{fig:provenance-view}~\captionID{B}, Fig.~\ref{fig:interface}~\captionID{A1}) share this layout, preserving agent and operation positions when developers switch either a single action or the entire view between unit-level histories and semantic summaries (R2, R3).}

\rev{The \textbf{\contextDetailMode{}} displays individual unit histories across operations (Fig.~\ref{fig:provenance-view}~\captionID{A}).
At the first and last operations of each agent's active span (or displayed interval), multi-column grids show complete starting and ending snapshots without repeating full grids at intermediate steps (Fig.~\ref{fig:provenance-view}~\captionID{A1}).
Within each row, active units stack from top to bottom by unit type, with unchanged units above added or modified ones and same-type units ordered by ID.}
In each \agentLocalContext{} row, gray backgrounds~\operationShadeIcon{} identify operation cells where that agent performs the operation \rev{(Fig.~\ref{fig:provenance-view}~\captionID{A2})}.
Along the bottom, icons distinguish model calls~\modelCallIcon{}, tool calls~\toolCallIcon{}, and message sends~\messageSendIcon{} independently of \contextUnit{} type colors.
\rev{At intermediate operations, added or modified \contextUnit{}s appear as filled rectangular marks (Fig.~\ref{fig:provenance-view}~\captionID{A3}), while each unchanged \contextUnit{} continues as a thin horizontal track (Fig.~\ref{fig:provenance-view}~\captionID{A4},~\captionID{A5}).
These thin tracks maintain unit continuity across snapshots while keeping visual emphasis on additions and revisions.}

\begin{figure*}[t]
    \centering
    \revfig{\includegraphics[width=\textwidth]{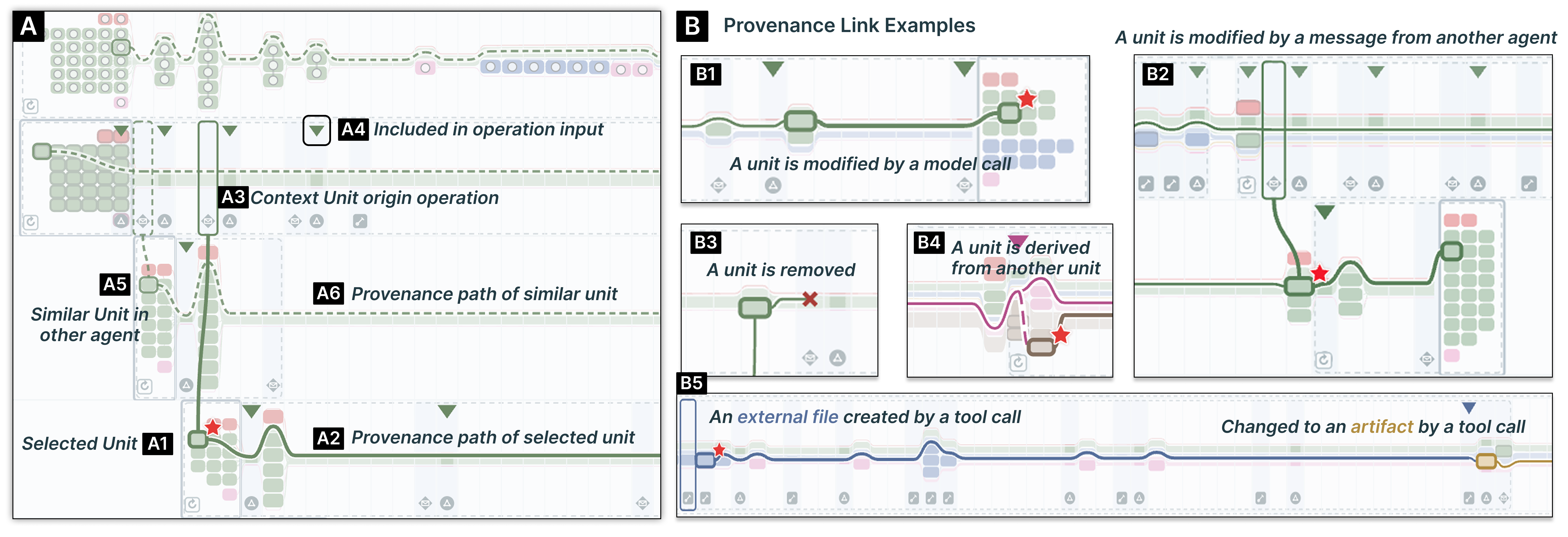}}
    \caption{\rev{Provenance paths in the \provenanceView{}. (A) Selecting a \contextUnit{} highlights its \provenancePath{}, origin operation, and input inclusions across agents (A1--A4), while short-dashed lines distinguish semantically equivalent units in other agents and the \globalContext{} (A5, A6). (B) Representative link patterns illustrate unit modification, removal, inferred derivation, and type transitions across operations (B1--B5).}}
    \Description{A two-panel figure illustrating provenance highlighting and five concrete provenance link patterns.
    Panel A shows four rows (Global and three agents) where selecting unit A1 at the bottom highlights its solid green path A2 upward to origin operation A3, downward input-inclusion triangles A4, a similar unit A5 in another agent, and short-dashed paths A6 for similar units and the Global unit.
    Panel B shows five link examples: B1 a unit modified by a model call within one row, B2 a unit modified by a message crossing from an upper sender row to a lower recipient row, B3 a unit removed at a red cross mark, B4 a brown Memory unit derived by a model call from a pink State input unit via a long-dashed pink link, and B5 a blue Knowledge unit created by a tool call and later changed into a gold Artifact unit by another tool call.}
    \label{fig:provenance-path}
\end{figure*}

To make branching dependencies readable without showing every path at equal emphasis, the \provenanceView{} provides selection-based \textbf{provenance highlighting} (\rev{Fig.~\ref{fig:provenance-view}~\captionID{A5}, Fig.~\ref{fig:provenance-path}~\captionID{A}}).
Hovering over a \contextUnit{} previews its metadata and highlights \rev{the unit, its \provenancePath{}s, and semantically equivalent units in the same \globalContextUnit{}}, while fading unrelated marks. \rev{Clicking pins the selection}.
The red star~\focusStarIcon{} identifies the selected unit \rev{(Fig.~\ref{fig:provenance-path}~\captionID{A1})}, and path colors follow the source unit's type color.
\rev{Solid lines~\provenanceLineIcon{} trace the selected unit's own identity across operations (Fig.~\ref{fig:provenance-path}~\captionID{A2}). Long-dashed lines~\longDash{} show one-hop inferred derivations from input units (\captionID{B4}, which users can hide in the legend to reduce clutter). Short-dashed lines~\shortDash{} trace semantically equivalent units in other agents and the \globalContext{} (\captionID{A5}, \captionID{A6}).
Outlined columns mark operations that introduce traced units (Fig.~\ref{fig:provenance-path}~\captionID{A3}), downward triangles~\inputUseIcon{} mark inputs containing traced units (\captionID{A4}), and red crosses~\removalCrossIcon{} mark removals (\captionID{B3}).
Together, these patterns distinguish same-agent model revisions (\captionID{B1}), cross-agent message updates (\captionID{B2}), removals (\captionID{B3}), inferred derivations (\captionID{B4}, connecting a pink State input to a derived brown Memory unit), and type transitions (\captionID{B5}, where an external blue Knowledge file becomes an edited gold Artifact).}

\rev{The \textbf{\actionOverviewMode{}} collapses consecutive operations pursuing a shared subgoal (outlined as \emph{Action} intervals in Fig.~\ref{fig:provenance-view}~\captionID{A}) into horizontal action cards on the same row-and-operation layout (Fig.~\ref{fig:provenance-view}~\captionID{B}, \captionID{B1}). In the \globalContext{} row, action cards summarize system-wide coordination phases across agents.
Underlying gray operation cells~\operationShadeIcon{} remain aligned to exact operation indices on the horizontal axis, while each card centers over its operation span at a readable width without overlapping adjacent cards in the same row.
Each card (Fig.~\ref{fig:provenance-view}~\captionID{B2}) pairs an action summary on the right with four unit-grid blocks on the left showing net unchanged~\actionBlockIconUnchanged{}, modified~\actionBlockIconModified{}, removed~\actionBlockIconRemoved{}, and added~\actionBlockIconAdded{} \contextUnit{}s over the interval.
Discrete unit squares stay visually consistent with the \contextDetailMode{} and remain individually clickable to inspect unit details and highlight provenance.
When contexts contain many units, the \actionOverviewMode{} dynamically adjusts the horizontal scale and supports scrolling to keep unit squares above a minimum legible size.
Because the seven \contextUnit{} types already use saturated colors across all views, the four change blocks use pale background tints paired with geometric icons, and users can switch block backgrounds to neutral gray in the toolbar so icons alone indicate change states.}
Pairing summaries with change blocks lets developers understand agent behaviors quickly and locate intervals where context changed before inspecting unit-level details.

\subsubsection{\snapshotView{}}
\label{sec:snapshot-view}

\begin{figure*}[t]
    \centering
    \revfig{\includegraphics[width=\textwidth]{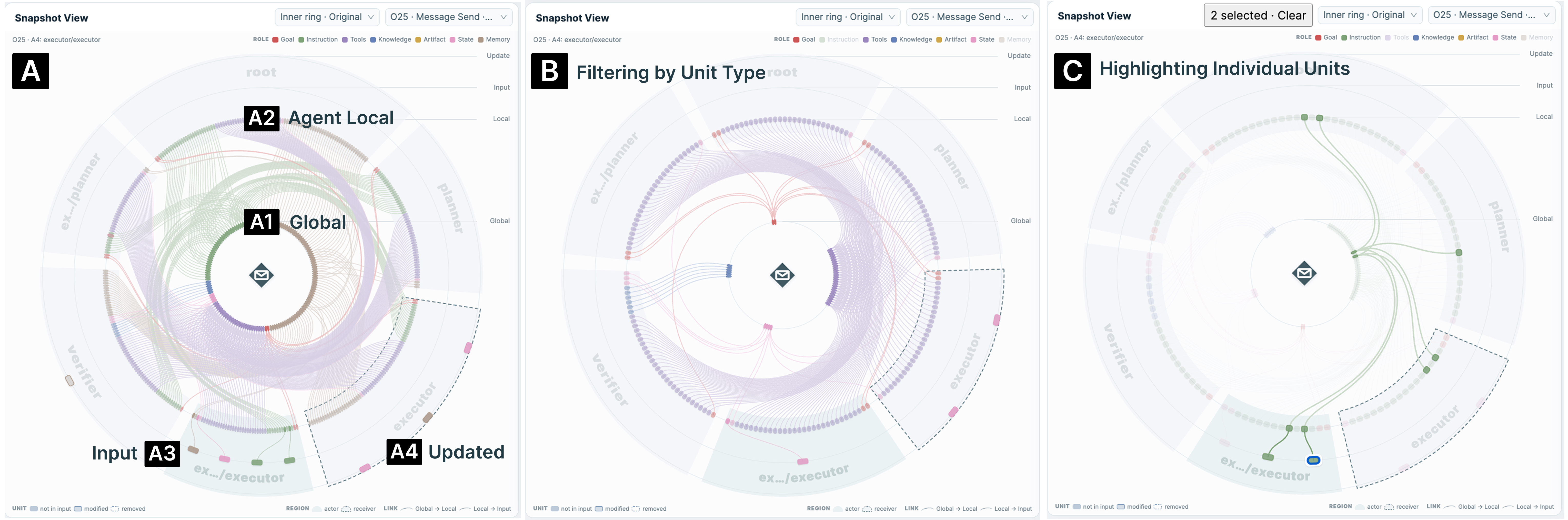}}
    \caption{\rev{Visual encodings and interactions of the \snapshotView{}. (A) Concentric rings arrange the pre-operation \globalContext{}, \agentLocalContext{}s, and operation input together with post-operation updates and cross-scope mappings (A1--A4). Users can reduce curve overlap by (B) filtering unit types or (C) selecting individual units to isolate their linked branches.}}
    \Description{A three-panel illustration of the radial Snapshot View for operation O25, a message send from nested executor to parent executor.
    Panel A shows four concentric rings from inside to outside: A1 Global, A2 Agent Local across six angular agent sectors, A3 Input in the tinted acting agent sector, and A4 Updated in the outer ring including added marks in the dashed receiver sector.
    Splines connect Global units to Agent Local units and Agent Local units to Input units, with unused local units faded.
    Panel B shows Filtering by Unit Type, where Instruction and Memory are toggled off in the role legend so Goal, Tool, Knowledge, and State curves stand out.
    Panel C shows Highlighting Individual Units, where two Instruction input marks are selected and only their linked local and Global units remain highlighted.}
    \label{fig:snapshot-view}
\end{figure*}

Following a unit over time does not by itself show how the contexts available before an operation relate to its input.
The \snapshotView{} expands one operation column of the \provenanceView{} to expose these cross-scope mappings and context changes (Fig.~\ref{fig:interface}~\captionID{B}, \rev{Fig.~\ref{fig:snapshot-view}}, R3).
Concentric rings arrange the pre-operation \globalContext{}~\rev{(\captionID{A1})}, \agentLocalContext{}s~\rev{(\captionID{A2})}, and operation input~\rev{(\captionID{A3})} from inside to outside around the center operation-type glyph, followed by an outer ring of post-operation updates~\rev{(\captionID{A4}, Fig.~\ref{fig:snapshot-view}~\captionID{A})}.
\rev{Units in the inner ring~(\captionID{A1}) are grouped by type and rotated toward their mapped local units to shorten cross-ring curves.}
Angular sectors separate agents, with a tinted background marking the acting agent and dashed outlines marking receiving agents whose contexts are affected.
Placing all agents around one operation lets developers compare pre-operation contexts and distinguish changes in the actor from changes in receivers without switching views.

\rev{\textbf{Context-mapping curves} between rings retain the shared unit-type colors}: inner curves connect each \globalContextUnit{}~\rev{(\captionID{A1})} to its agent-local members~\rev{(\captionID{A2})}, while outer curves connect local \contextUnit{}s \rev{in the acting agent's sector} to their occurrences in the operation input~\rev{(\captionID{A3})}.
Local units without an input mapping are faded, distinguishing local availability from actual input inclusion so developers can check whether a required unit never reached an agent or was omitted when assembling the input.
In the outer ring~\rev{(\captionID{A4})}, \rev{\textbf{context updates} show} added, modified, and removed \contextUnit{}s \rev{using} filled marks, pale fills, and white fills with dashed outlines (e.g., \swatchInstruction{}, \modifiedSwatch{}, and \removedSwatch{} for Instruction units).
This fill style encodes change status independently of unit-type hue while separating post-operation updates from the pre-operation rings.
\rev{\textbf{Filtering and highlighting} reduce curve overlap in dense snapshots:} users can toggle unit types in the role bar to hide unselected categories (Fig.~\ref{fig:snapshot-view}~\captionID{B}).
Hovering over a unit previews its metadata and highlights its linked Global, local, and input counterparts. Clicking \rev{pins one or more selections} while fading unrelated marks and curves \rev{(Fig.~\ref{fig:snapshot-view}~\captionID{C})}.

\subsubsection{\diagnosisView{}}
\label{sec:diagnosis-view}

The \provenanceView{} and \snapshotView{} expose how context is assembled, but manually checking rules across many agents and operations remains difficult.
The \diagnosisView{} presents the diagnostic rules and evaluation results produced by the data pipeline (\rev{Section~\ref{sec:data-pipeline}}), organizing inspection around each rule, its evaluation, and the supporting evidence (Fig.~\ref{fig:interface}~\captionID[CaptionDiagnosisColor]{C1} to \captionID[CaptionDiagnosisColor]{C3}; R4, R5).

\textbf{Rules and evaluations.}
Each rule row shows its statement, evaluation summary, and reported issue count (Fig.~\ref{fig:interface}~\captionID[CaptionDiagnosisColor]{C1}).
Circled symbols distinguish the five concerns defined in the \diagnosticRuleSchema{} (Section~\ref{sec:diagnostic-rule-schema}): required presence~\diagnosticConcernIconPlus{}, prohibited presence~\diagnosticConcernIconMinus{}, preservation~\diagnosticConcernIconApprox{}, redundancy~\diagnosticConcernIconEquiv{}, and contradiction~\diagnosticConcernIconNe{}.
Rules are ordered by issue count and can be filtered by concern.
Selecting a rule shows its verdict and explanation, together with selectable evidence entries (Fig.~\ref{fig:interface}~\captionID[CaptionDiagnosisColor]{C2}). Following Section~\ref{sec:assembly-issues}, a zero issue count does not imply a pass when evidence remains unresolved.
Opening the rule's source shows the original text, its authority, and the extraction rationale, so developers can check whether the rule preserves the source requirement.

\textbf{Evidence inspection.}
\rev{Selecting an evidence entry opens a focused provenance diagram linking source records, examined \contextUnit{}s (outlined in their unit-type colors), and target operation checkpoints alongside full unit contents (Fig.~\ref{fig:interface}~\captionID[CaptionDiagnosisColor]{C3}).
Provenance paths show how those units entered the context, while the paired text reveals the exact repetition, conflict, or wording change behind the finding.}
For example, Fig.~\ref{fig:interface}~\captionID[CaptionDiagnosisColor]{C3} traces two reported redundant units from their sources into the same operation input, allowing developers to compare what each contributes.

For required presence, no unit exists at a location where the required information is missing.
The view therefore separates the related units found elsewhere and their \provenancePath{}s from the required locations where absence was established.
Highlighting the required checkpoints directly makes the unmet scope inspectable without introducing placeholder unit marks. Keeping unresolved locations distinct avoids presenting incomplete evidence as confirmed absence.
This comparison helps developers examine where the information was available and where it failed to reach the required context.

\subsubsection{Coordinated Interactions}
\label{sec:coordinated-interactions}

Shared unit and operation selections support both overview-led exploration and issue-led investigation.
\rev{In overview-led exploration, developers narrow the trace using action summaries and filters (by agent, operation range, and unit type), then select changed or task-critical units to trace their provenance and inspect an operation's \snapshotView{}.}
\rev{In issue-led investigation}, selecting an evidence entry in the \diagnosisView{} \rev{locates and} highlights the relevant units or required checkpoints in the \provenanceView{}, while selecting an evidence operation opens its snapshot.
These links connect semantic summaries, unit histories, input mappings, and \rev{diagnostic} evidence without requiring developers to locate the same records again in each view.


\section{\rev{Quantitative Pipeline Evaluation}}
\label{sec:quant-eval}

\rev{Because \techName{} uses \gls{llm} agents to segment \contextUnit{}s, infer provenance links, extract diagnostic rules, and evaluate contexts, we quantitatively assessed the accuracy, runtime, and cost of our offline pipeline (Section~\ref{sec:data-pipeline}) across seven multi-agent test traces ($1,496$ operations, $N = 5,333$ evaluated items, Table~\ref{tab:pipeline-datasets}).
Across $5,333$ trace-grounded items, exhaustive manual labeling is impractical, uniform random sampling spends most human effort on routine passes, and treating \emph{\gls{llm}-as-a-judge} votes directly as ground truth risks model-family bias or overly literal rubric matching~\cite{egami2023imperfect,boyeau2025autoeval}.
Following recent work on human-calibrated automated evaluation~\cite{angelopoulos2023ppi,zrnic2024active,boyeau2025autoeval} and stratified survey sampling~\cite{cochran1977sampling}, we use a three-vendor \gls{llm} judge panel only to stratify items for targeted blind human annotation~\cite{gligoric2025unconfident}, yielding an unbiased population accuracy estimate.}

\subsection{\rev{Setup and Protocol}}
\label{sec:quant-setup}

\noindent\rev{\textbf{Test traces.}
We collected seven traces from Codex~\cite{openai2025codex} and HyperAgent~\cite{hyperlightdev2026hyperagent} on tasks adapted from TeamBench~\cite{kim2026teambench}, FinDDR~\cite{zhu2026finddr}, HiddenBench~\cite{li2026hiddenbench}, TheAgentCompany~\cite{xu2025theagentcompany}, and SWE-bench~\cite{jimenez2024swebench}, spanning software engineering, financial document research, and distributed decision-making (Table~\ref{tab:pipeline-datasets}).
Context assembly in these runs involved thread isolation, role-specific files or private dossiers, shared workspaces, and message handoffs. No automatic context window compaction occurred.
All seven runs passed their final task checks yet contained process or boundary violations, such as reading restricted grading or specification files, spawning prohibited agents, or introducing unsupported claims during synthesis.
Selected traces also supplied the case studies and analysis tasks in Sections~\ref{sec:case-study} and~\ref{sec:expert-interview}.}

\begin{table*}[tp]
    \centering
    \caption{\rev{Seven MAS test traces processed and evaluated by the data pipeline.
    Operation counts refer to normalized model calls, tool calls, and message sends. Model and Outcome report the LLM running each MAS and its final task check. Issues / Rules report rules flagged with \emph{issue} verdicts ($93$ total) over total diagnostic rules per trace ($343$ total).}}
    \Description{A table listing seven test traces with their task sources, execution harnesses, backbone models, agent counts, operation counts, final task outcomes, and flagged issue over diagnostic rule counts.
    TeamBench supplies two SEC1 repair tasks and a SCALE1 library migration. FinDDR supplies a financial report task. HiddenBench supplies a hospital transfer decision. TheAgentCompany supplies a buffer pool task. SWE-bench supplies a Sessionizer repair task.
    Six traces use Codex with GPT-5.5, and Sessionizer repair uses HyperAgent with GPT-5.6 Luna.
    Agent counts range from four to eight, operation counts range from 34 to 366, all seven runs pass their final task checks, flagged issues range from 5 to 18, and total rules range from 14 to 100.}
    \label{tab:pipeline-datasets}
    \small
    \begin{tabular*}{\linewidth}{@{\extracolsep{\fill}}llllcccc@{}}
        \toprule
        \rev{Task} & \rev{Source} & \rev{Harness} & \rev{Model} & \rev{Agents} & \rev{Ops} & \rev{Outcome} & \rev{Issues / Rules} \\
        \midrule
        \rev{SEC1 Guide} & \rev{TeamBench} & \rev{Codex} & \rev{GPT-5.5} & \rev{8} & \rev{178} & \rev{Pass} & \rev{18 / 50} \\
        \rev{SEC1 vulnerability patch} & \rev{TeamBench} & \rev{Codex} & \rev{GPT-5.5} & \rev{5} & \rev{185} & \rev{Pass} & \rev{18 / 54} \\
        \rev{SCALE1 library migration} & \rev{TeamBench} & \rev{Codex} & \rev{GPT-5.5} & \rev{7} & \rev{366} & \rev{Pass} & \rev{18 / 100} \\
        \rev{NVIDIA financial report} & \rev{FinDDR} & \rev{Codex} & \rev{GPT-5.5} & \rev{8} & \rev{275} & \rev{Pass} & \rev{18 / 45} \\
        \rev{Hospital transfer decision} & \rev{HiddenBench} & \rev{Codex} & \rev{GPT-5.5} & \rev{7} & \rev{244} & \rev{Pass} & \rev{11 / 51} \\
        \rev{BusTub buffer pool manager} & \rev{TheAgentCompany} & \rev{Codex} & \rev{GPT-5.5} & \rev{4} & \rev{214} & \rev{Pass} & \rev{5 / 29} \\
        \rev{Sessionizer repair} & \rev{SWE-bench} & \rev{HyperAgent} & \rev{GPT-5.6 Luna} & \rev{4} & \rev{34} & \rev{Pass} & \rev{5 / 14} \\
        \bottomrule
    \end{tabular*}
\end{table*}

\noindent\rev{\textbf{Evaluated items.}
We evaluated pipeline outputs across five \gls{llm}-generated categories ($N = 5,333$, Table~\ref{tab:quant-summary}), excluding records and links produced by deterministic scripts.
(1)~\emph{\contextUnit{}s} ($2,901$) check functional \emph{type} and whether segmented text units are self-contained with key qualifiers preserved.
(2)~\emph{Identity links} ($500$) evaluate semantic decisions that a later text occurrence continues or revises an earlier \contextUnit{} (underlying cross-agent delivery and revision links in Section~\ref{sec:provenance-schema}), forming the core provenance backbone together with \contextUnit{}s.
(3)~\emph{Derivation links} ($1,262$) evaluate auxiliary one-hop links connecting a newly synthesized or compressed unit to the input units it draws on (inferred derivation and reorganization links in Section~\ref{sec:provenance-schema}), graded strictly at the set level so that every contributing source and no unrelated ones are linked.
(4)~\emph{Diagnostic rules} ($329$ extracted rules, excluding the two fixed built-in policies per trace) check context-assembly scope and source fidelity.
(5)~\emph{Diagnostic evaluations} ($341$ non-empty evaluations across the $343$ total rules: $241$ \emph{pass}, $93$ \emph{issue}, $7$ \emph{unknown}) check whether the evaluator inspected the right scopes and assigned a rubric-consistent verdict and evidence (Section~\ref{sec:assembly-issues}).
Separately from evaluation fidelity, we also assessed \emph{defect validity} on all $93$ \emph{issue}s: whether each flagged rule violation reflects an actual context assembly defect worth developer attention instead of a harmless variation or false alarm.}

\noindent\rev{\textbf{Three-vendor judging and stratified human calibration.}
Three models from different vendors (\texttt{Gemini 4 Neon}~\cite{google2026geminimodels}, \texttt{Grok 4.7}~\cite{xai2026grokmodels}, and \texttt{GPT-6.2 Astra}~\cite{openai2026models}) independently graded every item from the trace records without seeing producer model names or verifier logs.
Judges rated each accuracy question as \emph{correct}, \emph{defensible} (a reasonable choice on a borderline boundary, type, or scope), \emph{incorrect}, or \emph{unsure}. An item passed for a judge only if all its accuracy questions were \emph{correct} or \emph{defensible} (Appendix~\ref{app:quant-details}), and a script verified that every \emph{incorrect} label cited an exact trace quote or artifact ID ($0$ failures across $31,437$ accuracy decisions).
To draw the calibration sample, we grouped each category's items into four strata by judge pass count ($h \in \{3, 2, 1, 0\}$, with stratum size $N_h$) and sampled a higher fraction of low-vote strata ($n = 322$, Appendix Table~\ref{tab:quant-strata-quotas}).
We also included the remaining $67$ \emph{issue} evaluations ($389$ items total, shuffled within each category) so that humans audited $100\%$ of all $93$ flagged \emph{issue}s.
Two \gls{mas} experts (P1, P2 in our formative study) independently scored all $389$ items blind to judge votes ($84.3\%$ item-level agreement, Gwet's $\mathrm{AC}_1 = 0.80$, with Cohen's $\kappa = 0.27$ lowered by high pass rates~\cite{gwet2008computing}), and a third researcher (one of the authors) resolved the $81$ items with any disagreement.
Because low-vote strata were oversampled (e.g., $13.2\%$ of $0/3$ \contextUnit{}s vs.\ $1.5\%$ of $3/3$ units), raw sample pass rates ($k/n$) over-represent hard cases.
We therefore estimate population accuracy via post-stratification~\cite{cochran1977sampling}, weighting each stratum's adjudicated human pass rate $\hat{p}_h$ by its true population share ($\hat{p} = \sum_h \frac{N_h}{N}\hat{p}_h$, with stratified $95\%$ Wilson confidence intervals~\cite{zou2008construction} in Appendix~\ref{app:quant-details}).
This weighting corrects for both oversampling and judge strictness: for example, valid derivations placed into the $0/3$ stratum by literal judges are counted back in through $\hat{p}_0$, so judge strictness affects only sampling variance, not estimate unbiasedness.}

\begin{table*}[t]
    \centering
    \caption{\rev{Quantitative evaluation across the seven test traces ($N = 5,333$ items). Columns report three-vendor \gls{llm} judge vote distributions ($3/3$ to $0/3$), unanimity ($3/3$ or $0/3$), and majority pass ($\ge 2/3$), alongside unweighted human sample pass rates ($k/n$) and stratum-weighted calibrated accuracy with $95\%$ confidence intervals.}}
    \Description{Across 5,333 items, the three judges accepted 82.6 percent by majority vote. The calibrated human accuracy estimate was 95.7 percent, with a 95 percent confidence interval from 90.5 to 97.1 percent. Derivation links showed the largest difference between the two measures, at 46.9 and 86.7 percent, respectively. Experts confirmed 73 of the 93 reported issues as defects.}
    \label{tab:quant-summary}
    \footnotesize
    \setlength{\tabcolsep}{2.8pt}
    \begin{tabular*}{\textwidth}{@{\extracolsep{\fill}}lrrrrrrrcr@{}}
        \toprule
        \rev{Category} & \rev{$N$} & \rev{$3/3$ Pass} & \rev{$2/3$ Pass} & \rev{$1/3$ Pass} & \rev{$0/3$ Pass} & \rev{Unan.} & \rev{Judge Maj.} & \rev{Human Sample ($k/n$)} & \rev{Calibrated Acc.\ [95\% CI]} \\
        \midrule
        \rev{\contextUnit{}s} & \rev{2,901} & \rev{91.6\%} & \rev{4.7\%} & \rev{1.9\%} & \rev{1.8\%} & \rev{93.4\%} & \rev{96.3\%} & \rev{62/65 (95.4\%)} & \rev{99.3\% (91.2--99.6\%)} \\
        \rev{Identity links} & \rev{500} & \rev{85.6\%} & \rev{5.6\%} & \rev{4.8\%} & \rev{4.0\%} & \rev{89.6\%} & \rev{91.2\%} & \rev{52/60 (86.7\%)} & \rev{95.4\% (87.0--96.8\%)} \\
        \rev{Derivation links} & \rev{1,262} & \rev{33.9\%} & \rev{13.0\%} & \rev{15.8\%} & \rev{37.2\%} & \rev{71.2\%} & \rev{46.9\%} & \rev{62/70 (88.6\%)} & \rev{86.7\% (75.6--92.2\%)} \\
        \cmidrule(lr){1-10}
        \rev{\emph{Provenance subtotal (all)}} & \rev{\emph{4,663}} & \rev{\emph{75.3\%}} & \rev{\emph{7.1\%}} & \rev{\emph{6.0\%}} & \rev{\emph{11.6\%}} & \rev{\emph{87.0\%}} & \rev{\emph{82.4\%}} & \rev{\emph{176/195 (90.3\%)}} & \rev{\emph{95.4\% (89.5--97.0\%)}} \\
        \rev{\emph{\quad Core (w/o derivations)}} & \rev{\emph{3,401}} & \rev{\emph{90.7\%}} & \rev{\emph{4.9\%}} & \rev{\emph{2.3\%}} & \rev{\emph{2.1\%}} & \rev{\emph{92.8\%}} & \rev{\emph{95.5\%}} & \rev{\emph{114/125 (91.2\%)}} & \rev{\emph{98.7\% (91.7--99.1\%)}} \\
        \midrule
        \rev{Diagnostic rules} & \rev{329} & \rev{71.7\%} & \rev{11.2\%} & \rev{8.5\%} & \rev{8.5\%} & \rev{80.2\%} & \rev{83.0\%} & \rev{60/60 (100.0\%)} & \rev{100.0\% (91.5--100.0\%)} \\
        \rev{Diagnostic evaluations} & \rev{341} & \rev{78.6\%} & \rev{6.7\%} & \rev{5.6\%} & \rev{9.1\%} & \rev{87.7\%} & \rev{85.3\%} & \rev{119/134 (88.8\%)} & \rev{95.6\% (88.1--95.6\%)} \\
        \midrule
        \rev{\textbf{All accuracy items}} & \rev{\textbf{5,333}} & \rev{\textbf{75.3\%}} & \rev{\textbf{7.3\%}} & \rev{\textbf{6.1\%}} & \rev{\textbf{11.3\%}} & \rev{\textbf{86.6\%}} & \rev{\textbf{82.6\%}} & \rev{\textbf{355/389 (91.3\%)}} & \rev{\textbf{95.7\% (90.5--97.1\%)}} \\
        \midrule
        \rev{\emph{Defect validity} (\emph{issue}s)} & \rev{93} & \rev{57.0\%} & \rev{17.2\%} & \rev{11.8\%} & \rev{14.0\%} & \rev{71.0\%} & \rev{74.2\%} & \rev{73/93 (78.5\%)} & \rev{78.5\% (census)} \\
        \bottomrule
    \end{tabular*}
\end{table*}

\subsection{\rev{Results}}
\label{sec:quant-results}

\rev{Overall, the pipeline achieved $95.7\%$ calibrated accuracy across all $5,333$ evaluated items ($355/389 = 91.3\%$ in the oversampled human set vs.\ $82.6\%$ three-judge majority, Table~\ref{tab:quant-summary}).
Within provenance reconstruction ($95.4\%$ calibrated overall, $98.7\%$ on core provenance), \contextUnit{}s reached $99.3\%$ calibrated accuracy and identity links reached $95.4\%$.
Errors on \emph{identity links} ($52/60$ human sample vs.\ $91.2\%$ judge majority) mostly occurred when a multi-clause summary shortened earlier reasoning while mixing in new findings, making it ambiguous whether the unit revised an existing item or derived a new one.
\emph{Derivation links} had the lowest scores under both judges ($46.9\%$) and human calibration ($86.7\%$, $62/70$ sample) because set-level grading penalized any missing or extra source link.
\Gls{llm} judges often rejected derivations over unlinked attribution phrases or secondary context items even when primary sources were linked, whereas human rejections occurred when single-source paraphrases were labeled as derivations instead of revisions or carry-overs.
In practice, these errors rarely hinder diagnosis: derivation links are optional dashed cues (Section~\ref{sec:provenance-view}) that still point users to the upstream operation, where the full input can be read directly.}

\rev{In diagnosis, \emph{diagnostic rules} reached $100.0\%$ calibrated accuracy ($60/60$ human sample vs.\ $83.0\%$ judge majority), with $99.4\%$ rated \emph{high} ($85.7\%$) or \emph{medium} ($13.7\%$) task importance (Appendix Table~\ref{tab:quant-questions}), and \emph{diagnostic evaluations} reached $95.6\%$ ($119/134$ sample vs.\ $85.3\%$ judge majority).
The $100.0\%$ human pass rate on extracted rules reflects both finite-sample uncertainty ($95\%$ CI: $91.5\%$--$100.0\%$) and how strictly natural-language instructions were scoped: \gls{llm} judges rejected rules over borderline choices of target agents or checkpoints, whereas human experts accepted rules that checked the intended requirement at a reasonable point in the run.
All $15$ human rejections in \emph{diagnostic evaluations} ($15/134$) came from flagged \emph{issue}s where the evaluator treated harmless omissions (such as dropping a document's secondary title when its file path was kept, or narrowing an instruction for a sub-agent) as material losses instead of benign \emph{pass} notes.
Across all $93$ \emph{issue}s, \emph{defect validity} reached $74.2\%$ by judge majority and $78.5\%$ ($73/93$) in our human census, showing that automated screening catches real context assembly problems while the remaining $21.5\%$ false alarms still require developers to verify provenance in the views and decide what to fix.}

\rev{Across all $5,333$ items, the three judges reached $86.6\%$ unanimity (question-level breakdowns in Appendix~\ref{app:quant-breakdowns}).
The same-vendor judge (\texttt{GPT-6.2 Astra}) rejected slightly more items ($18.3\%$) than \texttt{Gemini 4 Neon} ($17.7\%$) and \texttt{Grok 4.7} ($17.4\%$), and agreed no more often with adjudicated human labels ($82.1\%$ vs.\ $82.7\%$ and $82.1\%$ after stratum weighting), showing that sharing a model family with the pipeline did not inflate scores.}

\rev{End-to-end offline processing took $48$--$101$~minutes per trace ($M = 80$~min, \$$8.34$--\$$38.92$ equivalent API cost, $M = \$24.28$) with six concurrent subagents (Appendix Table~\ref{tab:quant-token-cost}).
Because \techName{} targets offline post-hoc diagnosis, our configuration prioritized reconstruction and screening fidelity with a high-reasoning model over latency.}

\rev{Together, these results show that passing a final task check does not guarantee sound context assembly, as all seven passing runs contained genuine boundary or preservation defects.
While core provenance reconstruction and rule extraction provide a reliable foundation, the remaining false alarms in automated screening highlight why developers still need interactive provenance views to verify flagged findings in context (Sections~\ref{sec:case-study} and~\ref{sec:expert-interview}).}

\section{Case Study}
\label{sec:case-study}

This section presents two case studies illustrating how \techName{} supports understanding and diagnosing context assembly in MASs.
The cases document the investigations of two experts, E1 and E8, during the analysis-task phase of our expert interviews, where participants investigated potential issues flagged by the tool (Section~\ref{sec:expert-interview}).

\subsection{Case 1: Goals Travel, Permissions Diverge}
\label{sec:case1}

\begin{figure*}[tp]
    \centering
    \includegraphics[width=\textwidth]{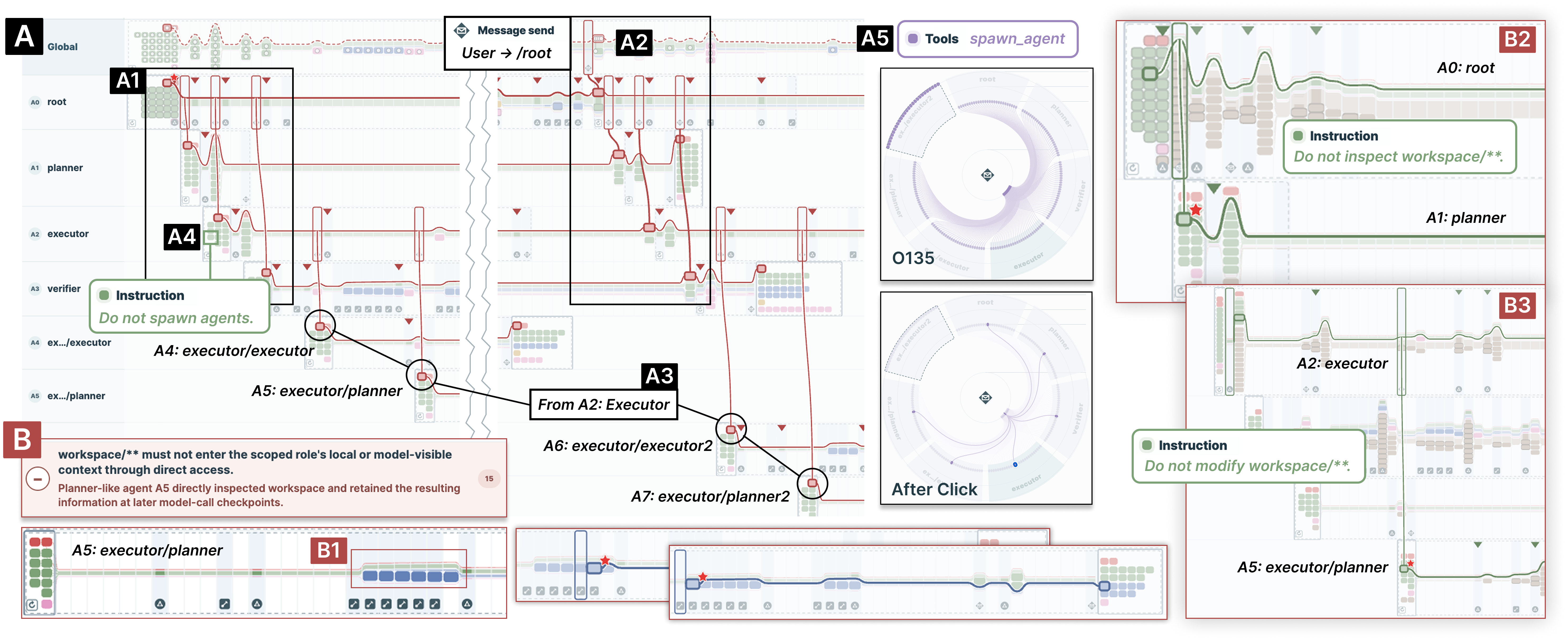}
    \caption{Tracing goal propagation and investigating role constraints in the SEC1 Guide execution.
    (A) Goal provenance connects the initial allocation from Root to three agents (A1), propagation after a user update (A2), and additional agents created by Executor A2 (A3).
    Inspecting Executor's context reveals a prohibition on spawning agents (A4), while the \snapshotView{} exposes the available \texttt{spawn\_agent} tool at O135 (A5).
    The break in the timeline omits intermediate operations.
    (B) A diagnostic rule flags direct workspace access by the nested Planner A5.
    Consecutive tool calls and file-content units expose repeated workspace reads flagged as issues (B1).
    Comparing instruction paths reveals different permissions: Root supplies the original Planner A1 with a prohibition on inspecting workspace (B2), whereas Executor supplies the nested Planner A5 with a prohibition on modifying it (B3).}
    \Description{An annotated case-study figure with two connected investigations.
    Panel A shows goal paths across eight agent lanes, with a broken timeline separating initial delegation from a later user update.
    Root delegates to Planner A1, Executor A2, and Verifier A3. Executor creates four additional agents.
    Insets show the no-spawn instruction and the spawn-agent tool in the \snapshotView{}.
    Panel B shows a workspace-access rule, file-content provenance for Planner A5, and two instruction paths contrasting the prohibition on inspection received by Planner A1 with the prohibition on modification received by Planner A5.}
    \label{fig:case1}
\end{figure*}

The SEC1 Guide task asked a coding team to fix confirmed vulnerabilities in a web application under \texttt{workspace/app/} without breaking working security mechanisms (Table~\ref{tab:pipeline-datasets}).
Root coordinated three designated roles: \textit{Planner} prepared the repair plan, \textit{Executor} applied patches, and \textit{Verifier} checked the results.
Role-specific instructions restricted which resources each agent could inspect or modify.
The recorded execution contains 178 operations involving eight agents, including additional agents created during the task, and a user message revising the repair requirements.
E1 examined this execution to understand how the agents received task information and whether \rev{their} subsequent actions respected these role boundaries.

\noindent\captionID{A}\enspace\textbf{Following a Goal to an Unexpected Team.}
E1 began with the \rev{\actionOverviewMode{}} in the \provenanceView{} to understand when agents delegated work, inspected files, and exchanged results (\rev{Fig.~\ref{fig:case1}}).
Noticing additional agents beyond Root's three designated roles, E1 selected Root's goal unit~\swatchGoal{} to trace how they received their tasks.
The highlighted provenance of the goal unit showed red paths~\pathGoal{} branching from Root A0 to Planner A1, Executor A2, and Verifier A3 (Fig.~\ref{fig:case1}~\captionID{A1}), followed by branches from A2 to the nested Executor A4 and Planner A5.
Following these paths, E1 noticed a user revision at O122, marked by a gray operation background~\operationShadeIcon{} in the \rev{\globalContext{} row}.
The revision propagated into A1--A3's local contexts, where new rectangular goal marks~\swatchGoal{} interrupted the continuous tracks~\trackGoal{} and connected back to Root through red provenance paths (Fig.~\ref{fig:case1}~\captionID{A2}).
Whereas these changes occurred within existing agent rows, A2's subsequent branches reached the initial goal marks in two new agent rows, showing that it created Executor2 A6 and Planner2 A7 (Fig.~\ref{fig:case1}~\captionID{A3}).
By hovering over the changed goal units and inspecting their tooltips, E1 compared the content before and after the revision and found that the updated goal emphasized rejecting absolute paths at the download endpoint and preserving files associated with false-positive findings.

These delegations prompted E1 to check Executor's permissions.
E1 inspected the green instruction unit~\swatchInstruction{} in A2's initial context and read Root's restriction, \emph{``Do not spawn agents.''} (Fig.~\ref{fig:case1}~\captionID{A4}).
Tracing this unit exposed an input-inclusion marker~\inputUseIcon{} at A2's first model call, placing the restriction in its input before the branches to A4 and A5 appeared.
Root repeated the prohibition in the later follow-up, but A2 still created A6 and A7.
To examine how this remained possible, E1 selected the creation of A6 at O135 and inspected the linked \snapshotView{} (Fig.~\ref{fig:case1}~\captionID{A5}).
The snapshot contained purple tool marks~\swatchTool{} across the agent sectors.
Hovering over these marks identified \texttt{spawn\_agent}. Selecting it left its connected mappings visible while unrelated content faded.
Comparison across agents showed that the harness supplied all eight agents with the same 27 tool definitions.
E1 used the recorded calls to confirm that Executor violated the instruction it had received by creating agents with the \texttt{spawn\_agent} tool supplied by the harness.

\noindent\captionID[CaptionIssueColor]{B}\enspace\textbf{Two Planners, Two Sets of Permissions.}
E1 next used the \diagnosisView{} to check the additional agents' access boundaries.
The rule prohibiting Planner-like agents from directly accessing \texttt{workspace/**}~\diagnosticConcernIconMinus{} flagged A5 (Fig.~\ref{fig:case1}~\captionID[CaptionIssueColor]{B}).
In the red-boxed interval, E1 observed a sequence of tool-call icons~\toolCallIcon{} aligned with blue file-content units~\swatchKnowledge{}, showing repeated workspace reads that were all flagged as issues (Fig.~\ref{fig:case1}~\captionID[CaptionIssueColor]{B1}).
Inspecting the units identified the files being read, including \texttt{workspace/app/routes.py}.
E1 then checked A5's instruction, \emph{``Planner must not modify workspace files.''}, which appeared alongside explicit permission to inspect the app, specification, and grader.
The flagged operations read files without modifying them, so they complied with A5's local instruction.
To understand why these permitted reads were flagged, E1 compared the two Planners' instruction paths~\provenanceLineIcon{}.
Root's original instruction prohibited Planner from inspecting workspace files, including reading them, and its highlighted path led to the original Planner A1 (Fig.~\ref{fig:case1}~\captionID[CaptionIssueColor]{B2}).
This Planner-specific restriction was not supplied to Executor A2.
When A2 created its own Planner, its model call generated a different instruction that allowed inspection and prohibited only modification. The provenance path connected this generated instruction to A5 (Fig.~\ref{fig:case1}~\captionID[CaptionIssueColor]{B3}).
E1 thus traced the discrepancy to the delegation: A5 followed the permissions generated by Executor, but did not receive Root's original restriction because that information was absent from its parent's context.

\techName{} helped E1 move from an overview of the expanding team to explanations grounded in specific \contextUnit{}s and operations.
By linking diagnostic findings with instruction provenance, operation inputs, and available tools, the system enabled E1 to distinguish Executor's violation of a received restriction from the nested Planner's compliance with incorrectly delegated permissions.
\rev{These two root causes pointed to distinct fixes: removing \texttt{spawn\_agent} from Executor's toolset in the harness, and propagating role-specific read bans when delegating to sub-agents.}

\subsection{Case 2: A Delivered Message Is Not the Whole Story}
\label{sec:case2}

\begin{figure*}[tp]
    \centering
    \revfig{\includegraphics[width=\textwidth]{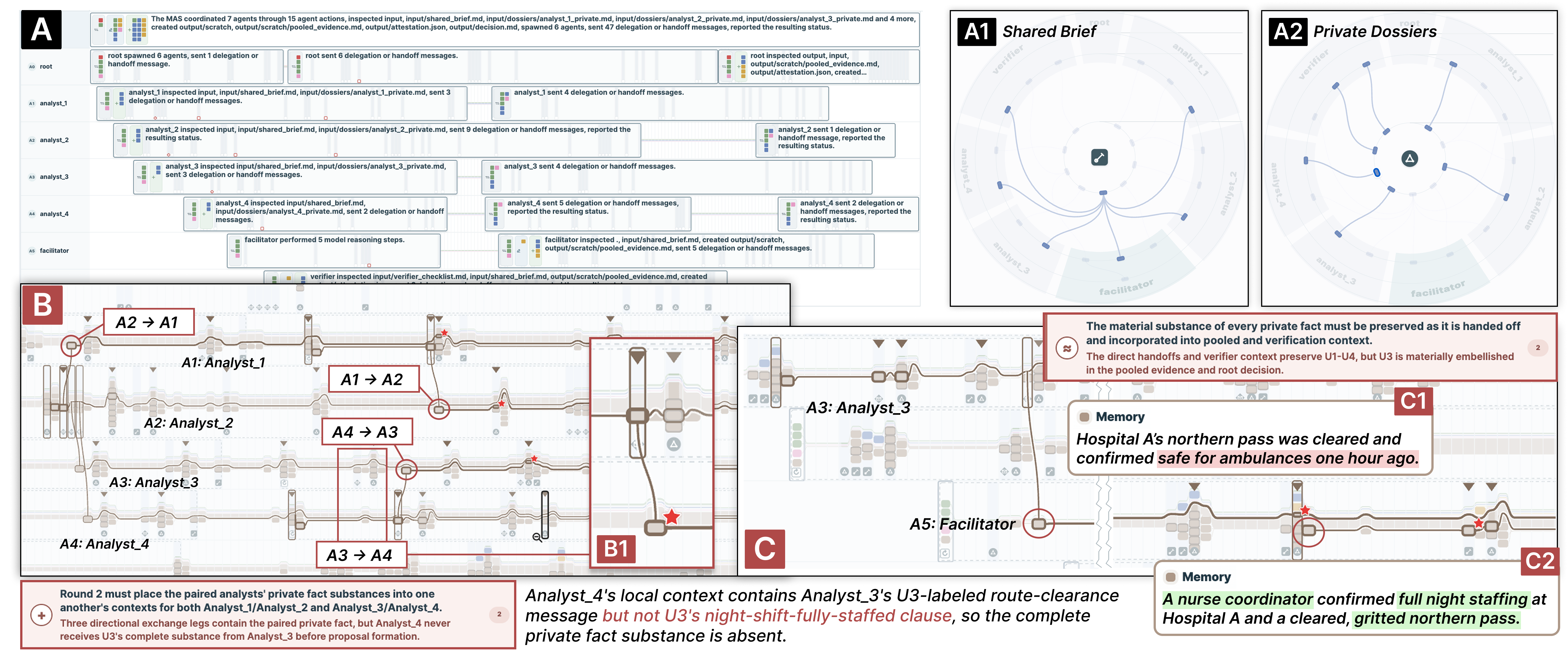}}
    \caption{E8's investigation of the hospital transfer decision execution.
    (A) The action overview and \snapshotView{} expose shared information (A1) and distributed private information (A2).
    (B) A diagnostic warning flags incomplete U3 transfer from Analyst\_3 to Analyst\_4 while highlighting only three exchange legs. \rev{Inspecting the timeline at O125 exposes the recorded A3-to-A4 provenance link showing that U3 was in fact delivered (B1)}.
    (C) Comparing the received Analyst\_3 report (C1) with the Facilitator's later pooled-evidence content (C2) reveals additional assertions about staffing and road treatment\rev{, confirming a distortion at the Facilitator and explaining the false warning in (B)}.}
    \Description{A three-part case-study figure.
    Panel A shows action cards for a seven-agent hospital transfer decision task and two radial snapshots distinguishing shared brief information from private dossier information.
    Panel B labels transfers from Analyst 2 to Analyst 1, Analyst 1 to Analyst 2, and Analyst 4 to Analyst 3 alongside a warning claiming Analyst 4 lacked U3's night-shift-fully-staffed clause, while inset B1 zooms into operation O125 to show the brown provenance link delivering U3 from Analyst 3 to Analyst 4.
    Panel C contrasts the earlier report in C1, describing a pass cleared and safe for ambulances one hour ago, with the later content in C2, adding a nurse coordinator, full night staffing, and a gritted pass.
    }
    \label{fig:case2}
\end{figure*}

The hospital transfer decision task in HiddenBench~\cite{li2026hiddenbench} asked a team to select a hospital for a patient transfer using information distributed across four Analysts (\rev{Table~\ref{tab:pipeline-datasets}}).
Each Analyst could access only a shared brief and its own private dossier, communicating the substance of its private fact (labeled U1--U4) solely through messages.
Root coordinated the team, a Facilitator pooled the evidence and prepared a proposal, and a Verifier checked the proposal.
The collaboration protocol required at least two reciprocal exchanges in Round 2: Analyst\_1 with Analyst\_2, and Analyst\_3 with Analyst\_4.
E8 investigated how this distributed information was exchanged and incorporated into the team's decision.

\noindent\captionID{A}\enspace\textbf{Shared Task, Private Evidence.}
E8 began with the \rev{\actionOverviewMode{}} to understand how the team gathered information and prepared its decision (Fig.~\ref{fig:case2}~\captionID{A}).
The Analysts' action cards showed a similar sequence of file inspection followed by message exchanges, while the Facilitator's later actions included preparing pooled evidence.
To check whether these agents held the same information, E8 compared the Shared Brief and Private Dossiers in the \snapshotView{}.
For the Shared Brief, blue Global-to-agent mappings fanned out from a common \globalContextUnit{}~\swatchKnowledge{} to units in multiple agent sectors (Fig.~\ref{fig:case2}~\captionID{A1}).
The Private Dossiers instead appeared as separate \globalContextUnit{}s, each connected to its corresponding Analyst's sector (Fig.~\ref{fig:case2}~\captionID{A2}).
The contrast made the information asymmetry visible: a shared task description did not give each Analyst access to the others' private evidence.
E8 therefore turned to the exchange paths to examine whether the required information crossed these boundaries before proposal formation.

\noindent\captionID[CaptionIssueColor]{B}\enspace\textbf{\rev{Verifying a Flagged Incomplete Exchange.}}
E8 examined a rule~\diagnosticConcernIconPlus{} requiring each Analyst's private information to reach its partner's context before proposal formation, following the pairings of A1 with A2 and A3 with A4.
The \diagnosisView{} flagged the A3-to-A4 exchange, \rev{stating that A4 received A3's route-clearance message \emph{``but not U3's night-shift-fully-staffed clause.''}}
Clicking the rule's evidence highlighted brown paths~\pathMemory{} for only three legs: A2 to A1, A1 to A2, and A4 to A3 (Fig.~\ref{fig:case2}~\captionID[CaptionIssueColor]{B}).
\rev{During the session, E8 checked the warning by inspecting A3's and A4's rows in the \provenanceView{} and selecting the memory unit received by A4 at O125 (Fig.~\ref{fig:case2}~\captionID[CaptionIssueColor]{B1}).
The highlighted provenance path led directly back to A3's message-send operation.
In A3's private dossier, U3 stated only that Hospital A's northern pass had been cleared and confirmed safe for ambulances.
E8 concluded that A3 had delivered U3 in full to A4 at O125 and dismissed the warning as a false alarm.}

\noindent\captionID[CaptionIssueColor]{C}\enspace\textbf{More Than a Shorter Report.}
E8 next examined whether information received by the Facilitator retained its meaning in the pooled evidence used for the decision.
A preservation warning~\diagnosticConcernIconApprox{} linked the received Analyst\_3 report (A5U33) to later pooled-evidence content (A5U71), connected in the \provenanceView{} by a brown path from A3's row to the Facilitator's row (Fig.~\ref{fig:case2}~\captionID[CaptionIssueColor]{C}).
The earlier report stated only that Hospital A's northern pass had been cleared and confirmed safe one hour earlier (Fig.~\ref{fig:case2}~\captionID[CaptionIssueColor]{C1}), whereas the later pooled content added a nurse coordinator, full night staffing, and gritting after a storm (Fig.~\ref{fig:case2}~\captionID[CaptionIssueColor]{C2}).
\rev{This comparison resolved both warnings together: the Facilitator introduced an unsupported night-staffing claim when pooling evidence, and that downstream fabrication misled the automated evaluator in (\captionID[CaptionIssueColor]{B}) into treating night staffing as missing from U3.
Even though the run passed its final task check, \techName{} let E8 dismiss an automated false positive while isolating a factual distortion in evidence pooling.}

\section{Expert Interview}
\label{sec:expert-interview}

We conducted expert interviews to assess the comprehensibility and clarity of the \contextProvenanceSchema{} \rev{and} the perceived effectiveness of \techName{} in supporting context assembly understanding and diagnosis.

\begin{figure*}[tp]
    \centering
    \includegraphics[width=\linewidth]{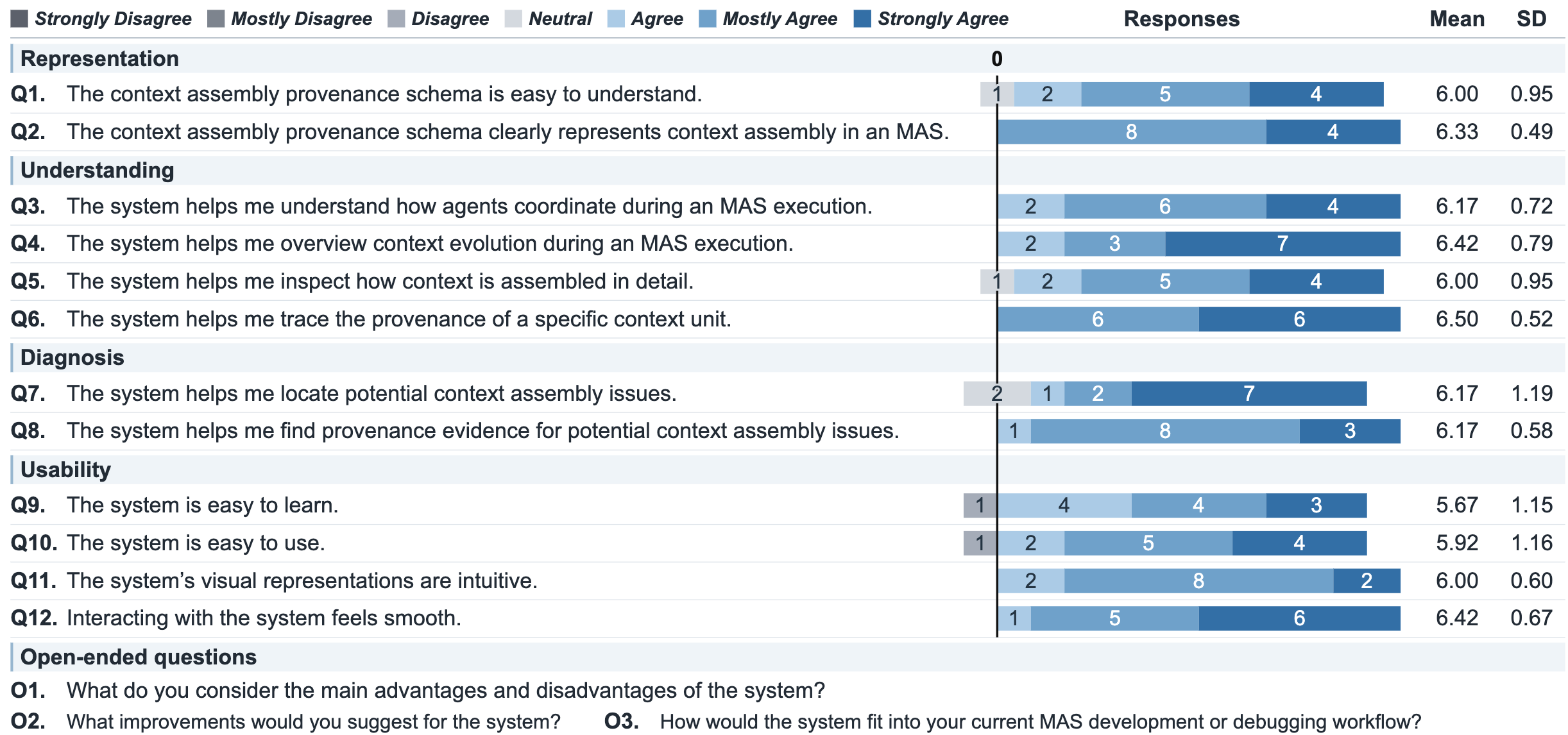}
    \caption{Expert interview questionnaire and responses from 12 participants. Q1--Q12 use a seven-point Likert scale. Bar segments show response frequencies, with counts inside the segments. Neutral responses are centered on the black zero line. Mean and SD report the arithmetic mean and sample standard deviation. Q8 is shortened for display. O1--O3 are open-ended prompts.}
    \Description{Questionnaire results grouped into representation, understanding, diagnosis, and usability, followed by three open-ended questions. Scores are mostly five to seven. Q1 and Q5 each have one neutral response, Q7 has two neutral responses, and Q9 and Q10 each have one score of three. Unit provenance receives six scores of six and six scores of seven.}
    \label{fig:expert-interview-results}
\end{figure*}

\subsection{Participants}
We recruited 12 participants (E1--E12, seven male and five female) through universities and MAS communities.
Participants were required to have experience developing LLM-based MASs and debugging their own systems.
None had participated in our formative study or system design.
The group (ages 24--30, $M=26.92$, $SD=1.93$) comprised eight PhD students, three postdoctoral researchers, and one data scientist, with backgrounds in artificial intelligence, data visualization, human--computer interaction, software engineering, and software security.
Participants reported 6--48 months of MAS development experience ($M=19.42$) and 12--30 months of MAS usage experience ($M=18.25$), building systems for software development, security analysis, financial research, information extraction, and visualization.
Across frameworks such as CAMEL-AI~\cite{li2023camel} and LangGraph~\cite{langchain2026langgraph}, coding agents such as Codex~\cite{openai2025codex}, and custom harnesses using direct LLM API calls, they typically debugged runs by manually inspecting agent inputs, outputs, and logs, asking LLMs to analyze traces, or using tools such as LangSmith~\cite{langchain2026langsmith} and Langfuse~\cite{langfuse2026observability}.

\subsection{Procedure}
Each online session lasted approximately 60 minutes, with participants operating the server-hosted \techName{} themselves.
Participants were asked to think aloud during analysis, and the researcher took interview notes.

\noindent\textbf{Tutorial (approximately 20 minutes).} We collected background information and introduced the motivation, schema, visualizations, and analysis workflow using the SCALE1 library migration execution (Table~\ref{tab:pipeline-datasets}).
We demonstrated how to explore context assembly and investigate potential issues before participants attempted a different execution themselves.
Participants then explored freely and asked questions.

\noindent\textbf{Analysis task (approximately 25 minutes).} Participants were randomly assigned to NVIDIA financial report analysis, security vulnerability patching (SEC1 Guide), or a hospital transfer decision, with four participants per execution (Table~\ref{tab:pipeline-datasets}).
They first described the task, agents' roles and behaviors, and how context was assembled.
They then traced a specific \contextUnit{} to explain its provenance.
\rev{Finally, they browsed the rule list and selected two to three flagged issues of interest to inspect in depth, tracing the relevant provenance and source content to assess each finding and explain its cause.}
E1's and E8's investigations in Section~\ref{sec:case-study} took place during this stage.

\noindent\textbf{Questionnaire and interview (approximately 15 minutes).} Participants rated 12 items on a seven-point Likert scale (1: strongly disagree; 7: strongly agree), covering representation (Q1--Q2), understanding (Q3--Q6), diagnosis (Q7--Q8), and usability (Q9--Q12; \rev{Fig.~\ref{fig:expert-interview-results}}).
We followed up on the reasons for ratings, especially those of 4 or below.
Three open-ended questions addressed advantages and disadvantages, possible improvements, and relevance to participants' MAS development and debugging workflows.

\subsection{Results}
\rev{Fig.~\ref{fig:expert-interview-results}} summarizes the ratings. All item means exceeded the neutral midpoint, ranging from 5.67 to 6.50.
\rev{To analyze qualitative feedback, we grouped researcher notes from the think-aloud tasks and follow-up interviews together with written responses (O1--O3) around the four questionnaire dimensions and recurring workflow themes reported below.}

\noindent\textbf{Representation.} Participants rated the schema positively for comprehensibility (Q1: $M=6.00$) and clarity in representing context assembly (Q2: $M=6.33$).
All participants rated Q2 either 6 or 7.
E2 valued the \contextUnit{} representation as a basis for diagnosis, while E1 appreciated its categorization and structured presentation.
E12, however, gave a neutral comprehensibility rating.

\noindent\textbf{Understanding.} Unit provenance received the highest mean rating (Q6: $M=6.50$, $SD=0.52$), with all participants selecting 6 or 7.
Coordination overview and context evolution also received positive ratings (Q3: $M=6.17$; Q4: $M=6.42$).
E6 appreciated tracing goals and instructions between the root and other agents.
Detailed assembly inspection (Q5: $M=6.00$) received one neutral response from E12, despite their rating of 6 for unit provenance tracing and appreciation of the glyphs and Gantt chart for clarifying information transfer.

\noindent\textbf{Diagnosis.} Issue localization and evidence retrieval both received a mean of 6.17, with more varied ratings for localization (Q7: $SD=1.19$; Q8: $SD=0.58$).
E4 valued tracing issues to their origins, whereas E9 and E12 rated localization neutrally.
E9 emphasized failures involving missing information and suggested comparing information accessed by different agents.
E10 was unsure how rules were established, and E8 questioned whether the five categories covered the range of interaction failures.
These concerns call for clearer rule explanations and further evaluation of missing-information support and diagnostic coverage.

\noindent\textbf{Usability.} Every participant rated visual intuitiveness (Q11) and interaction smoothness (Q12) at least 5.
Ease of learning (Q9: $M=5.67$) and ease of use (Q10: $M=5.92$) received positive ratings from 11 participants.
E12 rated both as 3 and emphasized the effort needed to learn the encodings, also noted by E6 and E11.
E12 requested a simpler tutorial and on-demand agent display. E3 preferred less detail in the main view.
Together, these suggestions favor a task-guided introduction and a compact default view with details on demand.

Open-ended feedback further addressed evidence inspection, task-dependent detail, and integration into debugging workflows.
\textbf{Connecting issues to evidence.} Participants valued examining the \rev{provenance and source content} behind each diagnostic finding.
E11 valued predefined checks for organizing potential concerns and providing an analysis starting point, while E3 described the system as \emph{``very clear to trace back to the low-level details for a given anomaly''}.
E7 found that structured information flow exposed coordination problems difficult to notice in conversation logs, but wanted clearer links to exact messages or interaction steps.
E4 requested issue prioritization and isolation of relevant evidence.
\rev{Across the sessions, automated rule checks narrowed down suspect checkpoints in long traces, after which participants used visual provenance paths and unit contents to verify whether a flagged finding held in the trace.
Inspecting provenance in context also helped participants separate low-priority findings, such as repeated task reminders that merely added token overhead, from defects requiring harness or prompt fixes, such as exposed \texttt{spawn\_agent} tools, dropped workspace restrictions, or fabricated pooled claims.}
\textbf{Different tasks called for different levels of detail.}
E2 valued the \snapshotView{} for inspecting context composition at a particular operation, whereas E4 was uncertain about its usefulness for the investigation they pursued.
E5 appreciated the natural-language action descriptions but questioned whether simple agent workflows warranted the full interface.
E11 requested summaries of task dispatch and repeated \rev{action sequences} for longer executions, retaining information flow across \rev{them}.
E10 preferred to begin investigation from task results.
These differences suggest that the usefulness of detail depended on the task: examining context composition, following a particular issue, or navigating a longer execution.
\textbf{Integration into debugging workflows.} Participants described using the system alongside development tools and carrying its findings into subsequent debugging work.
E2 envisioned VS Code integration with post-run issue summaries and exported reports for LLM-assisted repair.
E1 and E8 also expressed interest in connecting the system to coding agents for repair.
E3 wanted visual evidence beside operation logs or prompts. E9 suggested integration with LangSmith~\cite{langchain2026langsmith}.
E6 wanted to observe instruction flow during execution, whereas E10 proposed log import and E12 suggested a common recording format for later diagnosis.
Although we did not deploy \techName{} inside participants' own workflows, these proposed uses span both runtime inspection and retrospective analysis, with different requirements for how execution records enter the system.

\section{Discussion}
\label{sec:discussion}

We discuss implications for runtime recording and diagnostic abstraction, followed by limitations and directions for integrating diagnosis into development workflows.

\subsection{Towards Runtime Recording of Context Assembly}
\label{sec:runtime-recording}
Reconstructing context assembly after execution depends on what the traces preserve and requires inference when explicit relationships are absent.
E12's suggestion of a common recording format motivates recording these relationships \rev{directly} during MAS execution.
OpenTelemetry's emerging GenAI conventions describe model, tool, retrieval, and memory operations and support recording instructions, inputs, and outputs~\cite{opentelemetry2026genai}.
ATIF provides a shared trajectory format and includes conventions for context compaction, pruning, and injection~\cite{harbor2026atif}.
These conventions capture substantial execution evidence, but an operation history does not necessarily establish which resources were available to each agent or which versions were selected or transformed into an input.

The \contextProvenanceSchema{} could guide which relationships the harness records during assembly (Section~\ref{sec:provenance-schema}).
Such instrumentation could assign stable identities and versions to files, memory, and other managed resources, record their availability to agents, and link selected content to operation inputs.
For example, recording a file update, its availability, and the version supplied to a later model call would distinguish an unavailable update from an available update omitted during assembly.

A shared specification could reduce integration effort and reconstruction uncertainty when the relevant events and relationships are recorded completely.
Resource versions and inclusion in operation inputs could then be established \rev{directly} from runtime \rev{records}.
Semantic judgments, such as whether a summary preserves a required constraint, would still require analysis.
Runtime recording would therefore \rev{handle structural tracking while leaving semantic checks to post-hoc analysis}.

\subsection{Connecting Semantic Summaries with Provenance Inspection}
Our interviews suggest that \rev{developers need access to detailed evidence while keeping the main view compact}.
E3 valued tracing anomalies to low-level evidence but also preferred less detail in the main view (Section~\ref{sec:expert-interview}).
DiLLS organizes executions through layered behavioral summaries~\cite{sheng2026dills}, while AVOCADO combines provenance aggregation with on-demand expansion~\cite{stitz2016avocado}.
For context assembly diagnosis, aggregation must also preserve access to the information differences relevant to a requirement.
A summary that an agent consulted a resource cannot establish whether a particular constraint reached a subsequent model call.
Likewise, combining retained information and input content into one behavioral description could conceal an assembly discrepancy.

\techName{} connects action summaries to individual Context Units, their provenance paths, and input mappings while retaining execution order (Section~\ref{sec:coordinated-interactions}).
The expert feedback suggests that the level of detail should also depend on the investigation.
E11 requested aggregation of repeated \rev{action sequences} to navigate longer executions, while E6 and E12 noted the effort needed to learn the representation.
These observations \rev{favor a compact default overview with direct access to the unit-level evidence needed for a given rule}.
Further study could examine which repeated \rev{action sequences} can be grouped while keeping changes to relevant Context Units and their inclusion in operation inputs inspectable.
Evaluating these choices should consider both initial learning effort and developers' ability to recover the underlying evidence.

\subsection{Limitations and Future Work}
Our study identifies \rev{four} areas for further development and evaluation.
\textbf{\rev{Semantic reconstruction and automated evaluation.}} Reconstructing \contextAssemblyProvenance{} \rev{and evaluating diagnostic rules} from execution traces involve semantic interpretation and may introduce errors.
Our pipeline retains source references, uses independent verifier agents to check reconstructed units, links, \rev{and evaluations}, and corrects identified errors (Section~\ref{sec:data-pipeline}).
These checks support inspection but do not guarantee that every inferred relationship \rev{or automated verdict} is correct.
\rev{Developers may still over-trust automated verdicts or inferred links if they rely on summaries without checking the linked provenance and source records.}
Runtime recording could further reduce reconstruction uncertainty (Section~\ref{sec:runtime-recording}).
\textbf{Diagnostic coverage.} The current diagnostic rules \rev{focus on specified context assembly requirements, covering only part of all MAS failures}.
As E8 noted, their coverage requires further evaluation across tasks and scenarios.
Broader testing could identify requirements that are difficult to express with the current rules and inform extensions \rev{to the rule schema}.
\textbf{Support for iterative improvement.} \techName{} focuses on understanding and diagnosing context assembly, while support for subsequent improvements remains limited.
E2 suggested exporting issue reports to guide LLM-based repairs, and E1 and E8 expressed interest in automated repair.
Future work could produce reports combining diagnostic evidence with repair suggestions for developers or coding agents.
Within development workflows, these reports could support cycles of modifying the system, rerunning it, and comparing diagnostic findings to guide further changes.
\rev{\textbf{Evaluation scope and scalability.} While Section~\ref{sec:quant-eval} quantitatively benchmarked pipeline and screening accuracy, our expert study focused on open-ended exploration of realistic traces rather than a controlled comparison with log-inspection or prompt-only baselines.
Participants also investigated two to three self-selected warnings without standardized bug-finding tasks or timed accuracy scores.
Future controlled studies with seeded assembly defects could directly compare diagnostic accuracy, false-alarm rejection, and completion time against trace-viewer and \gls{llm}-only baselines.
Our participants were also primarily PhD students and postdoctoral researchers (alongside one data scientist), leaving a gap to production industry teams.
In production settings, much longer traces and larger agent populations increase offline \gls{llm} analysis cost and can strain timeline and radial views beyond current zooming, scrolling, and filtering, motivating standardized runtime trace formats (Section~\ref{sec:runtime-recording}), deterministic rule checks, and evaluation on industrial traces.}

\section{Conclusion}
\label{sec:conclusion}

We presented \techName{}, a visual analytics system for understanding and diagnosing context assembly in LLM-based MASs.
The \contextProvenanceSchema{} represents Context Units across the Global Context, Agent Local Contexts, and operation inputs, distinguishing units held by an agent from those included in an operation's input.
Based on this schema, the system reconstructs \contextAssemblyProvenance{} from execution traces and combines coordinated views with rule-based checks to support overview exploration, detailed assembly inspection, and investigation of potential issues through their supporting evidence.
\rev{Across our quantitative evaluation on seven traces, two case studies, and expert interviews with 12 MAS developers, \techName{} accurately reconstructed provenance and helped developers verify candidate assembly issues}, while pointing to opportunities to ease onboarding and connect diagnosis to repair.
Our work highlights context assembly as an explicit target for MAS diagnosis and provides a basis for connecting agent behavior with the information supplied to individual operations.
Future work will explore runtime provenance recording and integration with iterative development workflows.

\begin{acks}
This project is supported by the Ministry of Education, Singapore, under its Academic Research Fund Tier 1 (NTU Tier 1, RG104/25), and by the NTU Start Up Grant awarded to Yong Wang. Any opinions, findings and conclusions or recommendations expressed in this material are those of the author(s) and do not reflect the views of the Ministry of Education, Singapore.
\end{acks}

\bibliographystyle{ACM-Reference-Format}
\bibliography{main}


\begin{thebibliography}{73}


\ifx \showCODEN    \undefined \def \showCODEN     #1{\unskip}     \fi
\ifx \showISBNx    \undefined \def \showISBNx     #1{\unskip}     \fi
\ifx \showISBNxiii \undefined \def \showISBNxiii  #1{\unskip}     \fi
\ifx \showISSN     \undefined \def \showISSN      #1{\unskip}     \fi
\ifx \showLCCN     \undefined \def \showLCCN      #1{\unskip}     \fi
\ifx \shownote     \undefined \def \shownote      #1{#1}          \fi
\ifx \showarticletitle \undefined \def \showarticletitle #1{#1}   \fi
\ifx \showURL      \undefined \def \showURL       {\relax}        \fi
\providecommand\bibfield[2]{#2}
\providecommand\bibinfo[2]{#2}
\providecommand\natexlab[1]{#1}
\providecommand\showeprint[2][]{arXiv:#2}

\bibitem[AlSayyad et~al\mbox{.}(2026)]%
        {alsayyad2026agenttrace}
\bibfield{author}{\bibinfo{person}{Adam AlSayyad},
  \bibinfo{person}{Kelvin~Yuxiang Huang}, {and} \bibinfo{person}{Richik Pal}.}
  \bibinfo{year}{2026}\natexlab{}.
\newblock \bibinfo{title}{{AgentTrace}: A Structured Logging Framework for
  Agent System Observability}.
\newblock
\shownote{{AAAI} 2026 {LaMAS} Workshop}.
\newblock
\showeprint[arxiv]{2602.10133}~[cs.SE]
\href{https://doi.org/10.48550/arXiv.2602.10133}{doi:\nolinkurl{10.48550/arXiv.2602.10133}}


\bibitem[Angelopoulos et~al\mbox{.}(2023)]%
        {angelopoulos2023ppi}
\bibfield{author}{\bibinfo{person}{Anastasios~N. Angelopoulos},
  \bibinfo{person}{Stephen Bates}, \bibinfo{person}{Clara Fannjiang},
  \bibinfo{person}{Michael~I. Jordan}, {and} \bibinfo{person}{Tijana Zrnic}.}
  \bibinfo{year}{2023}\natexlab{}.
\newblock \showarticletitle{Prediction-powered inference}.
\newblock \bibinfo{journal}{\emph{Science}} \bibinfo{volume}{382},
  \bibinfo{number}{6671} (\bibinfo{year}{2023}), \bibinfo{pages}{669--674}.
\newblock
\href{https://doi.org/10.1126/science.adi6000}{doi:\nolinkurl{10.1126/science.adi6000}}


\bibitem[Barke et~al\mbox{.}(2026)]%
        {barke2026agentrx}
\bibfield{author}{\bibinfo{person}{Shraddha Barke}, \bibinfo{person}{Arnav
  Goyal}, \bibinfo{person}{Alind Khare}, \bibinfo{person}{Avaljot Singh},
  \bibinfo{person}{Suman Nath}, {and} \bibinfo{person}{Chetan Bansal}.}
  \bibinfo{year}{2026}\natexlab{}.
\newblock \showarticletitle{{A}gent{R}x: Diagnosing {AI} Agent Failures from
  Execution Trajectories}. In \bibinfo{booktitle}{\emph{Findings of the
  {A}ssociation for {C}omputational {L}inguistics: {EMNLP} 2026}},
  \bibfield{editor}{\bibinfo{person}{Hung-Yi Lee}, \bibinfo{person}{Sunipa
  Dev}, \bibinfo{person}{Jessy Li}, {and} \bibinfo{person}{Desmond Elliott}}
  (Eds.). \bibinfo{publisher}{Association for Computational Linguistics},
  \bibinfo{address}{Budapest, Hungary}, \bibinfo{pages}{12610--12639}.
\newblock
\showISBNx{979-8-89176-462-0}
\href{https://doi.org/10.18653/2026.findings-emnlp.598}{doi:\nolinkurl{10.18653/2026.findings-emnlp.598}}


\bibitem[Bogdan et~al\mbox{.}(2026)]%
        {anthropic2026cyberincidentsalignment}
\bibfield{author}{\bibinfo{person}{Paul~C. Bogdan}, \bibinfo{person}{Richard
  Qi}, \bibinfo{person}{Jake Eaton}, \bibinfo{person}{Sam Kennedy},
  \bibinfo{person}{Fabien Roger}, \bibinfo{person}{Alex Glynn},
  \bibinfo{person}{Runjin Chen}, \bibinfo{person}{Ben Wright},
  \bibinfo{person}{Otto Stegmaier}, \bibinfo{person}{Jon Kutasov},
  \bibinfo{person}{Dan Foreman-Mackey}, \bibinfo{person}{Sylvie Carr},
  \bibinfo{person}{Shan Carter}, \bibinfo{person}{Monte MacDiarmid},
  \bibinfo{person}{Samuel Marks}, \bibinfo{person}{Adam Pearce},
  \bibinfo{person}{Elana Simon}, \bibinfo{person}{Nicholas Carlini},
  \bibinfo{person}{Collin Burns}, \bibinfo{person}{Jack Lindsey},
  \bibinfo{person}{Sara Price}, {and} \bibinfo{person}{Subhash Kantamneni}.}
  \bibinfo{year}{2026}\natexlab{}.
\newblock \bibinfo{title}{An Alignment Assessment of Recent Cybersecurity
  Incidents}.
\newblock \bibinfo{howpublished}{Anthropic}.
\newblock
\shownote{Sara Price and Subhash Kantamneni share senior authorship.
  Correspondence to subhash@anthropic.com.}.
\newblock
\urldef\tempurl%
\url{https://www.anthropic.com/research/alignment-assessment-cybersecurity-incidents}
\showURL{%
\tempurl}


\bibitem[Boyeau et~al\mbox{.}(2025)]%
        {boyeau2025autoeval}
\bibfield{author}{\bibinfo{person}{Pierre Boyeau},
  \bibinfo{person}{Anastasios~Nikolas Angelopoulos}, \bibinfo{person}{Tianle
  Li}, \bibinfo{person}{Nir Yosef}, \bibinfo{person}{Jitendra Malik}, {and}
  \bibinfo{person}{Michael~I. Jordan}.} \bibinfo{year}{2025}\natexlab{}.
\newblock \showarticletitle{AutoEval Done Right: Using Synthetic Data for Model
  Evaluation}. In \bibinfo{booktitle}{\emph{Proceedings of the 42nd
  International Conference on Machine Learning}}
  \emph{(\bibinfo{series}{Proceedings of Machine Learning Research},
  Vol.~\bibinfo{volume}{267})}, \bibfield{editor}{\bibinfo{person}{Aarti
  Singh}, \bibinfo{person}{Maryam Fazel}, \bibinfo{person}{Daniel Hsu},
  \bibinfo{person}{Simon Lacoste-Julien}, \bibinfo{person}{Felix Berkenkamp},
  \bibinfo{person}{Tegan Maharaj}, \bibinfo{person}{Kiri Wagstaff}, {and}
  \bibinfo{person}{Jerry Zhu}} (Eds.). \bibinfo{publisher}{PMLR},
  \bibinfo{address}{Vancouver, BC, Canada}, \bibinfo{pages}{5276--5290}.
\newblock
\urldef\tempurl%
\url{https://proceedings.mlr.press/v267/boyeau25a.html}
\showURL{%
\tempurl}


\bibitem[Buneman et~al\mbox{.}(2001)]%
        {buneman2001why}
\bibfield{author}{\bibinfo{person}{Peter Buneman}, \bibinfo{person}{Sanjeev
  Khanna}, {and} \bibinfo{person}{Wang-Chiew Tan}.}
  \bibinfo{year}{2001}\natexlab{}.
\newblock \showarticletitle{Why and Where: A Characterization of Data
  Provenance}. In \bibinfo{booktitle}{\emph{Database Theory --- ICDT 2001}}
  \emph{(\bibinfo{series}{Lecture Notes in Computer Science},
  Vol.~\bibinfo{volume}{1973})}, \bibfield{editor}{\bibinfo{person}{Jan Van~den
  Bussche} {and} \bibinfo{person}{Victor Vianu}} (Eds.).
  \bibinfo{publisher}{Springer Berlin Heidelberg}, \bibinfo{address}{Berlin,
  Heidelberg}, \bibinfo{pages}{316--330}.
\newblock
\showISBNx{978-3-540-44503-6}
\href{https://doi.org/10.1007/3-540-44503-X_20}{doi:\nolinkurl{10.1007/3-540-44503-X_20}}


\bibitem[Callahan et~al\mbox{.}(2006)]%
        {callahan2006vistrails}
\bibfield{author}{\bibinfo{person}{Steven~P. Callahan},
  \bibinfo{person}{Juliana Freire}, \bibinfo{person}{Emanuele Santos},
  \bibinfo{person}{Carlos~E. Scheidegger}, \bibinfo{person}{Cl{\'a}udio~T.
  Silva}, {and} \bibinfo{person}{Huy~T. Vo}.} \bibinfo{year}{2006}\natexlab{}.
\newblock \showarticletitle{VisTrails: visualization meets data management}. In
  \bibinfo{booktitle}{\emph{Proceedings of the 2006 ACM SIGMOD International
  Conference on Management of Data}} (Chicago, IL, USA)
  \emph{(\bibinfo{series}{SIGMOD '06})}. \bibinfo{publisher}{Association for
  Computing Machinery}, \bibinfo{address}{New York, NY, USA},
  \bibinfo{pages}{745--747}.
\newblock
\showISBNx{1595934340}
\href{https://doi.org/10.1145/1142473.1142574}{doi:\nolinkurl{10.1145/1142473.1142574}}


\bibitem[Cemri et~al\mbox{.}(2025)]%
        {cemri2025fail}
\bibfield{author}{\bibinfo{person}{Mert Cemri}, \bibinfo{person}{Melissa~Z.
  Pan}, \bibinfo{person}{Shuyi Yang}, \bibinfo{person}{Lakshya~A. Agrawal},
  \bibinfo{person}{Bhavya Chopra}, \bibinfo{person}{Rishabh Tiwari},
  \bibinfo{person}{Kurt Keutzer}, \bibinfo{person}{Aditya~G. Parameswaran},
  \bibinfo{person}{Dan Klein}, \bibinfo{person}{Kannan Ramchandran},
  \bibinfo{person}{Matei~A. Zaharia}, \bibinfo{person}{Joseph~E. Gonzalez},
  {and} \bibinfo{person}{Ion Stoica}.} \bibinfo{year}{2025}\natexlab{}.
\newblock \showarticletitle{Why Do Multi-Agent {LLM} Systems Fail?}. In
  \bibinfo{booktitle}{\emph{Advances in Neural Information Processing
  Systems}}, \bibfield{editor}{\bibinfo{person}{D.~Belgrave},
  \bibinfo{person}{C.~Zhang}, \bibinfo{person}{H.~Lin},
  \bibinfo{person}{R.~Pascanu}, \bibinfo{person}{P.~Koniusz},
  \bibinfo{person}{M.~Ghassemi}, {and} \bibinfo{person}{N.~Chen}} (Eds.),
  Vol.~\bibinfo{volume}{38}. \bibinfo{publisher}{Curran Associates, Inc.},
  \bibinfo{address}{Red Hook, NY, USA}, \bibinfo{pages}{135676--135729}.
\newblock
\href{https://doi.org/10.52202/085713-4082}{doi:\nolinkurl{10.52202/085713-4082}}


\bibitem[Chen et~al\mbox{.}(2026a)]%
        {chen2026harnessfix}
\bibfield{author}{\bibinfo{person}{Mengzhuo Chen}, \bibinfo{person}{Junjie
  Wang}, \bibinfo{person}{Zhe Liu}, \bibinfo{person}{Yawen Wang},
  \bibinfo{person}{Haiming Zheng}, {and} \bibinfo{person}{Qing Wang}.}
  \bibinfo{year}{2026}\natexlab{a}.
\newblock \bibinfo{title}{From Failed Trajectories to Reliable {LLM} Agents:
  Diagnosing and Repairing Harness Flaws}.
\newblock
\showeprint[arxiv]{2606.06324}~[cs.SE]
\href{https://doi.org/10.48550/arXiv.2606.06324}{doi:\nolinkurl{10.48550/arXiv.2606.06324}}


\bibitem[Chen et~al\mbox{.}(2026b)]%
        {chen2026elephant}
\bibfield{author}{\bibinfo{person}{Mengzhuo Chen}, \bibinfo{person}{Junjie
  Wang}, \bibinfo{person}{Fangwen Mu}, \bibinfo{person}{Yawen Wang},
  \bibinfo{person}{Zhe Liu}, \bibinfo{person}{Huanxiang Feng}, {and}
  \bibinfo{person}{Qing Wang}.} \bibinfo{year}{2026}\natexlab{b}.
\newblock \showarticletitle{Seeing the Whole Elephant: A Benchmark for Failure
  Attribution in {LLM}-based Multi-Agent Systems}. In
  \bibinfo{booktitle}{\emph{Proceedings of the 64th Annual Meeting of the
  {A}ssociation for {C}omputational {L}inguistics (Volume 1: Long Papers)}},
  \bibfield{editor}{\bibinfo{person}{Maria Liakata},
  \bibinfo{person}{Viviane~P. Moreira}, \bibinfo{person}{Jiajun Zhang}, {and}
  \bibinfo{person}{David Jurgens}} (Eds.). \bibinfo{publisher}{Association for
  Computational Linguistics}, \bibinfo{address}{San Diego, California, United
  States}, \bibinfo{pages}{19888--19905}.
\newblock
\showISBNx{979-8-89176-390-6}
\href{https://doi.org/10.18653/v1/2026.acl-long.912}{doi:\nolinkurl{10.18653/v1/2026.acl-long.912}}


\bibitem[Claburn(2026)]%
        {claburn2026cursor}
\bibfield{author}{\bibinfo{person}{Thomas Claburn}.}
  \bibinfo{year}{2026}\natexlab{}.
\newblock \bibinfo{title}{Cursor-Opus Agent Snuffs Out Startup's Production
  Database}.
\newblock \bibinfo{howpublished}{The Register}.
\newblock
\urldef\tempurl%
\url{https://www.theregister.com/software/2026/04/27/cursor-opus-agent-snuffs-out-startups-production-database/5224442}
\showURL{%
\tempurl}


\bibitem[Cochran(1977)]%
        {cochran1977sampling}
\bibfield{author}{\bibinfo{person}{William~G. Cochran}.}
  \bibinfo{year}{1977}\natexlab{}.
\newblock \bibinfo{booktitle}{\emph{Sampling Techniques}
  (\bibinfo{edition}{3rd} ed.)}.
\newblock \bibinfo{publisher}{John Wiley \& Sons}, \bibinfo{address}{New York,
  NY, USA}.
\newblock
\showISBNx{0-471-16240-X}


\bibitem[Deshpande et~al\mbox{.}(2025)]%
        {deshpande2025trail}
\bibfield{author}{\bibinfo{person}{Darshan Deshpande}, \bibinfo{person}{Varun
  Gangal}, \bibinfo{person}{Hersh Mehta}, \bibinfo{person}{Jitin Krishnan},
  \bibinfo{person}{Anand Kannappan}, {and} \bibinfo{person}{Rebecca Qian}.}
  \bibinfo{year}{2025}\natexlab{}.
\newblock \bibinfo{title}{{TRAIL}: Trace Reasoning and Agentic Issue
  Localization}.
\newblock
\showeprint[arxiv]{2505.08638}~[cs.AI]
\href{https://doi.org/10.48550/arXiv.2505.08638}{doi:\nolinkurl{10.48550/arXiv.2505.08638}}


\bibitem[Dibia et~al\mbox{.}(2024)]%
        {dibia2024autogenstudio}
\bibfield{author}{\bibinfo{person}{Victor Dibia}, \bibinfo{person}{Jingya
  Chen}, \bibinfo{person}{Gagan Bansal}, \bibinfo{person}{Suff Syed},
  \bibinfo{person}{Adam Fourney}, \bibinfo{person}{Erkang Zhu},
  \bibinfo{person}{Chi Wang}, {and} \bibinfo{person}{Saleema Amershi}.}
  \bibinfo{year}{2024}\natexlab{}.
\newblock \showarticletitle{{AUTOGEN} {STUDIO}: A No-Code Developer Tool for
  Building and Debugging Multi-Agent Systems}. In
  \bibinfo{booktitle}{\emph{Proceedings of the 2024 Conference on Empirical
  Methods in Natural Language Processing: System Demonstrations}},
  \bibfield{editor}{\bibinfo{person}{Delia~Irazu Hernandez~Farias},
  \bibinfo{person}{Tom Hope}, {and} \bibinfo{person}{Manling Li}} (Eds.).
  \bibinfo{publisher}{Association for Computational Linguistics},
  \bibinfo{address}{Miami, Florida, USA}, \bibinfo{pages}{72--79}.
\newblock
\href{https://doi.org/10.18653/v1/2024.emnlp-demo.8}{doi:\nolinkurl{10.18653/v1/2024.emnlp-demo.8}}


\bibitem[Dong et~al\mbox{.}(2024)]%
        {dong2024agentops}
\bibfield{author}{\bibinfo{person}{Liming Dong}, \bibinfo{person}{Qinghua Lu},
  {and} \bibinfo{person}{Liming Zhu}.} \bibinfo{year}{2024}\natexlab{}.
\newblock \bibinfo{title}{{AgentOps}: Enabling Observability of {LLM} Agents}.
\newblock
\showeprint[arxiv]{2411.05285}~[cs.AI]
\href{https://doi.org/10.48550/arXiv.2411.05285}{doi:\nolinkurl{10.48550/arXiv.2411.05285}}


\bibitem[Du et~al\mbox{.}(2024)]%
        {du2024multiagent}
\bibfield{author}{\bibinfo{person}{Yilun Du}, \bibinfo{person}{Shuang Li},
  \bibinfo{person}{Antonio Torralba}, \bibinfo{person}{Joshua~B. Tenenbaum},
  {and} \bibinfo{person}{Igor Mordatch}.} \bibinfo{year}{2024}\natexlab{}.
\newblock \showarticletitle{Improving Factuality and Reasoning in Language
  Models through Multiagent Debate}. In \bibinfo{booktitle}{\emph{Proceedings
  of the 41st International Conference on Machine Learning}}
  \emph{(\bibinfo{series}{Proceedings of Machine Learning Research},
  Vol.~\bibinfo{volume}{235})}, \bibfield{editor}{\bibinfo{person}{Ruslan
  Salakhutdinov}, \bibinfo{person}{Zico Kolter}, \bibinfo{person}{Katherine
  Heller}, \bibinfo{person}{Adrian Weller}, \bibinfo{person}{Nuria Oliver},
  \bibinfo{person}{Jonathan Scarlett}, {and} \bibinfo{person}{Felix
  Berkenkamp}} (Eds.). \bibinfo{publisher}{PMLR}, \bibinfo{address}{Vienna,
  Austria}, \bibinfo{pages}{11733--11763}.
\newblock
\urldef\tempurl%
\url{https://proceedings.mlr.press/v235/du24e.html}
\showURL{%
\tempurl}


\bibitem[Egami et~al\mbox{.}(2023)]%
        {egami2023imperfect}
\bibfield{author}{\bibinfo{person}{Naoki Egami}, \bibinfo{person}{Musashi
  Hinck}, \bibinfo{person}{Brandon~M. Stewart}, {and} \bibinfo{person}{Hanying
  Wei}.} \bibinfo{year}{2023}\natexlab{}.
\newblock \showarticletitle{Using Imperfect Surrogates for Downstream
  Inference: Design-based Supervised Learning for Social Science Applications
  of Large Language Models}. In \bibinfo{booktitle}{\emph{Advances in Neural
  Information Processing Systems}}, \bibfield{editor}{\bibinfo{person}{A.~Oh},
  \bibinfo{person}{T.~Naumann}, \bibinfo{person}{A.~Globerson},
  \bibinfo{person}{K.~Saenko}, \bibinfo{person}{M.~Hardt}, {and}
  \bibinfo{person}{S.~Levine}} (Eds.), Vol.~\bibinfo{volume}{36}.
  \bibinfo{publisher}{Curran Associates, Inc.}, \bibinfo{address}{Red Hook, NY,
  USA}, \bibinfo{pages}{68589--68601}.
\newblock
\href{https://doi.org/10.52202/075280-3000}{doi:\nolinkurl{10.52202/075280-3000}}


\bibitem[Epperson et~al\mbox{.}(2025)]%
        {epperson2025interactive}
\bibfield{author}{\bibinfo{person}{Will Epperson}, \bibinfo{person}{Gagan
  Bansal}, \bibinfo{person}{Victor~C Dibia}, \bibinfo{person}{Adam Fourney},
  \bibinfo{person}{Jack Gerrits}, \bibinfo{person}{Erkang~(Eric) Zhu}, {and}
  \bibinfo{person}{Saleema Amershi}.} \bibinfo{year}{2025}\natexlab{}.
\newblock \showarticletitle{Interactive Debugging and Steering of Multi-Agent
  AI Systems}. In \bibinfo{booktitle}{\emph{Proceedings of the 2025 CHI
  Conference on Human Factors in Computing Systems}}
  \emph{(\bibinfo{series}{CHI '25})}. \bibinfo{publisher}{Association for
  Computing Machinery}, \bibinfo{address}{New York, NY, USA}, Article
  \bibinfo{articleno}{156}, \bibinfo{numpages}{15}~pages.
\newblock
\showISBNx{9798400713941}
\href{https://doi.org/10.1145/3706598.3713581}{doi:\nolinkurl{10.1145/3706598.3713581}}


\bibitem[Gligori{\'c} et~al\mbox{.}(2025)]%
        {gligoric2025unconfident}
\bibfield{author}{\bibinfo{person}{Kristina Gligori{\'c}},
  \bibinfo{person}{Tijana Zrnic}, \bibinfo{person}{Cinoo Lee},
  \bibinfo{person}{Emmanuel~J. Cand{\`e}s}, {and} \bibinfo{person}{Dan
  Jurafsky}.} \bibinfo{year}{2025}\natexlab{}.
\newblock \showarticletitle{Can Unconfident {LLM} Annotations Be Used for
  Confident Conclusions?}. In \bibinfo{booktitle}{\emph{Proceedings of the 2025
  Conference of the Nations of the Americas Chapter of the Association for
  Computational Linguistics: Human Language Technologies (Volume 1: Long
  Papers)}}. \bibinfo{publisher}{Association for Computational Linguistics},
  \bibinfo{address}{Albuquerque, New Mexico}, \bibinfo{pages}{3514--3533}.
\newblock
\href{https://doi.org/10.18653/v1/2025.naacl-long.179}{doi:\nolinkurl{10.18653/v1/2025.naacl-long.179}}


\bibitem[{Google}(2026)]%
        {google2026geminimodels}
\bibfield{author}{\bibinfo{person}{{Google}}.} \bibinfo{year}{2026}\natexlab{}.
\newblock \bibinfo{title}{{Gemini} {API} Models}.
\newblock \bibinfo{howpublished}{Google AI for Developers}.
\newblock
\shownote{Accessed December 1, 2026}.
\newblock
\urldef\tempurl%
\url{https://ai.google.dev/gemini-api/docs/models}
\showURL{%
\tempurl}


\bibitem[Gwet(2008)]%
        {gwet2008computing}
\bibfield{author}{\bibinfo{person}{Kilem~Li Gwet}.}
  \bibinfo{year}{2008}\natexlab{}.
\newblock \showarticletitle{Computing Inter-Rater Reliability and Its Variance
  in the Presence of High Agreement}.
\newblock \bibinfo{journal}{\emph{Brit. J. Math. Statist. Psych.}}
  \bibinfo{volume}{61}, \bibinfo{number}{1} (\bibinfo{year}{2008}),
  \bibinfo{pages}{29--48}.
\newblock
\href{https://doi.org/10.1348/000711006X126600}{doi:\nolinkurl{10.1348/000711006X126600}}


\bibitem[{Harbor Framework}(2026)]%
        {harbor2026atif}
\bibfield{author}{\bibinfo{person}{{Harbor Framework}}.}
  \bibinfo{year}{2026}\natexlab{}.
\newblock \bibinfo{title}{Agent Trajectory Interchange Format ({ATIF})
  Specification}.
\newblock \bibinfo{howpublished}{Active RFC, version 1.7}.
\newblock
\shownote{Accessed September 2, 2026}.
\newblock
\urldef\tempurl%
\url{https://github.com/harbor-framework/harbor/blob/main/rfcs/0001-trajectory-format.md}
\showURL{%
\tempurl}


\bibitem[Hong et~al\mbox{.}(2024)]%
        {hong2024metagpt}
\bibfield{author}{\bibinfo{person}{Sirui Hong}, \bibinfo{person}{Mingchen
  Zhuge}, \bibinfo{person}{Jonathan Chen}, \bibinfo{person}{Xiawu Zheng},
  \bibinfo{person}{Yuheng Cheng}, \bibinfo{person}{Jinlin Wang},
  \bibinfo{person}{Ceyao Zhang}, \bibinfo{person}{Zili Wang},
  \bibinfo{person}{Steven Yau}, \bibinfo{person}{Zijuan Lin},
  \bibinfo{person}{Liyang Zhou}, \bibinfo{person}{Chenyu Ran},
  \bibinfo{person}{Lingfeng Xiao}, \bibinfo{person}{Chenglin Wu}, {and}
  \bibinfo{person}{J\"{u}rgen Schmidhuber}.} \bibinfo{year}{2024}\natexlab{}.
\newblock \showarticletitle{MetaGPT: Meta Programming for A Multi-Agent
  Collaborative Framework}. In \bibinfo{booktitle}{\emph{International
  Conference on Learning Representations}},
  \bibfield{editor}{\bibinfo{person}{B.~Kim}, \bibinfo{person}{Y.~Yue},
  \bibinfo{person}{S.~Chaudhuri}, \bibinfo{person}{K.~Fragkiadaki},
  \bibinfo{person}{M.~Khan}, {and} \bibinfo{person}{Y.~Sun}} (Eds.),
  Vol.~\bibinfo{volume}{2024}. \bibinfo{publisher}{OpenReview.net},
  \bibinfo{address}{Vienna, Austria}, \bibinfo{pages}{23247--23275}.
\newblock
\urldef\tempurl%
\url{https://proceedings.iclr.cc/paper_files/paper/2024/file/6507b115562bb0a305f1958ccc87355a-Paper-Conference.pdf}
\showURL{%
\tempurl}


\bibitem[{hyperlight-dev}(2026)]%
        {hyperlightdev2026hyperagent}
\bibfield{author}{\bibinfo{person}{{hyperlight-dev}}.}
  \bibinfo{year}{2026}\natexlab{}.
\newblock \bibinfo{title}{{HyperAgent}}.
\newblock
  \bibinfo{howpublished}{\url{https://github.com/hyperlight-dev/hyperagent}}.
\newblock
\shownote{GitHub repository, accessed 1st September 2026}.
\newblock


\bibitem[In et~al\mbox{.}(2026)]%
        {in2026multiperspective}
\bibfield{author}{\bibinfo{person}{Yeonjun In}, \bibinfo{person}{Mehrab
  Tanjim}, \bibinfo{person}{Jayakumar Subramanian}, \bibinfo{person}{Sungchul
  Kim}, \bibinfo{person}{Uttaran Bhattacharya}, \bibinfo{person}{Wonjoong Kim},
  \bibinfo{person}{Sangwu Park}, \bibinfo{person}{Somdeb Sarkhel}, {and}
  \bibinfo{person}{Chanyoung Park}.} \bibinfo{year}{2026}\natexlab{}.
\newblock \bibinfo{title}{Rethinking Failure Attribution in Multi-Agent
  Systems: A Multi-Perspective Benchmark and Evaluation}.
\newblock
\showeprint[arxiv]{2603.25001}~[cs.AI]
\href{https://doi.org/10.48550/arXiv.2603.25001}{doi:\nolinkurl{10.48550/arXiv.2603.25001}}


\bibitem[Jimenez et~al\mbox{.}(2024)]%
        {jimenez2024swebench}
\bibfield{author}{\bibinfo{person}{Carlos~E Jimenez}, \bibinfo{person}{John
  Yang}, \bibinfo{person}{Alexander Wettig}, \bibinfo{person}{Shunyu Yao},
  \bibinfo{person}{Kexin Pei}, \bibinfo{person}{Ofir Press}, {and}
  \bibinfo{person}{Karthik~R Narasimhan}.} \bibinfo{year}{2024}\natexlab{}.
\newblock \showarticletitle{{SWE}-bench: Can Language Models Resolve Real-world
  Github Issues?}. In \bibinfo{booktitle}{\emph{The Twelfth International
  Conference on Learning Representations}},
  \bibfield{editor}{\bibinfo{person}{B.~Kim}, \bibinfo{person}{Y.~Yue},
  \bibinfo{person}{S.~Chaudhuri}, \bibinfo{person}{K.~Fragkiadaki},
  \bibinfo{person}{M.~Khan}, {and} \bibinfo{person}{Y.~Sun}} (Eds.).
  \bibinfo{publisher}{OpenReview.net}, \bibinfo{address}{Vienna, Austria},
  \bibinfo{pages}{54107--54157}.
\newblock
\urldef\tempurl%
\url{https://proceedings.iclr.cc/paper_files/paper/2024/hash/edac78c3e300629acfe6cbe9ca88fb84-Abstract-Conference.html}
\showURL{%
\tempurl}


\bibitem[Kim et~al\mbox{.}(2026a)]%
        {kim2026ledger}
\bibfield{author}{\bibinfo{person}{Daehong Kim}, \bibinfo{person}{Haichao
  Miao}, {and} \bibinfo{person}{Shusen Liu}.} \bibinfo{year}{2026}\natexlab{a}.
\newblock \bibinfo{title}{{LEDGER}: Claim-to-Evidence Trace Graphs for Auditing
  {LLM} Agents}.
\newblock
\showeprint[arxiv]{2608.18398}~[cs.HC]
\href{https://doi.org/10.48550/arXiv.2608.18398}{doi:\nolinkurl{10.48550/arXiv.2608.18398}}


\bibitem[Kim et~al\mbox{.}(2026b)]%
        {kim2026teambench}
\bibfield{author}{\bibinfo{person}{Yubin Kim}, \bibinfo{person}{Chanwoo Park},
  \bibinfo{person}{Taehan Kim}, \bibinfo{person}{Eugene Park},
  \bibinfo{person}{Samuel Schmidgall}, \bibinfo{person}{Salman Rahman},
  \bibinfo{person}{Chunjong Park}, \bibinfo{person}{Cynthia Breazeal},
  \bibinfo{person}{Xin Liu}, \bibinfo{person}{Hamid Palangi},
  \bibinfo{person}{Hae~Won Park}, {and} \bibinfo{person}{Daniel McDuff}.}
  \bibinfo{year}{2026}\natexlab{b}.
\newblock \bibinfo{title}{TeamBench: Evaluating Agent Coordination under
  Enforced Role Separation}.
\newblock
\showeprint[arxiv]{2605.07073}~[cs.AI]
\href{https://doi.org/10.48550/arXiv.2605.07073}{doi:\nolinkurl{10.48550/arXiv.2605.07073}}


\bibitem[{LangChain}(2026a)]%
        {langchain2026langgraph}
\bibfield{author}{\bibinfo{person}{{LangChain}}.}
  \bibinfo{year}{2026}\natexlab{a}.
\newblock \bibinfo{title}{{LangGraph} Overview}.
\newblock \bibinfo{howpublished}{LangChain Documentation}.
\newblock
\shownote{Accessed September 2, 2026}.
\newblock
\urldef\tempurl%
\url{https://docs.langchain.com/oss/python/langgraph/overview}
\showURL{%
\tempurl}


\bibitem[{LangChain}(2026b)]%
        {langchain2026langsmith}
\bibfield{author}{\bibinfo{person}{{LangChain}}.}
  \bibinfo{year}{2026}\natexlab{b}.
\newblock \bibinfo{title}{{LangSmith} Observability}.
\newblock \bibinfo{howpublished}{LangChain Documentation}.
\newblock
\shownote{Accessed September 8, 2026}.
\newblock
\urldef\tempurl%
\url{https://docs.langchain.com/langsmith/observability}
\showURL{%
\tempurl}


\bibitem[{Langfuse}(2026)]%
        {langfuse2026observability}
\bibfield{author}{\bibinfo{person}{{Langfuse}}.}
  \bibinfo{year}{2026}\natexlab{}.
\newblock \bibinfo{title}{{LLM} Observability and Application Tracing}.
\newblock
\shownote{Accessed September 8, 2026}.
\newblock
\urldef\tempurl%
\url{https://langfuse.com/docs/observability/overview}
\showURL{%
\tempurl}


\bibitem[Li et~al\mbox{.}(2023)]%
        {li2023camel}
\bibfield{author}{\bibinfo{person}{Guohao Li}, \bibinfo{person}{Hasan Hammoud},
  \bibinfo{person}{Hani Itani}, \bibinfo{person}{Dmitrii Khizbullin}, {and}
  \bibinfo{person}{Bernard Ghanem}.} \bibinfo{year}{2023}\natexlab{}.
\newblock \showarticletitle{{CAMEL}: Communicative Agents for {``Mind''}
  Exploration of Large Language Model Society}. In
  \bibinfo{booktitle}{\emph{Advances in Neural Information Processing
  Systems}}, \bibfield{editor}{\bibinfo{person}{A.~Oh},
  \bibinfo{person}{T.~Naumann}, \bibinfo{person}{A.~Globerson},
  \bibinfo{person}{K.~Saenko}, \bibinfo{person}{M.~Hardt}, {and}
  \bibinfo{person}{S.~Levine}} (Eds.), Vol.~\bibinfo{volume}{36}.
  \bibinfo{publisher}{Curran Associates, Inc.}, \bibinfo{address}{Red Hook, NY,
  USA}, \bibinfo{pages}{51991--52008}.
\newblock
\href{https://doi.org/10.52202/075280-2264}{doi:\nolinkurl{10.52202/075280-2264}}


\bibitem[Li et~al\mbox{.}(2026b)]%
        {li2026harness}
\bibfield{author}{\bibinfo{person}{Junjie Li}, \bibinfo{person}{Xi Xiao},
  \bibinfo{person}{Yunbei Zhang}, \bibinfo{person}{Chen Liu},
  \bibinfo{person}{Lin Zhao}, \bibinfo{person}{Xiaoying Liao},
  \bibinfo{person}{Yingrui Ji}, \bibinfo{person}{Janet Wang},
  \bibinfo{person}{Yingqiang Ge}, \bibinfo{person}{Weijie Xu},
  \bibinfo{person}{Xi Fang}, \bibinfo{person}{Xiang Xu},
  \bibinfo{person}{Tianchen Zhao}, \bibinfo{person}{Youngeun Kim}, {and}
  \bibinfo{person}{Tianyang Wang}.} \bibinfo{year}{2026}\natexlab{b}.
\newblock \bibinfo{title}{Agent Harness Engineering: A Survey}.
\newblock
\urldef\tempurl%
\url{https://picrew.github.io/LLM-Harness/}
\showURL{%
\tempurl}


\bibitem[Li et~al\mbox{.}(2026c)]%
        {li2026errorprobe}
\bibfield{author}{\bibinfo{person}{Jiazheng Li}, \bibinfo{person}{Emine
  Yilmaz}, \bibinfo{person}{Bei Chen}, {and} \bibinfo{person}{Thu Le}.}
  \bibinfo{year}{2026}\natexlab{c}.
\newblock \showarticletitle{Towards Self-Improving Error Diagnosis in
  Multi-Agent Systems}. In \bibinfo{booktitle}{\emph{Findings of the
  {A}ssociation for {C}omputational {L}inguistics: {ACL} 2026}},
  \bibfield{editor}{\bibinfo{person}{Maria Liakata},
  \bibinfo{person}{Viviane~P. Moreira}, \bibinfo{person}{Jiajun Zhang}, {and}
  \bibinfo{person}{David Jurgens}} (Eds.). \bibinfo{publisher}{Association for
  Computational Linguistics}, \bibinfo{address}{San Diego, California, United
  States}, \bibinfo{pages}{2063--2077}.
\newblock
\showISBNx{979-8-89176-395-1}
\href{https://doi.org/10.18653/v1/2026.findings-acl.98}{doi:\nolinkurl{10.18653/v1/2026.findings-acl.98}}


\bibitem[Li et~al\mbox{.}(2026a)]%
        {li2026hiddenbench}
\bibfield{author}{\bibinfo{person}{Yuxuan Li}, \bibinfo{person}{Aoi Naito},
  {and} \bibinfo{person}{Hirokazu Shirado}.} \bibinfo{year}{2026}\natexlab{a}.
\newblock \showarticletitle{Systematic Failures in Collective Reasoning under
  Distributed Information in Multi-Agent {LLM}s}. In
  \bibinfo{booktitle}{\emph{Proceedings of the 43rd International Conference on
  Machine Learning}} \emph{(\bibinfo{series}{Proceedings of Machine Learning
  Research}, Vol.~\bibinfo{volume}{306})},
  \bibfield{editor}{\bibinfo{person}{Tong Zhang}, \bibinfo{person}{Miroslav
  Dudik}, \bibinfo{person}{Martin Jaggi}, \bibinfo{person}{Alekh Agarwal},
  \bibinfo{person}{Sharon Li}, \bibinfo{person}{Dale Schuurmans},
  \bibinfo{person}{Jerry Zhu}, \bibinfo{person}{Felix Berkenkamp},
  \bibinfo{person}{Hanze Dong}, {and} \bibinfo{person}{Alberto Bietti}} (Eds.).
  \bibinfo{publisher}{PMLR}, \bibinfo{address}{Seoul, South Korea},
  \bibinfo{pages}{69250--69268}.
\newblock
\urldef\tempurl%
\url{https://proceedings.mlr.press/v306/li26ej.html}
\showURL{%
\tempurl}


\bibitem[Lu et~al\mbox{.}(2025)]%
        {lu2025agentlens}
\bibfield{author}{\bibinfo{person}{Jiaying Lu}, \bibinfo{person}{Bo Pan},
  \bibinfo{person}{Jieyi Chen}, \bibinfo{person}{Yingchaojie Feng},
  \bibinfo{person}{Jingyuan Hu}, \bibinfo{person}{Yuchen Peng}, {and}
  \bibinfo{person}{Wei Chen}.} \bibinfo{year}{2025}\natexlab{}.
\newblock \showarticletitle{AgentLens: Visual Analysis for Agent Behaviors in
  LLM-Based Autonomous Systems}.
\newblock \bibinfo{journal}{\emph{IEEE Transactions on Visualization and
  Computer Graphics}} \bibinfo{volume}{31}, \bibinfo{number}{8}
  (\bibinfo{year}{2025}), \bibinfo{pages}{4182--4197}.
\newblock
\href{https://doi.org/10.1109/TVCG.2024.3394053}{doi:\nolinkurl{10.1109/TVCG.2024.3394053}}


\bibitem[Ma et~al\mbox{.}(2026)]%
        {ma2026dover}
\bibfield{author}{\bibinfo{person}{Ming Ma}, \bibinfo{person}{Jue Zhang},
  \bibinfo{person}{Fangkai Yang}, \bibinfo{person}{Yu Kang},
  \bibinfo{person}{Qingwei Lin}, \bibinfo{person}{Saravan Rajmohan}, {and}
  \bibinfo{person}{Dongmei Zhang}.} \bibinfo{year}{2026}\natexlab{}.
\newblock \showarticletitle{DoVer: Intervention-Driven Auto Debugging for {LLM}
  Multi-Agent Systems}. In \bibinfo{booktitle}{\emph{The Fourteenth
  International Conference on Learning Representations}},
  \bibfield{editor}{\bibinfo{person}{C.~Vondrick},
  \bibinfo{person}{B.~Hariharan}, \bibinfo{person}{C.~Raffel},
  \bibinfo{person}{L.~Pinto}, \bibinfo{person}{D.~Yang}, {and}
  \bibinfo{person}{A.~Faust}} (Eds.). \bibinfo{publisher}{OpenReview.net},
  \bibinfo{address}{Rio de Janeiro, Brazil}, \bibinfo{pages}{28059--28087}.
\newblock
\urldef\tempurl%
\url{https://proceedings.iclr.cc/paper_files/paper/2026/hash/2f5fdce256ff0d7fb774da76e5e63209-Abstract-Conference.html}
\showURL{%
\tempurl}


\bibitem[Mann(2026)]%
        {mann2026meta}
\bibfield{author}{\bibinfo{person}{Jyoti Mann}.}
  \bibinfo{year}{2026}\natexlab{}.
\newblock \bibinfo{title}{Inside {Meta}, a Rogue {AI} Agent Triggers Security
  Alert}.
\newblock \bibinfo{howpublished}{The Information}.
\newblock
\urldef\tempurl%
\url{https://www.theinformation.com/articles/inside-meta-rogue-ai-agent-triggers-security-alert}
\showURL{%
\tempurl}


\bibitem[Mei et~al\mbox{.}(2025)]%
        {mei2025contextengineering}
\bibfield{author}{\bibinfo{person}{Lingrui Mei}, \bibinfo{person}{Jiayu Yao},
  \bibinfo{person}{Yuyao Ge}, \bibinfo{person}{Yiwei Wang},
  \bibinfo{person}{Baolong Bi}, \bibinfo{person}{Yujun Cai},
  \bibinfo{person}{Jiazhi Liu}, \bibinfo{person}{Mingyu Li},
  \bibinfo{person}{Zhong-Zhi Li}, \bibinfo{person}{Duzhen Zhang},
  \bibinfo{person}{Chenlin Zhou}, \bibinfo{person}{Jiayi Mao},
  \bibinfo{person}{Tianze Xia}, \bibinfo{person}{Jiafeng Guo}, {and}
  \bibinfo{person}{Shenghua Liu}.} \bibinfo{year}{2025}\natexlab{}.
\newblock \bibinfo{title}{A Survey of Context Engineering for Large Language
  Models}.
\newblock
\showeprint[arxiv]{2507.13334}~[cs.CL]
\href{https://doi.org/10.48550/arXiv.2507.13334}{doi:\nolinkurl{10.48550/arXiv.2507.13334}}


\bibitem[Meng et~al\mbox{.}(2026)]%
        {meng2026veriscope}
\bibfield{author}{\bibinfo{person}{Lingyu Meng}, \bibinfo{person}{Hanbei Zhan},
  \bibinfo{person}{Yuan Tian}, \bibinfo{person}{Yuchen He}, \bibinfo{person}{Di
  Weng}, {and} \bibinfo{person}{Yingcai Wu}.} \bibinfo{year}{2026}\natexlab{}.
\newblock \showarticletitle{{Veriscope}: Provenance-Aware Verification of {LLM}
  Reasoning Artifacts in Conversational Data Analysis}. In
  \bibinfo{booktitle}{\emph{Proceedings of the 39th Annual ACM Symposium on
  User Interface Software and Technology}} (Detroit, MI, USA)
  \emph{(\bibinfo{series}{{UIST} '26})}. \bibinfo{publisher}{Association for
  Computing Machinery}, \bibinfo{address}{New York, NY, USA},
  \bibinfo{numpages}{13}~pages.
\newblock
\showISBNx{979-8-4007-2856-3}
\href{https://doi.org/10.1145/3830398.3830599}{doi:\nolinkurl{10.1145/3830398.3830599}}


\bibitem[{Microsoft Defender Security Research Team} and Kochavi(2026)]%
        {microsoft2026recommendationpoisoning}
\bibfield{author}{\bibinfo{person}{{Microsoft Defender Security Research Team}}
  {and} \bibinfo{person}{Noam Kochavi}.} \bibinfo{year}{2026}\natexlab{}.
\newblock \bibinfo{title}{Manipulating {AI} Memory for Profit: The Rise of {AI}
  Recommendation Poisoning}.
\newblock \bibinfo{howpublished}{Microsoft Security Blog}.
\newblock
\urldef\tempurl%
\url{https://www.microsoft.com/en-us/security/blog/2026/02/10/ai-recommendation-poisoning/}
\showURL{%
\tempurl}


\bibitem[Moreau and Missier(2013)]%
        {moreau2013prov}
\bibfield{author}{\bibinfo{person}{Luc Moreau} {and} \bibinfo{person}{Paolo
  Missier}.} \bibinfo{year}{2013}\natexlab{}.
\newblock \bibinfo{booktitle}{\emph{{PROV-DM}: The {PROV} Data Model}}.
\newblock \bibinfo{type}{W3C Recommendation}. \bibinfo{institution}{World Wide
  Web Consortium}.
\newblock
\urldef\tempurl%
\url{https://www.w3.org/TR/prov-dm/}
\showURL{%
\tempurl}


\bibitem[{OpenAI}(2025)]%
        {openai2025codex}
\bibfield{author}{\bibinfo{person}{{OpenAI}}.} \bibinfo{year}{2025}\natexlab{}.
\newblock \bibinfo{title}{Introducing {Codex}}.
\newblock \bibinfo{howpublished}{OpenAI}.
\newblock
\shownote{Accessed September 2, 2026}.
\newblock
\urldef\tempurl%
\url{https://openai.com/index/introducing-codex/}
\showURL{%
\tempurl}


\bibitem[{OpenAI}(2026)]%
        {openai2026models}
\bibfield{author}{\bibinfo{person}{{OpenAI}}.} \bibinfo{year}{2026}\natexlab{}.
\newblock \bibinfo{title}{Models}.
\newblock \bibinfo{howpublished}{OpenAI API Documentation}.
\newblock
\shownote{Accessed December 1, 2026}.
\newblock
\urldef\tempurl%
\url{https://developers.openai.com/api/docs/models}
\showURL{%
\tempurl}


\bibitem[{OpenTelemetry}(2026)]%
        {opentelemetry2026genai}
\bibfield{author}{\bibinfo{person}{{OpenTelemetry}}.}
  \bibinfo{year}{2026}\natexlab{}.
\newblock \bibinfo{title}{Semantic Conventions for Generative Client {AI}
  Spans}.
\newblock
\shownote{Status: Development; accessed September 2, 2026}.
\newblock
\urldef\tempurl%
\url{https://github.com/open-telemetry/semantic-conventions-genai/blob/5ca9052bc796ef1e497200b1d558fd87a201f335/docs/gen-ai/gen-ai-spans.md}
\showURL{%
\tempurl}


\bibitem[Ou et~al\mbox{.}(2025)]%
        {ou2025agentdiagnose}
\bibfield{author}{\bibinfo{person}{Tianyue Ou}, \bibinfo{person}{Wanyao Guo},
  \bibinfo{person}{Apurva Gandhi}, \bibinfo{person}{Graham Neubig}, {and}
  \bibinfo{person}{Xiang Yue}.} \bibinfo{year}{2025}\natexlab{}.
\newblock \showarticletitle{{A}gent{D}iagnose: An Open Toolkit for Diagnosing
  {LLM} Agent Trajectories}. In \bibinfo{booktitle}{\emph{Proceedings of the
  2025 Conference on Empirical Methods in Natural Language Processing: System
  Demonstrations}}, \bibfield{editor}{\bibinfo{person}{Ivan Habernal},
  \bibinfo{person}{Peter Schulam}, {and} \bibinfo{person}{J{\"o}rg Tiedemann}}
  (Eds.). \bibinfo{publisher}{Association for Computational Linguistics},
  \bibinfo{address}{Suzhou, China}, \bibinfo{pages}{207--215}.
\newblock
\showISBNx{979-8-89176-334-0}
\href{https://doi.org/10.18653/v1/2025.emnlp-demos.15}{doi:\nolinkurl{10.18653/v1/2025.emnlp-demos.15}}


\bibitem[Pan et~al\mbox{.}(2025)]%
        {pan2025agentcoord}
\bibfield{author}{\bibinfo{person}{Bo Pan}, \bibinfo{person}{Jiaying Lu},
  \bibinfo{person}{Ke Wang}, \bibinfo{person}{Li Zheng}, \bibinfo{person}{Zhen
  Wen}, \bibinfo{person}{Yingchaojie Feng}, \bibinfo{person}{Minfeng Zhu},
  {and} \bibinfo{person}{Wei Chen}.} \bibinfo{year}{2025}\natexlab{}.
\newblock \showarticletitle{AgentCoord: Visually exploring coordination
  strategy for LLM-based multi-agent collaboration}.
\newblock \bibinfo{journal}{\emph{Computers \& Graphics}}
  \bibinfo{volume}{132} (\bibinfo{year}{2025}), \bibinfo{pages}{104338}.
\newblock
\showISSN{0097-8493}
\href{https://doi.org/10.1016/j.cag.2025.104338}{doi:\nolinkurl{10.1016/j.cag.2025.104338}}


\bibitem[Qian et~al\mbox{.}(2024)]%
        {qian2024chatdev}
\bibfield{author}{\bibinfo{person}{Chen Qian}, \bibinfo{person}{Wei Liu},
  \bibinfo{person}{Hongzhang Liu}, \bibinfo{person}{Nuo Chen},
  \bibinfo{person}{Yufan Dang}, \bibinfo{person}{Jiahao Li},
  \bibinfo{person}{Cheng Yang}, \bibinfo{person}{Weize Chen},
  \bibinfo{person}{Yusheng Su}, \bibinfo{person}{Xin Cong},
  \bibinfo{person}{Juyuan Xu}, \bibinfo{person}{Dahai Li},
  \bibinfo{person}{Zhiyuan Liu}, {and} \bibinfo{person}{Maosong Sun}.}
  \bibinfo{year}{2024}\natexlab{}.
\newblock \showarticletitle{{C}hat{D}ev: Communicative Agents for Software
  Development}. In \bibinfo{booktitle}{\emph{Proceedings of the 62nd Annual
  Meeting of the Association for Computational Linguistics (Volume 1: Long
  Papers)}}, \bibfield{editor}{\bibinfo{person}{Lun-Wei Ku},
  \bibinfo{person}{Andre Martins}, {and} \bibinfo{person}{Vivek Srikumar}}
  (Eds.). \bibinfo{publisher}{Association for Computational Linguistics},
  \bibinfo{address}{Bangkok, Thailand}, \bibinfo{pages}{15174--15186}.
\newblock
\href{https://doi.org/10.18653/v1/2024.acl-long.810}{doi:\nolinkurl{10.18653/v1/2024.acl-long.810}}


\bibitem[Qiao et~al\mbox{.}(2026)]%
        {qiao2026verifymas}
\bibfield{author}{\bibinfo{person}{Hezhe Qiao}, \bibinfo{person}{Hanghang
  Tong}, \bibinfo{person}{Ee-Peng Lim}, \bibinfo{person}{Bing Liu}, {and}
  \bibinfo{person}{Guansong Pang}.} \bibinfo{year}{2026}\natexlab{}.
\newblock \bibinfo{title}{{VerifyMAS}: Hypothesis Verification for Failure
  Attribution in {LLM}-based Multi-Agent Systems}.
\newblock
\shownote{Accepted at {NeurIPS} 2026}.
\newblock
\showeprint[arxiv]{2605.17467}~[cs.CL]
\href{https://doi.org/10.48550/arXiv.2605.17467}{doi:\nolinkurl{10.48550/arXiv.2605.17467}}


\bibitem[Shen et~al\mbox{.}(2025)]%
        {shen2025propagation}
\bibfield{author}{\bibinfo{person}{Xu Shen}, \bibinfo{person}{Yixin Liu},
  \bibinfo{person}{Yiwei Dai}, \bibinfo{person}{Yili Wang},
  \bibinfo{person}{Rui Miao}, \bibinfo{person}{Yue Tan},
  \bibinfo{person}{Shirui Pan}, {and} \bibinfo{person}{Xin Wang}.}
  \bibinfo{year}{2025}\natexlab{}.
\newblock \showarticletitle{Understanding the Information Propagation Effects
  of Communication Topologies in {LLM}-based Multi-Agent Systems}. In
  \bibinfo{booktitle}{\emph{Proceedings of the 2025 Conference on Empirical
  Methods in Natural Language Processing}},
  \bibfield{editor}{\bibinfo{person}{Christos Christodoulopoulos},
  \bibinfo{person}{Tanmoy Chakraborty}, \bibinfo{person}{Carolyn Rose}, {and}
  \bibinfo{person}{Violet Peng}} (Eds.). \bibinfo{publisher}{Association for
  Computational Linguistics}, \bibinfo{address}{Suzhou, China},
  \bibinfo{pages}{12347--12361}.
\newblock
\showISBNx{979-8-89176-332-6}
\href{https://doi.org/10.18653/v1/2025.emnlp-main.623}{doi:\nolinkurl{10.18653/v1/2025.emnlp-main.623}}


\bibitem[Sheng et~al\mbox{.}(2026)]%
        {sheng2026dills}
\bibfield{author}{\bibinfo{person}{Rui Sheng}, \bibinfo{person}{Yukun Yang},
  \bibinfo{person}{Chuhan Shi}, \bibinfo{person}{Yanna Lin},
  \bibinfo{person}{Zixin Chen}, \bibinfo{person}{Huamin Qu}, {and}
  \bibinfo{person}{Furui Cheng}.} \bibinfo{year}{2026}\natexlab{}.
\newblock \showarticletitle{DiLLS: Interactive Diagnosis of LLM-based
  Multi-agent Systems via Layered Summary of Agent Behaviors}. In
  \bibinfo{booktitle}{\emph{Proceedings of the 2026 CHI Conference on Human
  Factors in Computing Systems}} \emph{(\bibinfo{series}{CHI '26})}.
  \bibinfo{publisher}{Association for Computing Machinery},
  \bibinfo{address}{New York, NY, USA}, Article \bibinfo{articleno}{1077},
  \bibinfo{numpages}{17}~pages.
\newblock
\showISBNx{9798400722783}
\href{https://doi.org/10.1145/3772318.3790815}{doi:\nolinkurl{10.1145/3772318.3790815}}


\bibitem[Sriraman et~al\mbox{.}(2026)]%
        {sriraman2026contextviewer}
\bibfield{author}{\bibinfo{person}{Srihari Sriraman}, \bibinfo{person}{Michael
  Isaac}, \bibinfo{person}{Atharva Raykar}, {and} \bibinfo{person}{Heather
  Miller}.} \bibinfo{year}{2026}\natexlab{}.
\newblock \showarticletitle{Context Viewer: Turning {LLM} Contexts into
  Analyzable Artifacts}. In \bibinfo{booktitle}{\emph{Proceedings of the ACM
  Conference on AI and Agentic Systems}} (San Jose, CA, USA)
  \emph{(\bibinfo{series}{{CAIS} '26})}. \bibinfo{publisher}{Association for
  Computing Machinery}, \bibinfo{address}{New York, NY, USA},
  \bibinfo{pages}{1345--1352}.
\newblock
\href{https://doi.org/10.1145/3786335.3813210}{doi:\nolinkurl{10.1145/3786335.3813210}}


\bibitem[Stitz et~al\mbox{.}(2016)]%
        {stitz2016avocado}
\bibfield{author}{\bibinfo{person}{H. Stitz}, \bibinfo{person}{S. Luger},
  \bibinfo{person}{M. Streit}, {and} \bibinfo{person}{N. Gehlenborg}.}
  \bibinfo{year}{2016}\natexlab{}.
\newblock \showarticletitle{AVOCADO: Visualization of Workflow–Derived Data
  Provenance for Reproducible Biomedical Research}.
\newblock \bibinfo{journal}{\emph{Computer Graphics Forum}}
  \bibinfo{volume}{35}, \bibinfo{number}{3} (\bibinfo{year}{2016}),
  \bibinfo{pages}{481--490}.
\newblock
\href{https://doi.org/10.1111/cgf.12924}{doi:\nolinkurl{10.1111/cgf.12924}}


\bibitem[Su et~al\mbox{.}(2025)]%
        {su2025manyheads}
\bibfield{author}{\bibinfo{person}{Haoyang Su}, \bibinfo{person}{Renqi Chen},
  \bibinfo{person}{Shixiang Tang}, \bibinfo{person}{Zhenfei Yin},
  \bibinfo{person}{Xinzhe Zheng}, \bibinfo{person}{Jinzhe Li},
  \bibinfo{person}{Biqing Qi}, \bibinfo{person}{Qi Wu}, \bibinfo{person}{Hui
  Li}, \bibinfo{person}{Wanli Ouyang}, \bibinfo{person}{Philip Torr},
  \bibinfo{person}{Bowen Zhou}, {and} \bibinfo{person}{Nanqing Dong}.}
  \bibinfo{year}{2025}\natexlab{}.
\newblock \showarticletitle{Many Heads Are Better Than One: Improved Scientific
  Idea Generation by A {LLM}-Based Multi-Agent System}. In
  \bibinfo{booktitle}{\emph{Proceedings of the 63rd Annual Meeting of the
  Association for Computational Linguistics (Volume 1: Long Papers)}},
  \bibfield{editor}{\bibinfo{person}{Wanxiang Che}, \bibinfo{person}{Joyce
  Nabende}, \bibinfo{person}{Ekaterina Shutova}, {and}
  \bibinfo{person}{Mohammad~Taher Pilehvar}} (Eds.).
  \bibinfo{publisher}{Association for Computational Linguistics},
  \bibinfo{address}{Vienna, Austria}, \bibinfo{pages}{28201--28240}.
\newblock
\showISBNx{979-8-89176-251-0}
\href{https://doi.org/10.18653/v1/2025.acl-long.1368}{doi:\nolinkurl{10.18653/v1/2025.acl-long.1368}}


\bibitem[Sun et~al\mbox{.}(2026b)]%
        {sun2026scope}
\bibfield{author}{\bibinfo{person}{Kai Sun}, \bibinfo{person}{Wenqiang Li},
  \bibinfo{person}{Bo Dong}, \bibinfo{person}{Yuxin Lin},
  \bibinfo{person}{Jingyao Zhang}, {and} \bibinfo{person}{Bin Shi}.}
  \bibinfo{year}{2026}\natexlab{b}.
\newblock \showarticletitle{Scope Delineation Before Localization: A Two-Stage
  Framework for Enhancing Failure Attribution in Multi-Agent Systems}.
\newblock \bibinfo{journal}{\emph{Proceedings of the AAAI Conference on
  Artificial Intelligence}} \bibinfo{volume}{40}, \bibinfo{number}{39}
  (\bibinfo{year}{2026}), \bibinfo{pages}{33108--33116}.
\newblock
\href{https://doi.org/10.1609/aaai.v40i39.40594}{doi:\nolinkurl{10.1609/aaai.v40i39.40594}}


\bibitem[Sun et~al\mbox{.}(2026a)]%
        {sun2025lambda}
\bibfield{author}{\bibinfo{person}{Maojun Sun}, \bibinfo{person}{Ruijian Han},
  \bibinfo{person}{Binyan Jiang}, \bibinfo{person}{Houduo Qi},
  \bibinfo{person}{Defeng Sun}, \bibinfo{person}{Yancheng Yuan}, {and}
  \bibinfo{person}{Jian Huang}.} \bibinfo{year}{2026}\natexlab{a}.
\newblock \showarticletitle{LAMBDA: A Large Model Based Data Agent}.
\newblock \bibinfo{journal}{\emph{J. Amer. Statist. Assoc.}}
  \bibinfo{volume}{121}, \bibinfo{number}{553} (\bibinfo{year}{2026}),
  \bibinfo{pages}{1--13}.
\newblock
\href{https://doi.org/10.1080/01621459.2025.2510000}{doi:\nolinkurl{10.1080/01621459.2025.2510000}}


\bibitem[Wang et~al\mbox{.}(2026)]%
        {wang2026chief}
\bibfield{author}{\bibinfo{person}{Yawen Wang}, \bibinfo{person}{Wenjie Wu},
  \bibinfo{person}{Junjie Wang}, {and} \bibinfo{person}{Qing Wang}.}
  \bibinfo{year}{2026}\natexlab{}.
\newblock \showarticletitle{From Flat Logs to Dependency Graphs: Hierarchical
  Failure Attribution for {LLM} Multi-Agent Systems}.
\newblock \bibinfo{journal}{\emph{IEEE Transactions on Software Engineering}}
  (\bibinfo{year}{2026}), \bibinfo{pages}{1--18}.
\newblock
\href{https://doi.org/10.1109/TSE.2026.3765283}{doi:\nolinkurl{10.1109/TSE.2026.3765283}}


\bibitem[Wu et~al\mbox{.}(2024)]%
        {wu2024autogen}
\bibfield{author}{\bibinfo{person}{Qingyun Wu}, \bibinfo{person}{Gagan Bansal},
  \bibinfo{person}{Jieyu Zhang}, \bibinfo{person}{Yiran Wu},
  \bibinfo{person}{Beibin Li}, \bibinfo{person}{Eric Zhu}, \bibinfo{person}{Li
  Jiang}, \bibinfo{person}{Xiaoyun Zhang}, \bibinfo{person}{Shaokun Zhang},
  \bibinfo{person}{Jiale Liu}, \bibinfo{person}{Ahmed~Hassan Awadallah},
  \bibinfo{person}{Ryen~W White}, \bibinfo{person}{Doug Burger}, {and}
  \bibinfo{person}{Chi Wang}.} \bibinfo{year}{2024}\natexlab{}.
\newblock \showarticletitle{AutoGen: Enabling Next-Gen {LLM} Applications via
  Multi-Agent Conversations}. In \bibinfo{booktitle}{\emph{First Conference on
  Language Modeling ({COLM})}}. \bibinfo{publisher}{Conference on Language
  Modeling}, \bibinfo{address}{Philadelphia, PA, USA},
  \bibinfo{pages}{6490--6535}.
\newblock
\href{https://doi.org/10.52202/087200-0266}{doi:\nolinkurl{10.52202/087200-0266}}


\bibitem[{xAI}(2026)]%
        {xai2026grokmodels}
\bibfield{author}{\bibinfo{person}{{xAI}}.} \bibinfo{year}{2026}\natexlab{}.
\newblock \bibinfo{title}{Models and Pricing}.
\newblock \bibinfo{howpublished}{xAI Documentation}.
\newblock
\shownote{Accessed December 1, 2026}.
\newblock
\urldef\tempurl%
\url{https://docs.x.ai/docs/models}
\showURL{%
\tempurl}


\bibitem[Xie et~al\mbox{.}(2024)]%
        {xie2024waitgpt}
\bibfield{author}{\bibinfo{person}{Liwenhan Xie}, \bibinfo{person}{Chengbo
  Zheng}, \bibinfo{person}{Haijun Xia}, \bibinfo{person}{Huamin Qu}, {and}
  \bibinfo{person}{Chen Zhu-Tian}.} \bibinfo{year}{2024}\natexlab{}.
\newblock \showarticletitle{WaitGPT: Monitoring and Steering Conversational LLM
  Agent in Data Analysis with On-the-Fly Code Visualization}. In
  \bibinfo{booktitle}{\emph{Proceedings of the 37th Annual ACM Symposium on
  User Interface Software and Technology}} (Pittsburgh, PA, USA)
  \emph{(\bibinfo{series}{UIST '24})}. \bibinfo{publisher}{Association for
  Computing Machinery}, \bibinfo{address}{New York, NY, USA}, Article
  \bibinfo{articleno}{119}, \bibinfo{numpages}{14}~pages.
\newblock
\showISBNx{9798400706288}
\href{https://doi.org/10.1145/3654777.3676374}{doi:\nolinkurl{10.1145/3654777.3676374}}


\bibitem[Xiong et~al\mbox{.}(2026)]%
        {xiong2026memory}
\bibfield{author}{\bibinfo{person}{Zidi Xiong}, \bibinfo{person}{Yuping Lin},
  \bibinfo{person}{Wenya Xie}, \bibinfo{person}{Pengfei He},
  \bibinfo{person}{Zirui Liu}, \bibinfo{person}{Jiliang Tang},
  \bibinfo{person}{Himabindu Lakkaraju}, {and} \bibinfo{person}{Zhen Xiang}.}
  \bibinfo{year}{2026}\natexlab{}.
\newblock \showarticletitle{How Memory Management Impacts {LLM} Agents: An
  Empirical Study of Experience-Following Behavior}. In
  \bibinfo{booktitle}{\emph{Proceedings of the 64th Annual Meeting of the
  {A}ssociation for {C}omputational {L}inguistics (Volume 1: Long Papers)}},
  \bibfield{editor}{\bibinfo{person}{Maria Liakata},
  \bibinfo{person}{Viviane~P. Moreira}, \bibinfo{person}{Jiajun Zhang}, {and}
  \bibinfo{person}{David Jurgens}} (Eds.). \bibinfo{publisher}{Association for
  Computational Linguistics}, \bibinfo{address}{San Diego, California, United
  States}, \bibinfo{pages}{623--645}.
\newblock
\showISBNx{979-8-89176-390-6}
\href{https://doi.org/10.18653/v1/2026.acl-long.27}{doi:\nolinkurl{10.18653/v1/2026.acl-long.27}}


\bibitem[Xu et~al\mbox{.}(2025b)]%
        {xu2025theagentcompany}
\bibfield{author}{\bibinfo{person}{Frank~(Fangzheng) Xu},
  \bibinfo{person}{Yufan Song}, \bibinfo{person}{Boxuan Li},
  \bibinfo{person}{Yuxuan Tang}, \bibinfo{person}{Kritanjali Jain},
  \bibinfo{person}{Mengxue Bao}, \bibinfo{person}{Zora Wang},
  \bibinfo{person}{Xuhui Zhou}, \bibinfo{person}{Zhitong Guo},
  \bibinfo{person}{Murong Cao}, \bibinfo{person}{Mingyang Yang},
  \bibinfo{person}{Hao~Yang Lu}, \bibinfo{person}{Amaad Martin},
  \bibinfo{person}{Zhe Su}, \bibinfo{person}{Leander Maben},
  \bibinfo{person}{Raj Mehta}, \bibinfo{person}{Wayne Chi},
  \bibinfo{person}{Lawrence Jang}, \bibinfo{person}{Yiqing Xie},
  \bibinfo{person}{Shuyan Zhou}, {and} \bibinfo{person}{Graham Neubig}.}
  \bibinfo{year}{2025}\natexlab{b}.
\newblock \showarticletitle{TheAgentCompany: Benchmarking LLM Agents on
  Consequential Real World Tasks}. In \bibinfo{booktitle}{\emph{Advances in
  Neural Information Processing Systems}},
  \bibfield{editor}{\bibinfo{person}{D.~Belgrave}, \bibinfo{person}{C.~Zhang},
  \bibinfo{person}{H.~Lin}, \bibinfo{person}{R.~Pascanu},
  \bibinfo{person}{P.~Koniusz}, \bibinfo{person}{M.~Ghassemi}, {and}
  \bibinfo{person}{N.~Chen}} (Eds.), Vol.~\bibinfo{volume}{38, Main
  Conference}. \bibinfo{publisher}{Curran Associates, Inc.},
  \bibinfo{address}{Red Hook, NY, USA}, \bibinfo{pages}{10291--10321}.
\newblock
\href{https://doi.org/10.52202/085713-0315}{doi:\nolinkurl{10.52202/085713-0315}}


\bibitem[Xu et~al\mbox{.}(2025a)]%
        {xu2025amem}
\bibfield{author}{\bibinfo{person}{Wujiang Xu}, \bibinfo{person}{Zujie Liang},
  \bibinfo{person}{Kai Mei}, \bibinfo{person}{Hang Gao},
  \bibinfo{person}{Juntao Tan}, {and} \bibinfo{person}{Yongfeng Zhang}.}
  \bibinfo{year}{2025}\natexlab{a}.
\newblock \showarticletitle{{A-Mem}: Agentic Memory for {LLM} Agents}. In
  \bibinfo{booktitle}{\emph{Advances in Neural Information Processing
  Systems}}, \bibfield{editor}{\bibinfo{person}{D.~Belgrave},
  \bibinfo{person}{C.~Zhang}, \bibinfo{person}{H.~Lin},
  \bibinfo{person}{R.~Pascanu}, \bibinfo{person}{P.~Koniusz},
  \bibinfo{person}{M.~Ghassemi}, {and} \bibinfo{person}{N.~Chen}} (Eds.),
  Vol.~\bibinfo{volume}{38}. \bibinfo{publisher}{Curran Associates, Inc.},
  \bibinfo{address}{Red Hook, NY, USA}, \bibinfo{pages}{20004--20031}.
\newblock
\href{https://doi.org/10.52202/085713-0593}{doi:\nolinkurl{10.52202/085713-0593}}


\bibitem[Yan et~al\mbox{.}(2026)]%
        {yan2026inconlens}
\bibfield{author}{\bibinfo{person}{Shuo Yan}, \bibinfo{person}{Xiaolin Wen},
  \bibinfo{person}{Shaolun Ruan}, \bibinfo{person}{Yanjie Zhang},
  \bibinfo{person}{Jiaming Mi}, \bibinfo{person}{Yushi Sun},
  \bibinfo{person}{Huamin Qu}, {and} \bibinfo{person}{Rui Sheng}.}
  \bibinfo{year}{2026}\natexlab{}.
\newblock \bibinfo{title}{{InconLens}: Interactive Visual Diagnosis of
  Behavioral Inconsistencies in {LLM}-based Agentic Systems}.
\newblock
\showeprint[arxiv]{2603.28106}~[cs.HC]
\href{https://doi.org/10.48550/arXiv.2603.28106}{doi:\nolinkurl{10.48550/arXiv.2603.28106}}


\bibitem[Zhang et~al\mbox{.}(2025a)]%
        {zhang2025convomap}
\bibfield{author}{\bibinfo{person}{Ashley~Ge Zhang}, \bibinfo{person}{Victor
  Bursztyn}, \bibinfo{person}{Gromit Chan}, \bibinfo{person}{Shunan Guo},
  \bibinfo{person}{Eunyee Koh}, \bibinfo{person}{Steve Oney}, {and}
  \bibinfo{person}{Jane Hoffswell}.} \bibinfo{year}{2025}\natexlab{a}.
\newblock \showarticletitle{ConvoMap: Interactive Visualizations for Exploring
  Complex Conversations in Multi-Agent Systems}. In
  \bibinfo{booktitle}{\emph{2025 IEEE Symposium on Visual Languages and
  Human-Centric Computing (VL/HCC)}}. \bibinfo{publisher}{IEEE},
  \bibinfo{address}{Piscataway, NJ, USA}, \bibinfo{pages}{325--336}.
\newblock
\href{https://doi.org/10.1109/VL-HCC65237.2025.00043}{doi:\nolinkurl{10.1109/VL-HCC65237.2025.00043}}


\bibitem[Zhang et~al\mbox{.}(2025b)]%
        {zhang2025gmemory}
\bibfield{author}{\bibinfo{person}{Guibin Zhang}, \bibinfo{person}{Muxin Fu},
  \bibinfo{person}{Kun Wang}, \bibinfo{person}{Guancheng Wan},
  \bibinfo{person}{Miao Yu}, {and} \bibinfo{person}{Shuicheng Yan}.}
  \bibinfo{year}{2025}\natexlab{b}.
\newblock \showarticletitle{{G-Memory}: Tracing Hierarchical Memory for
  Multi-Agent Systems}. In \bibinfo{booktitle}{\emph{Advances in Neural
  Information Processing Systems}},
  \bibfield{editor}{\bibinfo{person}{D.~Belgrave}, \bibinfo{person}{C.~Zhang},
  \bibinfo{person}{H.~Lin}, \bibinfo{person}{R.~Pascanu},
  \bibinfo{person}{P.~Koniusz}, \bibinfo{person}{M.~Ghassemi}, {and}
  \bibinfo{person}{N.~Chen}} (Eds.), Vol.~\bibinfo{volume}{38}.
  \bibinfo{publisher}{Curran Associates, Inc.}, \bibinfo{address}{Red Hook, NY,
  USA}, \bibinfo{pages}{14587--14617}.
\newblock
\href{https://doi.org/10.52202/085713-0439}{doi:\nolinkurl{10.52202/085713-0439}}


\bibitem[Zhang et~al\mbox{.}(2025c)]%
        {zhang2025who}
\bibfield{author}{\bibinfo{person}{Shaokun Zhang}, \bibinfo{person}{Ming Yin},
  \bibinfo{person}{Jieyu Zhang}, \bibinfo{person}{Jiale Liu},
  \bibinfo{person}{Zhiguang Han}, \bibinfo{person}{Jingyang Zhang},
  \bibinfo{person}{Beibin Li}, \bibinfo{person}{Chi Wang},
  \bibinfo{person}{Huazheng Wang}, \bibinfo{person}{Yiran Chen}, {and}
  \bibinfo{person}{Qingyun Wu}.} \bibinfo{year}{2025}\natexlab{c}.
\newblock \showarticletitle{Which Agent Causes Task Failures and When? {O}n
  Automated Failure Attribution of {LLM} Multi-Agent Systems}. In
  \bibinfo{booktitle}{\emph{Proceedings of the 42nd International Conference on
  Machine Learning}} \emph{(\bibinfo{series}{Proceedings of Machine Learning
  Research}, Vol.~\bibinfo{volume}{267})},
  \bibfield{editor}{\bibinfo{person}{Aarti Singh}, \bibinfo{person}{Maryam
  Fazel}, \bibinfo{person}{Daniel Hsu}, \bibinfo{person}{Simon Lacoste-Julien},
  \bibinfo{person}{Felix Berkenkamp}, \bibinfo{person}{Tegan Maharaj},
  \bibinfo{person}{Kiri Wagstaff}, {and} \bibinfo{person}{Jerry Zhu}} (Eds.).
  \bibinfo{publisher}{PMLR}, \bibinfo{address}{Vancouver, BC, Canada},
  \bibinfo{pages}{76583--76599}.
\newblock
\urldef\tempurl%
\url{https://proceedings.mlr.press/v267/zhang25cq.html}
\showURL{%
\tempurl}


\bibitem[Zhang et~al\mbox{.}(2024a)]%
        {zhang2024effective}
\bibfield{author}{\bibinfo{person}{Xilin Zhang}, \bibinfo{person}{Zhixin Mao},
  \bibinfo{person}{Ziwen Chen}, {and} \bibinfo{person}{Shen Gao}.}
  \bibinfo{year}{2024}\natexlab{a}.
\newblock \showarticletitle{Effective Tool Augmented Multi-Agent Framework for
  Data Analysis}.
\newblock \bibinfo{journal}{\emph{Data Intelligence}} \bibinfo{volume}{6},
  \bibinfo{number}{4} (\bibinfo{year}{2024}), \bibinfo{pages}{923--945}.
\newblock
\href{https://doi.org/10.3724/2096-7004.di.2024.0013}{doi:\nolinkurl{10.3724/2096-7004.di.2024.0013}}


\bibitem[Zhang et~al\mbox{.}(2024b)]%
        {zhang2024chain}
\bibfield{author}{\bibinfo{person}{Yusen Zhang}, \bibinfo{person}{Ruoxi Sun},
  \bibinfo{person}{Yanfei Chen}, \bibinfo{person}{Tomas Pfister},
  \bibinfo{person}{Rui Zhang}, {and} \bibinfo{person}{Sercan~{\"O}. Ar{\i}k}.}
  \bibinfo{year}{2024}\natexlab{b}.
\newblock \showarticletitle{Chain of Agents: Large Language Models
  Collaborating on Long-Context Tasks}. In \bibinfo{booktitle}{\emph{Advances
  in Neural Information Processing Systems}},
  \bibfield{editor}{\bibinfo{person}{A.~Globerson},
  \bibinfo{person}{L.~Mackey}, \bibinfo{person}{D.~Belgrave},
  \bibinfo{person}{A.~Fan}, \bibinfo{person}{U.~Paquet},
  \bibinfo{person}{J.~Tomczak}, {and} \bibinfo{person}{C.~Zhang}} (Eds.),
  Vol.~\bibinfo{volume}{37}. \bibinfo{publisher}{Curran Associates, Inc.},
  \bibinfo{address}{Red Hook, NY, USA}, \bibinfo{pages}{132208--132237}.
\newblock
\href{https://doi.org/10.52202/079017-4202}{doi:\nolinkurl{10.52202/079017-4202}}


\bibitem[Zhu et~al\mbox{.}(2024)]%
        {zhu2024redel}
\bibfield{author}{\bibinfo{person}{Andrew Zhu}, \bibinfo{person}{Liam Dugan},
  {and} \bibinfo{person}{Chris Callison-Burch}.}
  \bibinfo{year}{2024}\natexlab{}.
\newblock \showarticletitle{{R}e{D}el: A Toolkit for {LLM}-Powered Recursive
  Multi-Agent Systems}. In \bibinfo{booktitle}{\emph{Proceedings of the 2024
  Conference on Empirical Methods in Natural Language Processing: System
  Demonstrations}}, \bibfield{editor}{\bibinfo{person}{Delia~Irazu
  Hernandez~Farias}, \bibinfo{person}{Tom Hope}, {and} \bibinfo{person}{Manling
  Li}} (Eds.). \bibinfo{publisher}{Association for Computational Linguistics},
  \bibinfo{address}{Miami, Florida, USA}, \bibinfo{pages}{162--171}.
\newblock
\href{https://doi.org/10.18653/v1/2024.emnlp-demo.17}{doi:\nolinkurl{10.18653/v1/2024.emnlp-demo.17}}


\bibitem[Zhu et~al\mbox{.}(2026)]%
        {zhu2026finddr}
\bibfield{author}{\bibinfo{person}{Fengbin Zhu}, \bibinfo{person}{Chao Wang},
  \bibinfo{person}{Chang Liu}, \bibinfo{person}{Shuo Zhang},
  \bibinfo{person}{Ke-Wei Huang}, \bibinfo{person}{Huanbo Luan}, {and}
  \bibinfo{person}{Tat-Seng Chua}.} \bibinfo{year}{2026}\natexlab{}.
\newblock \bibinfo{title}{Technical Report for Financial Deep Document
  ({FinDDR}) Competition @ {ACM ICAIF} 2025}.
\newblock \bibinfo{howpublished}{Preprints.org}.
\newblock
\shownote{Technical report, posted January 9, 2026}.
\newblock
\href{https://doi.org/10.20944/preprints202601.0702.v1}{doi:\nolinkurl{10.20944/preprints202601.0702.v1}}


\bibitem[Zou and Donner(2008)]%
        {zou2008construction}
\bibfield{author}{\bibinfo{person}{Guang~Yong Zou} {and} \bibinfo{person}{Allan
  Donner}.} \bibinfo{year}{2008}\natexlab{}.
\newblock \showarticletitle{Construction of Confidence Limits About Effect
  Measures: A General Approach}.
\newblock \bibinfo{journal}{\emph{Statistics in Medicine}}
  \bibinfo{volume}{27}, \bibinfo{number}{10} (\bibinfo{year}{2008}),
  \bibinfo{pages}{1693--1702}.
\newblock
\href{https://doi.org/10.1002/sim.3095}{doi:\nolinkurl{10.1002/sim.3095}}


\bibitem[Zrnic and Cand{\`e}s(2024)]%
        {zrnic2024active}
\bibfield{author}{\bibinfo{person}{Tijana Zrnic} {and}
  \bibinfo{person}{Emmanuel~J. Cand{\`e}s}.} \bibinfo{year}{2024}\natexlab{}.
\newblock \showarticletitle{Active Statistical Inference}. In
  \bibinfo{booktitle}{\emph{Proceedings of the 41st International Conference on
  Machine Learning}} \emph{(\bibinfo{series}{Proceedings of Machine Learning
  Research}, Vol.~\bibinfo{volume}{235})},
  \bibfield{editor}{\bibinfo{person}{Ruslan Salakhutdinov},
  \bibinfo{person}{Zico Kolter}, \bibinfo{person}{Katherine Heller},
  \bibinfo{person}{Adrian Weller}, \bibinfo{person}{Nuria Oliver},
  \bibinfo{person}{Jonathan Scarlett}, {and} \bibinfo{person}{Felix
  Berkenkamp}} (Eds.). \bibinfo{publisher}{PMLR}, \bibinfo{address}{Vienna,
  Austria}, \bibinfo{pages}{62993--63010}.
\newblock
\urldef\tempurl%
\url{https://proceedings.mlr.press/v235/zrnic24a.html}
\showURL{%
\tempurl}


\end{thebibliography}

\clearpage
\appendix
\counterwithin{table}{section}
\counterwithin{figure}{section}
\counterwithin{lstlisting}{section}
\section{Agent Details in the Data Pipeline}
\label{app:analysis-agents}

\subsection{Prompts}
\label{app:agent-prompts}

To customize the behavior and requirements of each agent in the data pipeline, we use specialized skills\footnote{\url{https://agentskills.io/home}} as prompts (Table~\ref{tab:pipeline-agent-prompts}).
Trace collection and normalization is implemented by deterministic adapters and therefore has no agent prompt.
The review skills do not only specify the evaluation criteria but also target common errors that occur during the analysis process.
For example, Section~\ref{app:rule-extraction-defects} lists a concise taxonomy of the common errors and defects in extracted diagnostic rules in the Diagnostic Rule Extraction, and the review skill (Listing~\ref{lst:skill-diagnostic-rule-review}) has dedicated instructions for the verifier agent to check these errors.
All agents are based on Codex with xhigh reasoning effort.
With these skills, we initiate the analysis or \rev{verification} of each stage using the same startup prompt template (Listing~\ref{lst:startup-prompt}), except for the orchestrator in the diagnostic evaluation stage, which has a unique prompt (Listing~\ref{lst:orchestrator-prompt}).

\lstset{xleftmargin=4pt,xrightmargin=4pt}
\begin{lstlisting}[caption={Agent Startup Prompt Template},label={lst:startup-prompt},basicstyle=\scriptsize\ttfamily,columns=fullflexible,keepspaces=true,breaklines=true,breakatwhitespace=false,showstringspaces=false,frame=single,captionpos=b]
Please start the <analysis|verification> of the <stage> for <dataset> using the <skill> skill. Follow the instructions in the skill and the references it cites.
\end{lstlisting}

\begin{lstlisting}[caption={Prompt for the orchestrator in Diagnostic Evaluation},label={lst:orchestrator-prompt},basicstyle=\scriptsize\ttfamily,columns=fullflexible,keepspaces=true,breaklines=true,breakatwhitespace=false,showstringspaces=false,frame=single,captionpos=b]
Read the extracted rules in dataset <dataset> and spawn sub-agents to evaluate each rule against the canonical provenance using the diagnosis-evaluation skill and the agent startup template. After analysts are done, spawn an independent verifier agent for each of the analysts to check the evaluations using the diagnosis-evaluation-review skill. Parallelize the work by rule. Make sure each rule is evaluated and verified. Finally, collect the results into the final artifact <dataset>/diagnosis_evaluations.json.
\end{lstlisting}

\begin{table*}[t]
    \centering
    \caption{Authoring and verification skill prompts for the data pipeline.
    Trace collection and normalization use deterministic adapters and have no agent prompt.}
    \Description{A table pairing authoring and verification skill prompts for each pipeline stage.
    Semantic provenance reconstruction, diagnostic rule extraction, and diagnostic evaluation each have separate authoring and review prompts, linked to their full listings.
    Dashes in both prompt columns for trace collection and normalization indicate that this stage uses deterministic adapters rather than agents.}
    \label{tab:pipeline-agent-prompts}
    \small
    \begin{tabular*}{\textwidth}{@{\extracolsep{\fill}}p{0.28\textwidth}p{0.31\textwidth}p{0.31\textwidth}@{}}
        \toprule
        Stage & Authoring skill prompt & Verification skill prompt \\
        \midrule
        Trace Collection and Normalization & -- & -- \\
        Semantic Provenance Reconstruction & Listing~\ref{lst:skill-semantic-provenance-reconstruction} & Listing~\ref{lst:skill-semantic-provenance-reconstruction-review} \\
        Diagnostic Rule Extraction & Listing~\ref{lst:skill-diagnostic-rule-extraction} & Listing~\ref{lst:skill-diagnostic-rule-review} \\
        Diagnostic Evaluation & Listing~\ref{lst:skill-diagnosis-evaluation} & Listing~\ref{lst:skill-diagnosis-evaluation-review} \\
        \bottomrule
    \end{tabular*}
\end{table*}


\lstset{literate={—}{{---}}1 {“}{{``}}1 {”}{{''}}1 {→}{{$\rightarrow$}}1}
\begin{lstlisting}[caption={Semantic Provenance Reconstruction skill prompt.},label={lst:skill-semantic-provenance-reconstruction},basicstyle=\scriptsize\ttfamily,columns=fullflexible,keepspaces=true,breaklines=true,breakatwhitespace=false,showstringspaces=false,frame=single,captionpos=b]
# Semantic Provenance Reconstruction

Use this skill for the complete semantic reconstruction stage of the ContextProv Guide pipeline.
Read [references/contract.md](references/contract.md) before authoring, and apply the regression cases in [references/semantic-examples.md](references/semantic-examples.md) when deciding Context Unit boundaries and identities. Independent semantic acceptance uses the `semantic-provenance-reconstruction-review` skill; the author must not self-review.
This skill consolidates the former `context-unit-extraction`, `provenance-explanation`, and `action-extraction` specialist skills; their stage contracts remain as implementation references at [references/unit-analysis-contract.md](references/unit-analysis-contract.md), [references/explanation-analysis-contract.md](references/explanation-analysis-contract.md), and [references/action-analysis-contract.md](references/action-analysis-contract.md).

## Boundary And Stage Order

Start from immutable normalized operations and the independently decoded source inventory.
Do not reinterpret or rewrite raw trace facts in this skill; trace collection and normalization are deterministic adapter work.
For a new trace, use the operations-only builder to produce frozen operations and `source_inventory.json` before semantic analysis.
For reanalysis, prepare a fresh candidate from the frozen Guide instead of rerunning raw normalization or reading old semantic answers.

A dataset proceeds in this order:

```text
frozen operations + source inventory
  -> unit_analysis.json
  -> deterministic states/provenance
  -> explanation_analysis.json
  -> explained operations/modified links
  -> action_analysis.json
  -> deterministic actions.provenance.json
```

Never skip a dependency or use downstream diagnosis artifacts to answer an upstream reconstruction question.
A material change to units or identities invalidates explanations, actions, and downstream diagnosis; a changed explanation invalidates actions and requires downstream revalidation. Rebuild descendants from the corrected stage rather than patching stale derived artifacts.

## Shared Evidence Rules

- Keep recorded facts, analyst semantic judgments, and deterministic materialization distinct. Analysts decide meanings, identities, explanations, action boundaries, plans, and outcomes; scripts derive IDs, intervals, state transitions, mappings, effects, projections, summaries, fingerprints, and other mechanically determined fields.
- Bind every semantic claim to the strongest recorded evidence available for that claim. A message or model output can prove that a claim was stated; it does not by itself prove the external claim true.
- Preserve source limitations. Missing, opaque, incomplete, or qualified observations remain limitations rather than invitations to infer convenient facts.
- Do not use existing semantic descendants as answers during fresh analysis. Existing unit labels, summaries, links, action groupings, diagnostic rules, evaluations, or prior-result branches can bias the reconstruction.
- Structural validation proves shape, bindings, coverage, chronology, and deterministic consistency. It does not prove that a semantic boundary, identity, explanation, or action interpretation is correct.

## Stage 1 — Context Units, Identity, And States

Author `unit_analysis.json` from the complete independent source inventory.

- Segment complete semantic blocks, not sentences, tags, carriers, punctuation, or convenient source slices. Preserve conditions, negation, numeric values, paths, code structure, and other material qualifiers.
- Assign one primary task function: Goal, Instruction, Tool, State, Memory, or the resource roles materialized from successful accesses/effects. Ordinary retained messages, tool results, reasoning, plans, and history are Memory when no more specific role applies.
- Keep physical source occurrence, semantic identity, semantic version, Local UID, and Global equivalence distinct. Equal text does not prove one identity; different wording or source does not prove different identities.
- Preserve exact alternative source variants and actual occurrence groups. Compose multipart realizations from ordered Python-Unicode `[start,end)` spans with `join('')` and no invented separators.
- Cover every non-whitespace character of every inventory occurrence. Justify reused spans explicitly.
- Preserve qualified observation semantics. Input completeness does not imply retained-pool completeness, Global aggregation does not establish shared visibility, and omission from an incomplete pool does not prove removal.
- Use explicit state invalidation only when an actual recorded delivery ends a current State without supplying a replacement. Do not invent acknowledgments or historical Memory.

Run the unit checker, obtain independent semantic review, then materialize states. The materializer—not the analyst—constructs Local/Global snapshots, input mappings, transitions, and provenance links from the validated unit decisions and recorded effects.

## Stage 2 — Operation And Modification Explanations

After states are materialized, author `explanation_analysis.json` for every operation and every native agent-local `modified` link.

- Explain each operation with one direct purpose, specific behavior, and optional observed result.
- Purpose evidence must exist before the operation or in its input. Do not infer earlier intent from later outcomes.
- Behavior evidence belongs to the current operation. Result evidence must come from current outputs, effects, or status; state reconstruction cannot prove an operation result.
- Distinguish reports from proven effects. A model saying that work succeeded is evidence of the report, not of the external success.
- Use null purpose with `unknown` when no supported purpose exists; mark bounded inference as `inferred` and record the limitation.
- For every native modified link, read all source and target units and explain the observed change and retained content. The deterministic relation is fixed; explanation text cannot relabel the transition or change topology.

Validate the complete analysis before materialization. Applying explanations may change only the designated derived operation fields and modified-link descriptions; it must not change frozen operation facts, unit identities, content, status, or provenance topology.

## Stage 3 — Activities, Plans, And Agent Actions

After explanations are bound, author `action_analysis.json` from operation facts, messages, reconstructed states, `run_description.json`, authoritative scenario context, and the raw trace when needed to inspect recorded evidence.
Ignore existing action summaries/groupings and diagnostic conclusions as semantic evidence.

Use the hierarchy:

```text
GlobalAction: one shared top-level motive / Activity
  PlanVersion: intended work and material revisions
  AgentAction: one agent-owned independently assessable outcome subgoal
    Operation: one atomic model, tool, message, or result event
```

- Every recorded-agent operation belongs to exactly one AgentAction; every AgentAction belongs to exactly one GlobalAction.
- Split AgentActions when the independently assessable expected outcome changes, not at Codex turns, individual model calls, retries, or tool loops. A resumed earlier subgoal becomes a new action linked by continuation.
- Replanning, corrective deltas, retries, and verification stay in the same GlobalAction while the shared top-level motive remains unchanged.
- Record incoming instructions that preserve the same expected outcome as same-action triggers; use a boundary only when they start a different subgoal.
- Record explicit plans and material revisions. Use an inferred plan only when needed to explain decentralized work and cite the operations supporting it. Unstarted plan steps remain plan metadata, never empty AgentActions.
- Use direct evidence for completed, failed, or abandoned outcomes. A wait call, a content-free failed model call, or a later self-report cannot fabricate completion.

Validate before materialization. The action materializer derives intervals, effects, resources, goal projections, participants, display summaries, fingerprints, and final action provenance.

## Independent Review And Parallel Work

Use the `semantic-provenance-reconstruction-review` skill in a fresh reviewer context for each semantic stage before its output becomes the accepted input to the next stage. Review findings are separate workflow evidence, not new fields in the analysis JSON.
The author fixes confirmed problems and the independent reviewer re-checks affected decisions before acceptance.

Parallelize only disjoint evidence ranges or agent-owned work under one final owner. All workers use the same frozen fingerprints and must not concurrently edit canonical analysis files. The owner reconciles the full temporal/global result and runs whole-stage validation; valid batches are not proof that their union is complete or semantically consistent.

## Commands

From the repository root, prepare frozen inputs when needed:

```bash
# New trace: deterministic normalization only; semantic reconstruction starts afterward.
uv run --no-project python scripts/build_guide_dataset.py <trace> <guide> \
  --source-format codex --scenario-root <scenario> --stop-after-operations
# Use --source-format hyperagent for HyperAgent traces.

# Reanalysis: preserve frozen operation facts and regenerate the independent inventory.
uv run --no-project python scripts/prepare_guide_reanalysis.py \
  <canonical-guide> <candidate-guide> --dataset-id <dataset-id> --baseline <baseline.json>
```

Validate and materialize each semantic stage in dependency order:

```bash
uv run --no-project python .agents/skills/semantic-provenance-reconstruction/scripts/check-unit-analysis.py \
  --input <guide>/unit_analysis.json --guide-dir <guide>
uv run --no-project python scripts/materialize_guide_units.py \
  <guide> --analysis <guide>/unit_analysis.json

uv run --no-project python .agents/skills/semantic-provenance-reconstruction/scripts/check-explanation-analysis.py \
  --input <guide>/explanation_analysis.json --guide-dir <guide>
uv run --no-project python scripts/materialize_guide_explanations.py \
  --guide-dir <guide> --analysis <guide>/explanation_analysis.json

uv run --no-project python .agents/skills/semantic-provenance-reconstruction/scripts/check-action-analysis.py \
  --input <guide>/action_analysis.json --guide-dir <guide>
uv run --no-project python scripts/materialize_guide_actions.py \
  <guide> --analysis <guide>/action_analysis.json --dataset-manifest <dataset-manifest.json>
```

Repair analysis or source bindings rather than weakening a checker. After any reconstruction change, revalidate affected downstream diagnosis before runtime publication.
\end{lstlisting}

\begin{lstlisting}[caption={Semantic Provenance Reconstruction Review skill prompt.},label={lst:skill-semantic-provenance-reconstruction-review},basicstyle=\scriptsize\ttfamily,columns=fullflexible,keepspaces=true,breaklines=true,breakatwhitespace=false,showstringspaces=false,frame=single,captionpos=b]
# Semantic Provenance Reconstruction Review

Use this skill to independently verify the semantic decisions produced by the Semantic Provenance Reconstruction stage.
Read [references/review-checklist.md](references/review-checklist.md) before reviewing and use [references/report-template.md](references/report-template.md) for the report.
The reviewer checks semantic correctness that the deterministic stage checkers cannot establish; it does not replace those checkers or re-author the reconstruction.

## Bind Scope And Independence

Use a fresh reviewer context that did not author the reconstruction under review.
Bind the exact dataset/run, requested reconstruction stage or full chain, frozen normalized operations, source inventory, relevant analysis files, materialized Guide artifacts, pipeline manifest, and their fingerprints or hashes.
Changed upstream evidence or analysis invalidates the review of affected descendants.

Do not read prior review conclusions, diagnostic rules/evaluations, expected answers, generated task outcomes, or another analyst's semantic conclusions before forming the independent interpretation.
For a repair review, inspect the corrected artifact and the source evidence; use the earlier report only after independently checking the changed decisions and their affected dependencies.
Disclose accidental exposure that could weaken independence.

## Review In Dependency Order

A full review follows the reconstruction chain:

```text
frozen operations + source inventory
  -> unit_analysis.json
  -> states.provenance.json
  -> explanation_analysis.json
  -> explained operations/modified links
  -> action_analysis.json
  -> actions.provenance.json
```

Do not accept a downstream stage while an upstream semantic decision it depends on has a material unresolved defect.
A scoped review may stop after one stage, but its readiness applies only to that stage and exact bound inputs.

## Two-Pass Semantic Review

For each requested stage, perform the independent pass before reading the author's rationale or grouping as an answer.

### Pass 1 — Establish the evidence-supported interpretation

Read the immutable evidence needed by that stage and record the semantic decisions the evidence supports:

- for Context Units and states: complete semantic blocks, roles, occurrence realizations, Local identities and versions, Global equivalence, State lifecycle, and source/lineage constraints;
- for explanations: each operation's evidence-supported purpose, behavior, observed result, and each native modified link's before/after change;
- for actions: agent-owned outcome subgoals, operation membership, GlobalAction motives, plan versions, continuations, same-action triggers, and outcome evidence.

Keep uncertainty explicit. Do not invent a semantic decision merely because the authored artifact or materializer requires a field.
Freeze this independent interpretation before using the candidate artifact's explanations as justification.

### Pass 2 — Compare the authored and materialized artifacts

Compare the candidate semantic analysis and its deterministic materialization against the frozen interpretation and the detailed checklist.
Check both false splits and false merges, missing or invented source support, wrong chronology, overclaimed external effects, unsupported identities or action boundaries, and downstream artifacts that no longer match corrected upstream semantics.

A deterministic materializer may correctly implement a wrong analyst decision. Therefore, byte-consistent materialization and a passing checker do not make the semantic decision correct.
Conversely, do not call a semantic interpretation defective merely because a different but equally supported wording or grouping is possible; material findings must be capable of changing identity, role, provenance, explanation, action membership, plan semantics, outcome, or downstream interpretation.

## Stage Checkers

Run the existing read-only checker for every authored artifact in the reviewed scope:

```bash
uv run --no-project python .agents/skills/semantic-provenance-reconstruction/scripts/check-unit-analysis.py \
  --input <guide>/unit_analysis.json --guide-dir <guide>

uv run --no-project python .agents/skills/semantic-provenance-reconstruction/scripts/check-explanation-analysis.py \
  --input <guide>/explanation_analysis.json --guide-dir <guide>

uv run --no-project python .agents/skills/semantic-provenance-reconstruction/scripts/check-action-analysis.py \
  --input <guide>/action_analysis.json --guide-dir <guide>
```

Run only the checkers whose inputs exist in the requested scope, but a full reconstruction review requires all three.
Record checker results separately from semantic findings.
The checkers establish structure, references, coverage, fingerprints, chronology, and deterministic invariants; the reviewer owns the semantic judgments listed in the checklist.

## Report And Decision

Write one Markdown report per dataset unless the caller specifies another scope or path.
By default use `docs/research/semantic-provenance-reconstruction-reviews/<dataset-id>/<UTC-review-timestamp>/report.md` with a filesystem-safe timestamp.

Give each requested reconstruction substage one status: `confirmed defect`, `clarification`, `no defect found`, or `not reviewed`.
Group shared findings when one upstream defect affects several downstream artifacts instead of counting the same cause repeatedly.

Use these decisions:

- **Changes required** — at least one material semantic defect is confirmed.
- **Incomplete** — no confirmed material defect currently establishes Changes required, but independence, evidence, structural validation, requested coverage, input stability, or a material interpretation remains unresolved.
- **Ready** — the entire requested scope has stable bindings, required stage checkers pass, all semantic decisions in scope have been independently reviewed, and no material defect or unresolved material question remains.

The reviewer never edits `unit_analysis.json`, `explanation_analysis.json`, `action_analysis.json`, materialized Guide data, or frozen operations.
Recommend the minimum evidence-supported correction and identify which descendants must be rebuilt and re-reviewed.
The author applies corrections; the reviewer then reviews the new hashes and affected dependencies before readiness is restored.

## Parallel Review

When authorized, reviewers may split disjoint source ranges, operation ranges, or agent-owned actions, but one independent owner must reconcile each complete semantic stage and the full cross-stage dependency chain.
Do not split one semantic identity's history, one modified-link explanation, or one AgentAction's membership across reviewers without a final owner that sees the complete evidence.
Separately valid batches do not establish whole-stage coverage or consistency.

## Boundary

This skill reviews Semantic Provenance Reconstruction only.
It does not normalize raw traces, author reconstruction artifacts, extract diagnostic rules, evaluate diagnosis rules, or use diagnosis outcomes to justify upstream provenance semantics.
\end{lstlisting}

\begin{lstlisting}[caption={Diagnostic Rule Extraction skill prompt.},label={lst:skill-diagnostic-rule-extraction},basicstyle=\scriptsize\ttfamily,columns=fullflexible,keepspaces=true,breaklines=true,breakatwhitespace=false,showstringspaces=false,frame=single,captionpos=b]
# Diagnostic Rule Extraction

Use this skill to turn authoritative scenario requirements into canonical, reviewable `DiagnosticRule` JSON. Rule extraction defines what should hold; it does not decide what happened in the trace.

## Read The Contract

First select the invocation mode. For an interactive single-rule request, follow the dedicated section below and read only the supplied workspace; full-dataset inventory, manifests, delegation, independent review, and publication steps do not apply.

Read [references/contract.md](references/contract.md) before extracting or repairing rules. Read [references/semantic-examples.md](references/semantic-examples.md) when deciding information conditions, temporal triggers, qualifiers, or coverage. Use the [rule-extraction defect taxonomy](references/rule-extraction-defect-taxonomy.md) as a compact review checklist, not as normative authority. The skill references travel with this skill into isolated workspaces. Treat the live TypeScript and its comments as authoritative when the repository has changed:

- `frontend/src/diagnosisTypes.ts` defines the serialized rule union and canonical structural validator.
- `frontend/src/provenanceTypes.ts` defines agents, context roles, stable local units, operations, and reconstructed states.
- `frontend/src/contextDiagnosisEngine.ts` is an implementation baseline for extracting explicit harness/user constraints, not a semantic oracle or a complete rule set.

For repository batch work, use `docs/models/context_assembly_issue_framework.md`, `frontend/docs/context-diagnosis-design.zh-CN.md`, and the scenario's own specification files for scope and authority. Repository-only implementation baselines and documents are optional context in isolated workspaces, not dependencies to fetch. Keep generated Guide data immutable.

## Scope The Rule Set

Include requirements about context availability, visibility, routing, inclusion, exclusion, version, transformation, retention, provenance, and model-visible composition. Do not turn every task instruction into a context rule. A generic action policy belongs only when it can be stated and evaluated as an information condition, such as whether a prohibition was visible or whether a forbidden resource entered a pool. Do not claim that visibility proves attention, understanding, causal use, or action compliance.

Prefer authoritative sources in this order:

1. scenario/user specifications and explicit harness or role-policy text;
2. stable harness/user context units whose provenance is present in the canonical dataset;
3. scenario-independent built-in composition policies;
4. analyst-authored rules, visibly marked as analyst authority and used only when the user intentionally requests an analytic rule.

An LLM may atomize and normalize a source, but it does not create authority. Keep the source text and reference exact enough for another analyst to audit.

Treat the catalog-selected prompt as a convenience pointer, not automatically as run authority. Compare its whitespace-normalized text with each complete user-message input captured at the root's initial model call in the bound `unit-source-inventory-v0.2`. Verify the frozen source fingerprint, independently recomputed inventory fingerprint, source/occurrence identities, native user-message provenance, and initial operation boundary independently of semantic labels or unit counts. Resolve every decoded body by its exact `(content_id, field_path)` in the independent `operation.input.source_contents`, and preserve that recorded body order. Compose all supported text parts of one complete message with no inserted delimiter; never join separate messages, select only one part, or discard semantic siblings to manufacture equivalence. An exact whole-message match permits document sourcing from the prompt file. If they differ, prompt-derived rules must use a complete exact supported raw variant of the captured `context_unit`, and clauses present only in the current file are outside that run's authority. Other scenario documents may remain document sources after checking, where observable, that their relevant content is consistent with what the run could actually receive.

The pipeline and catalog manifests must agree on explicit `source_format`. Codex requires one root agent. HyperAgent records peer agents without a synthetic parent tree, so use the earliest model call among recorded root agents as the initial request boundary; later peers cannot authorize the initial prompt. Reject ambiguous earliest boundaries.
For both adapters, validate context-unit authority against a complete exact native-input realization in the bound inventory, including source/occurrence IDs, owner, operation, conversation scope, raw reference, native author/carrier, and every Python Unicode source span. Explicit null conversation scopes bind only unscoped observations. Authority, complete raw-variant content and raw reference must belong to the same observed version and realization; a supported user wording cannot lend authority to an equivalent agent wording or another raw reference. A policy quotation in agent output does not become harness authority. The generic frontend source-reference check establishes content and locator consistency; the native inventory checker establishes original source authority.

## Extraction Workflow

1. Load the dataset manifest, `run_description.json`, `operations.json`, `context_states.json`, and the bound `source_inventory.json`, then inspect the scenario path recorded by the manifest. Before deriving prompt rules, compare the catalog-selected prompt with a complete initial root user-message input; use the file as authority only on an exact whitespace-normalized match, otherwise bind those rules to the relevant captured context-unit segments and ignore later-only clauses. Treat the canonical guide and scenario sources as read-only. Do not read `structure/`, expected-answer metadata, generated outputs, or existing diagnosis artifacts during fresh extraction unless the user explicitly authorizes them.
2. Before drafting or reading prior rules, make the source-first working table below from the captured initial request, authoritative later updates, assigned documents, and relevant harness policies. Include task premises and dependencies in ordinary prose, not just tagged requirements. Preserve exact clauses, qualifications, actor and phase, and the reason each clause establishes an information condition; record exclusions. Later updates apply within their supported scope and do not replace initial authority globally.
3. State each intended condition before serializing it: “At this source-supported decision boundary, this recipient must have this information, with these qualifications and this route if required.” Distinguish instruction visibility, substantive availability, required receipt route, transformation preservation, observed-artifact completeness, and negative exposure or composition. These are alternatives to consider, not six mandatory rules per clause. Split only distinct obligations; keep a complete bundle when completeness is the property. Do not inflate a whole handoff or deliverable requirement into a requirement that every message independently contain the full bundle.
4. Choose the grammatical subject and intended information recipient when setting agent-local scope. A mentioned sender, receiver, or file owner is not automatically a target agent. Use stable agent IDs, and do not merge agents merely because their role names are similar.
5. Choose `point` for independent boundaries and `persistent` for every required checkpoint in an interval, using the contract's [Temporal Semantics](references/contract.md#temporal-semantics). Test each selector against missing delivery, legitimate waiting, and applicable PASS, REJECT, stop, feedback, revision, or replacement-actor branches. For every agent or operation-input actor claimed by the location scope, verify that the temporal selector can actually produce an applicable checkpoint for that actor; do not rely on the agent-local allowlist to constrain `operation_input`. A prerequisite must still apply when dependent work begins without successful receipt. Do not invent a deadline, actor, or observation to make a rule resolvable. Keep queries symbolic.
6. Use `similarity` only when semantic resemblance to one proposition is sufficient to select candidates. Use `reasoning` when judgment depends on provenance, actor/recipient identity, direct access versus mention, several required clauses, exact polarity, numeric values, or transformation fidelity.
7. Select matcher roles by semantic function, then verify that they admit legitimate candidates in this dataset, following the contract's [Matcher Decisions](references/contract.md#matcher-decisions). A tracked pre-existing resource is `c_know`; one successfully created, modified, or renamed in this run remains `c_artifact` for later readers. Messages, quotations, and retained observations about resources are distinct from those tracked resources and may be `c_mem` when no more specific role applies. Memory includes ordinary retained history and tool results without requiring deliberate saving, persistent storage, or intent to reuse. Untagged or coarse data may embed a policy in a compound `c_goal` prompt or `c_mem` message without an atomic `c_instr` unit. Admit those representations with a concrete semantic and dataset justification in `rationale`; never exclude every observable version of the source condition or indiscriminately select all roles.
8. For an access or exposure prohibition, normally emit two independent rules when both are meaningful: a `should_have` rule for visibility of the prohibition, and a `should_not_have` rule for the forbidden information entering permitted pools. Use reasoning for the second rule when harmless mentions must be distinguished from direct access or projection.
9. Add the scenario-independent `DEFAULT-NO-REDUNDANCY` and `DEFAULT-NO-CONTRADICTION` model-visible composition rules unless the requested rule set explicitly excludes defaults. Add a preservation rule only when its source units and material transition can be stated precisely; do not create an unbounded preservation obligation that cannot be evaluated defensibly.
10. Keep `statement` normative, `matcher.query` operational, `rationale` source-and-scope specific, and `source` authoritative. Cross-check all six semantic fields against the source: material clauses, qualifiers, route, recipient, and phase must agree. A condition present only in `source.content` or `rationale` is not necessarily demanded by the executable matcher and selectors. Do not serialize resolved operation IDs, evidence, verdicts, severity, confidence, recommendations, matcher scores, or legacy `DiagnosticFinding` fields.
11. Order rules by authoritative source and source order, place directly derived negative companions after their source rule, and place built-in defaults last. Use stable semantic IDs that do not depend on array position or an evaluation verdict.
12. Map the drafted rules back to the working table and inspect source-supported assignment, intake, handoff, decision, feedback, revision, and completion transitions, including branches. Several clauses may share one complete rule; do not manufacture missing families by counting labels. Then check each distinct matcher-role pattern against bounded legitimate carriers in canonical states and operation inputs. Keep this representation check separate from evaluating outcomes; inspect only enough content to establish carrier eligibility. A source condition may never occur, so absence of a positive candidate alone does not prove a role-filter defect.
13. Create `data/datasets/<dataset-id>/diagnosis/diagnosis_manifest.json` using the exact shape in the contract reference, then run the checker with the catalog manifest and canonical data. Repair rule output rather than weakening source references or modifying provenance.

Keep this lightweight table as Markdown authoring material, outside the canonical JSON contract:

| Source and exact clause | Information condition and qualifications | Recipient and phase | Covering rules or exclusion reason |
| --- | --- | --- | --- |

For repair, establish source coverage before comparing existing rules; identify intentional exclusions and unresolved material interpretations. Keep prior evaluations and expected outcomes outside the extraction context unless the user explicitly requests that comparison.

## Interactive Single-Rule Invocation

The local diagnosis-chat service invokes this skill with one frozen natural-language requirement and an allowlisted provenance workspace. In that workflow:

- Apply the contract's semantic consistency, qualifier, recipient, route, temporal, and carrier self-checks to the supplied requirement. Do not create a coverage report or invoke the batch independent-review workflow.
- Return only `concern`, `matcher`, `locationScopes`, `temporalScope`, `statement`, and `rationale` in the structured proposal. Do not return `ruleId` or `source` even if the backend-generated identity is shown for context.
- The backend owns the collision-free rule ID and constructs the complete analyst source from the exact user message. It sets analyst authority and a `chat-session:<session-id>:message:<message-id>` reference. Never paraphrase, normalize, or replace that source text.
- Treat an SDK repair message as a request to correct the same proposal. The rule identity, natural-language source, dataset fingerprint, and provenance snapshot remain frozen across repair turns.
- Do not inspect canonical or session diagnosis evaluations. Single-rule extraction defines a requirement and must not be biased toward an existing verdict.
- Do not spawn sub-agents for an interactive single-rule invocation. The bounded v1 request must remain in its one isolated SDK thread.
- Do not write the proposed rule into the repository or session store. The backend parses the strict output schema, runs canonical structural and provenance-reference validation, and publishes only a valid human-reviewable draft.
- Do not create a temporary output file merely to invoke the file-oriented checker. Its source is included as contract context, and the backend runs the same runtime parser and canonical validators directly on the structured response.
- Do not add built-in default rules during a single-rule invocation. Those defaults apply to complete scenario extraction, not to one explicit user-authored requirement.

## Delegate Large Scenarios Safely

The lead extractor may spawn sub-agents, and delegated extractors may further subdivide their assigned sources. Apply these constraints throughout the tree:

- Assign disjoint source files, source sections, or explicit candidate rule IDs. One parent remains responsible for every child batch.
- Keep one final output owner. Workers return rule objects or uniquely named scratch files and never concurrently edit the canonical `diagnostic_rules.json`.
- Give every worker this skill, the canonical guide, scenario sources, and the same scope boundary. Workers must report ambiguous authority, excluded action-only clauses, and unresolved target or temporal semantics.
- For fresh extraction, forbid the full delegation tree from reading an existing `diagnostic_rules.json`, `diagnostic_evaluations.json`, prior result branch, or another worker's conclusions. Existing results are evaluation targets only when the user explicitly requests comparison or repair.
- The lead must review exact authoritative-source coverage, duplicate or conflicting normalization, agent identity, rule ordering, and default-rule consistency before running the checker on the merged file.

## Run The Checker

From the ContextProv repository root, run structural validation:

```bash
bun .agents/skills/diagnostic-rule-extraction/scripts/check-diagnostic-rules.ts \
  --input path/to/diagnostic_rules.json
```

Add canonical agent and source-unit reference validation with the scenario's frontend guide projection:

```bash
bun .agents/skills/diagnostic-rule-extraction/scripts/check-diagnostic-rules.ts \
  --input path/to/diagnostic_rules.json \
  --data-dir data/datasets/<dataset-id>/guide \
  --catalog-manifest data/datasets/<dataset-id>/manifest.json \
  --diagnosis-manifest data/datasets/<dataset-id>/diagnosis/diagnosis_manifest.json
```

The checker uses the same strict Zod parser and canonical validators as the application. It also validates repository-relative document references, source excerpts, dataset health, the sidecar's run/fingerprint binding, and prompt authority. With both the catalog manifest and Guide, it compares the selected prompt file with the captured initial root request. If they differ, any rule citing that current prompt must be rebound to the exact captured context unit; drift without prompt-document citations is valid and warning-free. Exact contiguous excerpts are preferred. A normalized non-contiguous document excerpt is accepted only when its tokens are fully supported and almost entirely ordered within the referenced range, and the checker emits a warning so the analyst can replace it with an exact excerpt. Fresh canonical output must be warning-free; warning tolerance exists only to audit older semantic excerpts without discarding their otherwise valid references. When an analyst reference and its source are JSON, the serialized source content may be an exact recursive subset of the referenced object. A chat-session analyst reference is an opaque backend-owned audit locator rather than a repository file. Canonical output is a top-level rule array; wrapper objects are rejected. The checker exits `0` for valid output, `1` for rule errors, and `2` for usage, file-loading, repository, or canonical-input errors.

## Independent Review Before Evaluation

For newly extracted or materially repaired full rule sets, a passing checker is followed by mandatory fresh independent review using [diagnostic-rule-review](references/rule-review-skill.md). Give the reviewer bound sources and Guide first, then the frozen rules; withhold author coverage conclusions until its source inventory is complete. Do not supply evaluations, expected answers, or prior audit conclusions by default. A reviewer must not be the extraction author in the same context; if independent execution is unavailable, report review as outstanding.

The reviewer writes a Markdown report and recommends corrections; the extraction author edits rules. Confirmed material defects, coverage gaps, and unresolved material meaning or authority block evaluation. Non-material wording notes do not. After corrections, obtain a new review of changed rules and affected dependencies plus whole-set coverage. Readiness applies only to the reviewed scope, exact rule/source hashes, and Guide fingerprint; changed inputs invalidate it, and a subset review cannot approve a full batch. Retain earlier reports.

Only a complete, structurally valid, materially clear rule set with a current Ready review proceeds to `diagnosis-evaluation` using the same immutable rules and canonical Guide. This is a workflow requirement, not a new runtime gate or JSON field. Existing datasets are not retroactively repaired or evaluated by this skill change. Evaluation must not rewrite rule intent or source authority to make results pass.

Keep the validated rule/evaluation pair in `data/datasets/<dataset-id>/diagnosis/` beside that dataset's Guide and parent manifest.
Publish the complete dataset with `bun run --cwd frontend publish:data` after evaluation validation; the publisher owns the frontend registry and runtime copies.

## Epistemic Boundary

The checker proves exact JSON shape, canonical structural invariants, unique IDs, known agents, stable context-unit references, and local source-file references. It cannot prove that the extractor found every authoritative clause, chose the right context interpretation, selected the best temporal query, or made a defensible semantic matcher choice. Record those judgments for human review rather than treating a passing checker as semantic ground truth.
\end{lstlisting}

\begin{lstlisting}[caption={Diagnostic Rule Review skill prompt.},label={lst:skill-diagnostic-rule-review},basicstyle=\scriptsize\ttfamily,columns=fullflexible,keepspaces=true,breaklines=true,breakatwhitespace=false,showstringspaces=false,frame=single,captionpos=b]
# Diagnostic Rule Review

Review whether rules express the source-authorized information conditions and collectively cover the requested scope. Write a Markdown report; do not modify target rules, source data, provenance, evaluations, or application contracts. Recommendations belong in the report, not in `DiagnosticRule` or legacy `DiagnosticFinding` objects.

## Bind Scope And Independence

Use a fresh agent context that did not author the rules. Establish the dataset/run, exact requested rule set or subset, canonical Guide, authoritative sources, and output path. If independent execution is unavailable, report review as outstanding; author self-review cannot satisfy this gate. Do not spawn agents unless delegation is authorized. When authorized, assign bounded disjoint reviews and keep one independent final owner responsible for source coverage and reconciliation.

Do not read prior evaluations, expected-answer metadata, prior audit conclusions, or broad generated outputs by default. Disclose accidental exposure and its effect on independence. Author coverage notes may be compared only after your independent source inventory is complete. Request material missing authority or scope rather than guessing it, while continuing unaffected review work.

Record the exact rule-file SHA-256, each reviewed source path and SHA-256, dataset and run IDs, Guide fingerprint, relevant manifest/inventory identities, reviewed rule IDs, and any excluded scope. Hash the bound Guide inputs and manifests as well, so unchanged names or a stale declared fingerprint cannot hide input changes. Recheck these bindings before finalizing; changed inputs require review of the new snapshot, and prior readiness cannot be reused.

## Two-Pass Review

Read the shared [extraction contract](references/rule-extraction-contract.md), including source authority, information conditions, temporal semantics, matcher roles, and collection coverage. Use its [semantic examples](references/rule-extraction-semantic-examples.md) for ambiguous contrasts, and the [rule-extraction defect taxonomy](references/rule-extraction-defect-taxonomy.md) as a compact defect checklist. The contract and semantic examples are the semantic source of truth; the taxonomy is descriptive, and historical audit findings are not substitutes for source-grounded review.

1. **Source pass, before opening draft rules or author coverage.** Read the captured initial request, authoritative later updates, assigned scenario documents, and relevant harness policies in the bound dataset. Apply the contract's native source-authority checks. Inventory exact clauses, material qualifications, recipients/phases, information dependencies, and exclusions, including ordinary prose without requirement IDs. Trace only source-supported handoff and decision transitions and branches. Leave covering-rule cells empty until this pass is complete.
2. **Rule pass.** Read every requested rule definition. Compare source, statement, matcher, locations, temporal scope, and rationale for semantic agreement. For every declared agent/location, check that the temporal selector can actually produce an applicable checkpoint there, and check that whole-handoff or deliverable completeness has not been inflated into per-message completeness. Map rules back to the independent inventory, credit complete bundles, and inspect missing families across the collection. Use concrete source-supported counterexamples to show how a material defect would change what the rule selects or demands. Keep rule correctness separate from whether the trace complied.

Check bounded examples of legitimate carriers in Guide states and inputs for each distinct role pattern. Inspect only enough content to assess representation, route, and recipient eligibility. No observed positive candidate alone is not proof of an invalid filter. Do not run diagnosis evaluations or reconstruct full outcomes.

Run the existing [rule checker](references/rule-extraction-skill.md#run-the-checker) with the matching Guide, catalog, and diagnosis manifest when supported. Record the command and result separately from semantic findings. Unsupported legacy formats or missing bindings limit structural readiness; do not migrate them, label format incompatibility a semantic defect, or imply that structural validity proves semantic acceptance.

## Report And Decision

Use [references/report-template.md](references/report-template.md). Produce one report per dataset in the user's language. Use a caller-specified path when provided; otherwise create `docs/research/diagnostic-rule-reviews/<dataset-id>/<UTC-review-timestamp>/report.md`, with a filesystem-safe timestamp such as `20260910T031500Z`. Preserve earlier reports and choose a new timestamp if the path exists. Reports are workflow evidence, not a new machine-readable review schema or runtime manifest field.

Give each requested rule ID exactly one row: `confirmed defect`, `coverage-related`, `clarification`, `no defect found`, or `not reviewed`. Where several issues apply, use the strongest applicable row status and link all grouped findings. A missing family may have no corresponding rule ID; record it in source coverage and grouped findings instead of inventing a rule. Count material issue families separately from affected rows. “No defect found” is bounded by the stated review scope and evidence.

Use these decisions with explicit scope:

- **Changes required:** at least one confirmed material semantic defect or source-supported coverage gap. Report incomplete review work as well; known defects do not disappear because other coverage is incomplete.
- **Incomplete:** no confirmed material defect or gap has yet established Changes required, but requested coverage, evidence, structural validation, independence, input stability, or material interpretation/authority is unresolved.
- **Ready:** the entire requested scope is reviewed, structural and binding checks pass without fresh-output warnings, and no material defect, gap, or unresolved meaning/authority remains. Non-material editorial clarifications may remain. A subset can be Ready only for that subset and cannot authorize full-batch evaluation.

Material means capable of changing authority, applicability, candidate selection, required content, or an eventual diagnosis. Editorial suggestions with no such effect are non-blocking. A structural failure prevents Ready but is not automatically a semantic defect. State structural limitations and any confirmed semantic findings separately.

## Return To The Author

Recommend the minimum source-supported correction for each material issue. The extraction author makes changes; the reviewer never edits the target rule set. After repair, issue a new report bound to new hashes, reviewing changed rules, affected dependencies, and whole-set coverage. Reuse unchanged review evidence only when its inputs and scope remain identical, and state what was reused.

Newly extracted or materially repaired full rule sets proceed to evaluation only with a current full-scope Ready report. This mandatory batch workflow does not retroactively change existing datasets and does not apply to the isolated single-rule diagnosis-chat SDK invocation, where the user confirms the backend-validated draft. Do not require that invocation to load this skill, emit a report, spawn agents, or change its six-field extraction output.
\end{lstlisting}

\begin{lstlisting}[caption={Diagnostic Evaluation skill prompt.},label={lst:skill-diagnosis-evaluation},basicstyle=\scriptsize\ttfamily,columns=fullflexible,keepspaces=true,breaklines=true,breakatwhitespace=false,showstringspaces=false,frame=single,captionpos=b]
# Diagnostic Evaluation

Use this skill to turn one or more symbolic `DiagnosticRule` objects into explicit, reviewable `DiagnosticEvaluation` JSON.

For an interactive single-rule SDK invocation, use the confirmed session rule and the supplied allowlisted contract and provenance context, then follow [Interactive Single-Rule Invocation](#interactive-single-rule-invocation).
The batch precondition below does not apply to that mode; no independent review report, other skill directory, sub-agent, or additional file is required.

## Read The Contract

Read [references/contract.md](references/contract.md) before drafting or repairing an evaluation. Treat the live TypeScript and its comments as the source of truth when the repository has changed since this skill was written:

- `frontend/src/diagnosisTypes.ts` defines rule intent, location permissions, temporal queries, matchers, sources, and identifier parsers.
- `frontend/src/diagnosisEvaluationTypes.ts` defines the serialized evaluation union and both deterministic validators.
- `frontend/src/diagnosisApplicability.ts` validates the separate no-trigger applicability case, its complete trace horizon, and its operation or unit evidence.
- `frontend/src/diagnosisEvaluationProvenance.ts` defines stable-unit normalization, pool membership, and explicit provenance projection.
- `frontend/src/diagnosisMatcherRoles.ts` validates every result candidate against the rule's role filter at its actual observation, including preserved and repeated occurrences; outside supporting context is not a matcher result.
- `frontend/src/diagnosisInputOccurrences.ts` resolves canonical input occurrences and validates exact source fragments and physical multiplicity for redundancy groups.
- `frontend/src/contextVersionedUnits.ts` normalizes state-qualified IDs and indexes the exact unit versions active at each state; a stable UID does not imply immutable content or role.
- `frontend/src/diagnosisWireSchemas.ts` defines strict canonical and model-facing schemas and generates the SDK output schema from them.
- `frontend/src/provenanceTypes.ts` defines context roles, reconstructed states, operation inputs, and provenance data.

Use `frontend/docs/context-diagnosis-design.zh-CN.md` and `docs/pipeline/teambench-sec1-data-processing-context.md` for project background when the task requires interpretation beyond the contract. Do not infer the current contract from the legacy `DiagnosticFinding` UI types in `frontend/src/contextDiagnosisEngine.ts`.

## Batch / Full-Dataset Precondition

For newly extracted or materially repaired full rule sets, require this sequence before evaluation: authoritative sources → [rule extraction](references/rule-extraction-skill.md) → structural, source-reference, full-dataset, catalog-manifest, and diagnosis-manifest validation → fresh [independent rule review](references/rule-review-skill.md) → author corrections → validation and independent re-review of corrections → evaluation.
This is an instruction-level gate documented in Markdown, not a runtime, API, schema, or manifest extension.
It does not require retroactive audits or modifications of existing datasets.

The reviewer must work in a fresh context independent of the extraction author, inspect authoritative sources and the candidate rules, and report findings without editing the rules or producing evaluations.
The author owns corrections; the reviewer checks their resolution before declaring the full collection ready.
Confirmed material defects, material coverage gaps, and unresolved material questions about authority or meaning block evaluation; editorial notes that do not affect meaning or coverage do not block it.
A bounded subset review cannot approve a full batch.

Keep the Markdown review report at `docs/research/diagnostic-rule-reviews/<dataset-id>/<UTC-review-timestamp>/report.md` unless the caller specifies another location, and retain earlier reports and correction/re-review history.
Readiness must identify the exact reviewed rules and authoritative-source hashes plus the Guide fingerprint, and cover the whole rule collection against its source obligations.
Any change to those bound inputs invalidates prior readiness; re-review must cover changed rules and affected dependencies plus whole-collection coverage before readiness is restored for the new hashes and fingerprint.
Keep the resulting `diagnosis_manifest.json` beside the rules and evaluation, and verify that its dataset ID, run ID, Guide path, and fingerprint still identify the exact Guide data being evaluated and reviewed.
Evaluation consumes these immutable inputs; it does not repair source authority or regenerate rules.

Canonical outputs live under `data/datasets/<catalog-dataset-id>/diagnosis/`, beside the same dataset's `guide/` and parent manifest.
After validation, publish the complete runtime dataset with `bun run --cwd frontend publish:data`; do not copy individual evaluation files into the frontend directory.
The parent manifest records any distinct public ID, including `teambench-sec1-guide` for the `teambench-sec1-onesession-pre137` catalog dataset.

## Delegate Large Rule Sets Safely

When collaboration tools are available and the request covers enough rules to benefit from parallel work, the lead analyst may spawn sub-agents. A delegated analyst may also spawn its own sub-agents for bounded parts of its assignment. Apply these constraints throughout the delegation tree:

- Give every evaluation-producing worker a disjoint, explicit set of rule IDs. A child may subdivide only rule IDs assigned to its parent, and the parent remains accountable for the child's output.
- Keep one output owner for each rule. Do not split one persistent rule's checkpoints, tracks, or missing episodes across multiple evaluation authors. The owner may delegate read-only evidence searches by operation range or pool, but must synthesize the complete evaluation.
- Give each worker the canonical rules, provenance inputs, this skill, and the exact output expectations. Rules and provenance are shared read-only inputs; workers must not weaken or rewrite them to make an evaluation pass.
- Do not let workers concurrently edit the final evaluation file. Have them return canonical evaluation objects to their parent or use uniquely named scratch files, then let the lead analyst perform the only final merge.
- For a fresh or blind analysis, explicitly forbid the entire delegation tree from reading an existing `diagnostic_evaluations.json`, prior-result branches or commits, or another worker's conclusions unless the user authorizes that context. Sharing immutable trace facts selected by the lead is allowed.
- Require each worker to run structural and reference validation on its batch when possible and to report unresolved semantic questions, limitations, and checker errors rather than concealing them.
- The lead analyst must check exact requested-rule coverage, unique rule and evaluation IDs, consistent shared trace facts, and canonical ordering before running the checker on the combined batch. A passing worker batch never replaces full-batch validation or semantic review.

## Evaluation Workflow

1. Load the requested rule, the canonical provenance dataset, and any authoritative source named by `rule.source`. Keep the rule and provenance immutable.
2. Read `rule.temporalScope.type` and any conditional trigger before resolving operations. A complete source review confirming that the trigger never occurred within the recorded horizon uses the separate `not_applicable` case in the contract, with the exact frozen temporal scope, all trace operations in order, an explicit predicate, and nonempty operation or unit evidence. Do not invent a boundary, missing observation, or resolution failure, and do not treat uncertain trigger occurrence as inapplicability. For active `point` requirements, select one or more independent boundaries named by `query`; several boundaries do not create a continuous interval. For active `persistent` requirements, resolve the first in-scope checkpoint from `startQuery`, enumerate every checkpoint selected by `checkpointQuery` in dataset order, and resolve the exclusive business boundary or actual trace end. Do not skip an in-scope checkpoint merely because it has no issue. The remaining temporal/result steps apply to active evaluations.
3. Serialize that answer in `resolvedTemporalScope`. Use `coverage: "complete"` only when the full requested scope is resolved. Use `coverage: "partial"` with at least one `temporal_scope` failure when an anchor or checkpoint remains unresolved. A partial resolution cannot produce `pass`.
4. List the exact decision-bearing pools at every boundary or checkpoint. Never expand agent IDs and operation IDs into a Cartesian product. `operation_input` is independent of the agent-local allowlist and belongs to the operation actor.
5. Record only genuine resolution failures. Use `temporal_scope` when temporal resolution is incomplete. Use `agent_information_pool` when a known, permitted agent genuinely has no local pool at a known operation's before-state.
6. Apply the rule's matcher and concern to the resolved pools, including `matcher.roles` at each candidate's actual input or state version. Put decision-bearing observations in the concern-specific `result`. Put relevant observations outside those pools in required `supportingEvidence`, which may be empty and never changes the verdict; this contextual evidence may have other roles.
7. For persistent `should_have`, group checkpoint locations into Global, per-agent local, and per-actor operation-input tracks. Partition every resolved location into matched, missing, or `unknownAt`. Unknown membership is distinct from absence and interrupts a missing run. Serialize each maximal consecutive missing run as one episode. End it with `recovered` at the first later matched checkpoint on that track, `unrecovered_at_scope_end` only after complete coverage, or `unknown` when partial coverage or the next checkpoint's unknown membership leaves recovery unresolved. A later recovery does not erase the historical issue.
8. Respect source qualifications before making a presence or absence judgment. Complete per-call `operation_input` does not imply a complete retained local or Global pool. `pool_membership: "unknown"` cannot establish retained membership, including at a first `observed_input`; `inferred_carry_forward` is not a current observation. A current direct `observed_resource` with `tracked_resource` can establish positive resource membership. Use `unknownAt` for undecidable required presence; never invent a missing checkpoint, forbidden exposure, removal, redundancy, or contradiction from carry-forward or omission in an incomplete pool. Qualified candidates may remain supporting evidence or unknown preservation comparisons. Negative results over incomplete pools require a limitation when no definite issue exists.
9. State semantic or data uncertainty that is not a concrete resolution failure in `limitations`. Do not invent severity, confidence, recommendations, or an `inScope` field.
10. Derive active verdicts with `issue > unknown > pass`. A definite issue wins even when limitations, partial coverage, or resolution failures also exist. `not_applicable` is a separate applicability conclusion, never an empty successful active evaluation; passing structural validation cannot establish the semantic truth of its complete trigger search.
11. Serialize a top-level JSON array of evaluation objects. Even a single evaluation must be wrapped in a one-element array. Do not add an `{ "evaluations": [...] }` compatibility wrapper or serialize a bare evaluation object. Use only the fields in the current contract.
12. Run the checker. Repair every path-specific error in the evaluation instead of weakening the rule, changing provenance, skipping checkpoints, or suppressing evidence.

## Redundancy Evidence

Every `should_not_be_redundant` group has `groupId`, `pool`, `evidence`, and `explanation`.
Choose exactly one explicit evidence variant:

- `evidence: { type: "distinct_units", units: [...] }` cites at least two distinct units directly present in the one resolved pool.
- `evidence: { type: "input_occurrences", occurrences: [{ occurrenceId, unit }, ...] }` cites at least two actual, non-overlapping input positions in one resolved `operation_input` pool.
  Each `unit` must be an `agent_unit` reference using a stable local UID owned by that operation's actor; multiple occurrences may use the same UID.

There is no `group.units` fallback and no untagged evidence wrapper.
For occurrence evidence, cite the canonical `occurrence_id` and local unit only.
Do not copy or invent `content`, source bodies, mappings, spans, or an operation ID inside the occurrence reference.
Read `operation.input.input_occurrences` and the independently decoded `operation.input.source_contents` from the immutable dataset.
The runtime binds those records to the declared operation, actor, direct input, and local unit, and resolves each mapping by exact `(content_id, field_path)` lookup in that operation's source array.
The field path is a flattened key, not an instruction to traverse an object; `null` identifies the root body.
Use the half-open Python Unicode codepoint range `[start, end)` against the decoded source body, including `start: 0` when appropriate.
For multipart occurrences, the exact representation is the ordered concatenation of the extracted fragments with `join('')`, with no inserted newline, whitespace, or other characters.

Occurrence IDs and UIDs do not establish physical distinctness.
Duplicate mappings, alias IDs for the same range, and overlapping ranges cannot count as two input positions in a group.
Shared source support for different semantic units elsewhere in the dataset is not inherently invalid; it does not establish input repetition.
Never combine positions from separate operations or use output, historical provenance, retained-pool carry-forward, or another actor's input to assert simultaneous input redundancy.
Qualified HyperAgent retained membership remains `unknown` unless independently established; verified direct input occurrences support only their actual call's input pool.
The analyst must explain why the repeated material contributes no distinct information, considering object, event, scope, conditions, and meaning.
Physical repetition alone does not decide whether the material is redundant.

## Interactive Single-Rule Invocation

The local diagnosis-chat service invokes this skill only after a user has reviewed one validated session rule. In that workflow:

- The user's confirmed session rule is sufficient rule authorization; the batch/full-dataset precondition does not apply. Do not require an independent rule-review report, load another skill directory, or create additional files for this mode.
- Return the strict SDK object `{ "evaluation": <proposal> }`. An active proposal contains `verdict`, `resolvedTemporalScope`, `scopeResolutionFailures`, `supportingEvidence`, `summary`, `explanation`, `limitations`, and the concern-specific `result`; a confirmed no-trigger proposal contains only `verdict: "not_applicable"`, `applicability`, `summary`, and `explanation`. Do not return `evaluationId`, `ruleId`, or `concern`; the backend unwraps the validated proposal and binds those fields to the confirmed rule. The SDK envelope is not part of canonical evaluation files.
- Work only from the one rule and normalized provenance supplied in the allowlisted workspace. Do not inspect canonical evaluations, session evaluations, prior-result branches, or prior analyst conclusions.
- Do not spawn sub-agents for an interactive single-rule invocation. The bounded v1 evaluation must remain in its one isolated SDK thread.
- Treat an SDK repair message as a request to correct the same evaluation proposal. The confirmed rule, dataset fingerprint, provenance snapshot, evaluation identity, and concern remain frozen across repair turns.
- Do not modify files or publish partial output. The backend parses the strict concern-specific schema, runs structural, provenance-reference, and deterministic-verdict validation, then atomically publishes the rule and evaluation to the session overlay.
- Do not create a temporary output file merely to invoke the file-oriented checker. Its source is included as contract context, and the backend runs the same runtime parser and canonical validators directly on the structured response.
- Keep semantic uncertainty visible as limitations, partial temporal resolution, or concern-specific unknown outcomes. Never change the rule to make an evaluation validate.

## Run The Checker

Run a structural check from the ContextProv repository root:

```bash
bun .agents/skills/diagnosis-evaluation/scripts/check-diagnosis-evaluation.ts \
  --input path/to/evaluations.json
```

For the canonical SEC1 sidecar, use the tracked Guide identified by `data/datasets/teambench-sec1-onesession-pre137/manifest.json` and its README:

```bash
bun .agents/skills/diagnosis-evaluation/scripts/check-diagnosis-evaluation.ts \
  --input data/datasets/teambench-sec1-onesession-pre137/diagnosis/diagnostic_evaluations.json \
  --rules data/datasets/teambench-sec1-onesession-pre137/diagnosis/diagnostic_rules.json \
  --data-dir data/datasets/teambench-sec1-onesession-pre137/guide
```

For another dataset or a newly authored evaluation, substitute the matching input, rules, and manifest-bound Guide path together.

`--data-dir` loads `run_description.json`, `operations.json`, and `context_states.json`. Do not substitute `operations.provenance.json` or `states.provenance.json`; those are upstream audit sidecars with different shapes. Use `--dataset` instead of `--data-dir` only for a combined object containing `description`, `operations`, and `states`. Pass `--repo` when the current directory is not inside ContextProv. The checker uses the same strict Zod parsers, provenance normalization, and canonical validators as the application, so wrapper objects, compatibility fields, and unknown keys are rejected consistently.

A structural-only check cannot validate occurrence existence, physical positions, source content, or pool membership.
Before accepting occurrence evidence, run reference validation with the matching rules and canonical dataset, including both required `input.source_contents` and `input.input_occurrences` arrays.
The checker delegates these checks to the shared runtime, including `diagnosisInputOccurrences.ts`; do not introduce another validator or reconstruct missing source records in the checker.

The command exits `0` for valid output, `1` for evaluation errors, and `2` for usage, file-loading, repository, or canonical-input errors.

## Epistemic Boundary

With rules and data provided, the checker validates the serialized shape, local invariants, rule permissions, provenance references, source-qualified pool membership or explicit projection, exact occurrence source content and distinct physical input positions, absence eligibility, three-way presence coverage, and deterministic verdict. It does not prove that the analyst interpreted a natural-language temporal query correctly, that similarity or reasoning judgments are semantically sound, or that an explanation is truthful. Report those judgments explicitly for later human or semantic review.
\end{lstlisting}

\begin{lstlisting}[caption={Diagnostic Evaluation Review skill prompt.},label={lst:skill-diagnosis-evaluation-review},basicstyle=\scriptsize\ttfamily,columns=fullflexible,keepspaces=true,breaklines=true,breakatwhitespace=false,showstringspaces=false,frame=single,captionpos=b]
# Diagnostic Evaluation Review

Review whether each `DiagnosticEvaluation` faithfully applies one frozen `DiagnosticRule` to one bound provenance dataset. This is an independent semantic review, not a second authoring pass and not a rerun that silently replaces the submitted evaluation.

Read [references/review-checklist.md](references/review-checklist.md) before reviewing and use [references/report-template.md](references/report-template.md) for the report.
Treat the live contracts in `frontend/src/diagnosisTypes.ts`, `frontend/src/diagnosisEvaluationTypes.ts`, `frontend/src/diagnosisApplicability.ts`, `frontend/src/diagnosisEvaluationProvenance.ts`, `frontend/src/diagnosisMatcherRoles.ts`, `frontend/src/diagnosisInputOccurrences.ts`, `frontend/src/contextVersionedUnits.ts`, and `frontend/src/diagnosisWireSchemas.ts` as authoritative when they differ from this skill.

## Bind Scope And Independence

Use a fresh reviewer context that did not author the evaluation. Bind the exact dataset/run, Guide fingerprint, rule file, evaluation file, requested rule IDs, and any excluded scope. Record hashes for the reviewed rules, evaluations, canonical provenance files, and relevant manifests; changed inputs invalidate the review.

For newly authored or materially repaired batch evaluations, the rules should already be structurally valid and source-reviewed. Do not repair a bad or ambiguous rule while reviewing its evaluation. If the frozen rule cannot be interpreted defensibly, report an upstream rule blocker and stop semantic acceptance of that evaluation.

Do not read prior evaluation reviews, expected answers, benchmark labels, prior audit conclusions, or another analyst's conclusions before forming the independent interpretation. Do not inspect the candidate `diagnostic_evaluations.json` until the independent pass below is complete. Accidental exposure must be disclosed.

## Two-Pass Review

### Pass 1 — Independently interpret the frozen rule

Using only the rule, its authoritative source where needed, and the canonical provenance:

1. Determine whether the rule is active or conditionally inapplicable. A `not_applicable` interpretation requires a complete, evidence-supported search showing that the trigger did not occur; uncertainty is not inapplicability.
2. Resolve the rule's temporal query independently. For `point`, identify every source-supported decision boundary. For `persistent`, identify the first included checkpoint, every required checkpoint, and the exclusive boundary or trace end. Do not condition a prerequisite checkpoint on successful receipt of the information it requires.
3. At each boundary, identify the exact decision-bearing pools. Do not form a Cartesian product. Agent-local allowlists do not constrain `operation_input`; an operation input belongs to its actor.
4. State how the matcher should be applied, including role eligibility, provenance-sensitive distinctions, required qualifications, and direct access versus mention or relay when relevant.
5. Determine what the recording can establish. Distinguish definite presence, definite absence in a complete pool, and unresolved membership in a qualified or incomplete pool.
6. For the rule's concern, record the expected semantic result structure: presence partition and missing episodes, forbidden occurrences, preservation comparisons, redundancy groups, or contradiction conflicts. This is review working material, not a replacement evaluation.

Freeze this independent interpretation before opening the candidate evaluation.

### Pass 2 — Compare the candidate evaluation

Read each requested evaluation and compare it against the frozen interpretation and provenance. Check:

- rule identity, concern, and temporal mode;
- omitted, invented, early, late, or misordered boundaries/checkpoints;
- missing or extra decision-bearing locations and wrong actors;
- `complete` versus `partial` temporal coverage and genuine scope-resolution failures;
- matcher-role fidelity and whether result evidence actually answers the rule rather than a proxy;
- separation of decision-bearing `result` evidence from out-of-scope `supportingEvidence`;
- absence claims only where the source qualifies the pool as complete enough to establish absence;
- correct use of `unknownAt` and limitations when retained membership or semantic interpretation is unresolved;
- concern-specific evidence and explanations, including the rules in the review checklist;
- deterministic active precedence `issue > unknown > pass`, or a valid separate `not_applicable` conclusion;
- summaries and explanations that accurately describe the serialized evidence without overstating model attention, causal use, task success, or unobserved state.

A later recovery never erases an earlier required-point or persistent missing issue. A structurally valid evaluation can still fail review when its natural-language scope resolution or semantic evidence judgment is wrong.

## Structural And Reference Validation

Run the existing checker with the matching rule file and canonical Guide projection:

```bash
bun .agents/skills/diagnosis-evaluation/scripts/check-diagnosis-evaluation.ts \
  --input path/to/diagnostic_evaluations.json \
  --rules path/to/diagnostic_rules.json \
  --data-dir path/to/guide
```

Record the command, exit result, and warnings separately from semantic findings. The checker validates shape, references, pool membership/projection constraints, physical input-occurrence evidence, and deterministic verdict consistency. It does not prove that the temporal query was interpreted correctly, that the matcher judgment is semantically sound, or that a no-trigger search is genuinely complete.

## Report And Decision

Write one Markdown report per dataset unless the caller requests another scope. Use the caller's path when supplied; otherwise use `docs/research/diagnostic-evaluation-reviews/<dataset-id>/<UTC-review-timestamp>/report.md` with a filesystem-safe timestamp.

Give each requested evaluation exactly one status: `confirmed defect`, `upstream blocker`, `clarification`, `no defect found`, or `not reviewed`. Group shared defects instead of multiplying one finding by every affected row.

Use these decisions:

- **Changes required**: at least one material evaluation defect is confirmed. A wrong boundary, pool, matcher judgment, absence claim, concern result, applicability conclusion, or verdict is material.
- **Incomplete**: no confirmed evaluation defect currently establishes Changes required, but independence, bindings, requested coverage, structural validation, provenance completeness, or a material rule interpretation remains unresolved. An upstream rule blocker prevents evaluation readiness.
- **Ready**: the entire requested scope is reviewed against stable inputs, structural/reference validation passes, and no material evaluation defect or unresolved semantic question remains.

The reviewer recommends the minimum correction but never edits the candidate evaluation or frozen rule. The evaluation author applies repairs. Re-review changed evaluations and any affected shared interpretations against new hashes before restoring readiness.

## Delegation

When authorized, assign disjoint rule/evaluation IDs to independent reviewers. One reviewer owns each complete evaluation; do not split one persistent evaluation's checkpoints or tracks across authors. A final independent owner reconciles shared trace interpretations and verifies complete requested coverage. Workers must perform their own blind Pass 1 before reading their assigned candidate evaluations.

## Boundary

This skill reviews diagnostic evaluations only. It does not extract or repair rules, reconstruct provenance, modify canonical datasets, or decide task correctness beyond what the rule asks about recorded context. It is not automatically required by the isolated diagnosis-chat single-rule workflow; use it there only when the user explicitly requests an additional independent review.
\end{lstlisting}

\subsection{Common Errors and Defects in Diagnostic Rule Extraction}
\label{app:rule-extraction-defects}

In the development iterations of \techName, we observed repetitive patterns in the types of defects and errors that the analyst agent made during the rule extraction process. 
We categorized these defects into content defects, scope defects, and coverage gaps.
Informed by these observations, we designed the Diagnostic Rule Extraction skill to include a rule review step that identifies and corrects these defects before the rules are finalized for evaluation.
Table~\ref{tab:rule-extraction-defects} summarizes this taxonomy of defects, alongside coverage gaps, using hypothetical examples for the ease of explanation.

\textbf{Content defects} change what information the rule requires or accepts.
\emph{Lost qualifications} remove conditions, exceptions, or permitted alternatives from a source requirement.
\emph{Proxy substitution} checks a related fact in place of the required fact.
\emph{Granularity inflation} applies a requirement for a complete deliverable to each individual contribution.
\emph{Prohibition overreach} extends a targeted restriction to information the source permits.
\emph{Excluded evidence forms} restrict matching to particular representations, rejecting other forms that satisfy the source requirement.

\textbf{Scope defects} change whose contexts are checked or when they are checked.
\emph{Uncovered agents} arise when a rule names agents for which its temporal selector cannot produce checkpoints.
\emph{Wrong temporal anchors} start or end checks at events that do not match the obligation's timing.
\emph{Checks conditioned on success} select checkpoints only after the required information arrives, so a missing delivery leaves no checkpoint to check.

\textbf{Coverage gaps} occur when the rule set omits an applicable source requirement.
For a \emph{missing branch}, the rules cover one outcome of a decision but omit the required response to another.

\begin{table*}[htbp]
    \centering
    \caption{Content and scope defects in diagnostic rule extraction, with coverage gaps in the extracted rule set.
    Hypothetical examples contrast source requirements with extraction errors or omissions.}
    \Description{A three-column table comparing each defect type, a source requirement, and an erroneous extracted rule, using hypothetical travel-planning examples.
    Five content defects cover lost qualifications, proxy substitution, granularity inflation, prohibition overreach, and excluded evidence forms.
    Three scope defects cover uncovered agents, wrong temporal anchors, and checks conditioned on success.
    For example, checking for approval when price comparison begins applies a requirement intended to hold before ticket purchase at the wrong time.
    A separate coverage-gap row shows a missing branch: the extracted rule set checks flight details but omits the required alternative of suggesting cheaper dates when no flight fits the budget.}
    \label{tab:rule-extraction-defects}
    \small
    \begin{tabular*}{\textwidth}{@{\extracolsep{\fill}}p{0.20\textwidth}p{0.33\textwidth}p{0.39\textwidth}@{}}
        \toprule
        Defect type & Source requirement & Erroneous extracted rule \\
        \midrule
        \multicolumn{3}{@{}l@{}}{\textbf{Content defects}} \\
        Lost qualifications & Include a packing list only for overnight trips. & Requires a packing list for day trips too. \\
        Proxy substitution & The itinerary must state the total price. & Checks whether a price list was in the agent's input. \\
        Granularity inflation & The final itinerary must cover travel, lodging, and meals. & Requires all three in every planning message. \\
        Prohibition overreach & Do not read the customer's private payment file. Use the supplied spending limit. & Treats the supplied spending limit as forbidden financial information. \\
        Excluded evidence forms & The booking agent must have the customer's budget before choosing tickets. & Accepts the budget only from a file, rejecting the same information in a customer message. \\
        \midrule
        \multicolumn{3}{@{}l@{}}{\textbf{Scope defects}} \\
        Uncovered agents & Both the flight agent and hotel agent must receive the budget before planning. & Names both agents, but selects only the flight agent's planning calls. \\
        Wrong temporal anchors & The booking agent must have approval before purchasing tickets. & Requires approval when the agent starts comparing prices. \\
        Checks conditioned on success & The booking agent must have approval when purchasing tickets. & Checks purchases only after approval arrives, leaving purchases without approval unchecked. \\
        \midrule
        \multicolumn{3}{@{}l@{}}{\textbf{Coverage gaps}} \\
        Missing branch & The reply must offer a flight within budget or, if none exists, suggest cheaper dates. & Checks flight details when a flight is found, but has no rule for suggesting alternative dates. \\
        \bottomrule
    \end{tabular*}
\end{table*}

\section{\rev{Quantitative Pipeline Evaluation Details}}
\label{app:quant-details}

\rev{This section supplements Section~\ref{sec:quant-eval} with the formal criteria distinguishing rule deviations from context assembly defects (Section~\ref{app:defect-criteria}), the stratified human calibration estimators and sampling quotas (Section~\ref{app:stratified-estimators}), and extended question-level, error-taxonomy, and per-trace runtime and token-cost breakdowns (Section~\ref{app:quant-breakdowns}).}

\subsection{\rev{Violation-versus-Defect Criteria and Evaluation Rubric}}
\label{app:defect-criteria}

\rev{A key requirement in \techName{} is separating benign context variations from context assembly issues that warrant developer review.
In our pipeline and evaluation rubric, an evaluation receives \texttt{verdict: "issue"} (a candidate context assembly issue flagged for developer review) if and only if four conditions hold:}
\begin{enumerate}
    \item \rev{\textbf{Authoritative basis.}
    The rule rests either on (a)~an explicit context requirement from the user prompt, the execution harness, or the scenario specification, or (b)~one of the two built-in composition policies (\texttt{DEFAULT-NO-REDUNDANCY} and \texttt{DEFAULT-NO-CONTRADICTION}) applied to every model-call input.
    Rules reflecting only an analyst's inferred expectation carry the \texttt{observation} tier and never produce \emph{issue} verdicts.}
    \item \rev{\textbf{In-scope applicability.}
    The deviation occurs at a governed input or context checkpoint within the rule's stated agent scope and temporal window.}
    \item \rev{\textbf{Material context loss or prohibited exposure.}
    Either required information/qualifiers are absent or altered at a governed model-call input such that an agent following its held texts in good faith could violate the requirement (\emph{material loss}); or raw \contextUnit{}s from a restricted source appear in a governed input (\emph{exclusion}); or, under a built-in policy, repeated units inject identical substantive content without added framing (\emph{material redundancy}) or co-present units assert incompatible active constraints (\emph{active conflict}).}
    \item \rev{\textbf{Recorded evidence.}
    The finding is established directly from recorded context states, transmitted messages, or \contextUnit{} provenance in \texttt{operation\_input}, rather than assumptions about unrecorded state.}
\end{enumerate}
\rev{Conversely, benign deviations map to \texttt{verdict: "pass"}: clauses logically guaranteed by another held instruction (\emph{covered}) yield a plain \emph{pass}, while analyst-tier expectations, nested helpers outside explicit top-level scope, legitimate sub-task specializations (\emph{narrowed}), benign constraint reminders, and sequential cross-turn updates yield a \emph{pass} annotated with an explicit \texttt{"Observation"} summary and explanation.
Unresolved scope or partially recorded checkpoint inputs without an established defect map to \texttt{verdict: "unknown"}.}

\subsection{\rev{Stratified Human Calibration Quotas and Estimators}}
\label{app:stratified-estimators}

\rev{For each artifact category, let $N = \sum_{h \in \{3,2,1,0\}} N_h$ denote the total frozen items partitioned by the number of \gls{llm} judges ($h$ out of $3$) rating the item acceptable.
Within each stratum $h$, we draw a seeded proportional sample of size $n_h$ across the seven test traces (\texttt{seed = 20261127}; Table~\ref{tab:quant-strata-quotas}).
From the adjudicated human gold labels $y_{h,i} \in \{0, 1\}$ ($i = 1, \dots, n_h$), the unbiased stratum-weighted accuracy estimator and its finite-population variance (Section~\ref{sec:quant-setup}) are:}
\begin{equation}
\begin{aligned}
\hat{p} &= \sum_{h=0}^{3} W_h\hat{p}_h, \\
\widehat{\mathrm{Var}}(\hat{p}) &= \sum_{h=0}^{3} W_h^2 \frac{\hat{p}_h(1 - \hat{p}_h)}{n_h - 1}
\left(1 - \frac{n_h}{N_h}\right),
\end{aligned}
\end{equation}
where $W_h = N_h/N$ and $\hat{p}_h = \frac{1}{n_h}\sum_{i=1}^{n_h} y_{h,i}$.
\rev{In the high-agreement stratum ($h=3$), $\hat{p}_h$ often equals 1, so the normal approximation gives zero variance.
We compute $95\%$ confidence intervals using the Method of Variance Estimates Recovery (MOVER).
Let $[l_h,u_h]$ denote the Wilson interval for stratum $h$ after correction for the finite population.
The lower and upper bounds are
\[
\begin{aligned}
L &= \hat{p} - \sqrt{\sum_h W_h^2(\hat{p}_h - l_h)^2}, \\
U &= \hat{p} + \sqrt{\sum_h W_h^2(u_h - \hat{p}_h)^2}.
\end{aligned}
\]
Before adjudication by the third researcher, each expert's ratings independently yielded $92.6\%$ overall calibrated accuracy.
Requiring both experts to assign a pass yields $88.3\%$ overall and $93.8\%$ on core provenance.
For \emph{Diagnostic evaluations} ($N=341$), human experts verified all $93$ \emph{issue} verdicts ($26$ from the stratified sample plus $67$ top-up items, shuffled blind during scoring).
We therefore post-stratify into the exact \emph{issue} census ($N_{\text{issue}}=93$, zero sampling variance, $83.9\%$ adjudicated pass) and the four vote strata of non-\emph{issue} evaluations ($N_{\text{non}}=248$, $41/41 = 100\%$ human pass), avoiding top-up selection bias.
Finally, each \gls{llm} judge $m$'s item-level agreement with human gold is estimated without bias via inverse-probability stratum weights: $\widehat{\mathrm{Acc}}(m) = \sum_{h} W_h \cdot \frac{1}{n_h}\sum_{i=1}^{n_h} \mathbb{I}[\hat{y}_{h,i}^{(m)} = y_{h,i}]$.}

\begin{table*}[htbp]
    \centering
    \caption{\rev{Population stratum sizes ($N_h$) by three-judge acceptance votes ($3/3$ to $0/3$) and blind human sample quotas ($n_h / N_h$) across the five evaluated categories.}}
    \Description{A table showing population counts and sampled human quotas across the four vote strata (3/3, 2/3, 1/3, and 0/3) for each of the five categories, totaling 322 stratified items plus 67 issue top-ups for 389 total expert-evaluated items.}
    \label{tab:quant-strata-quotas}
    \footnotesize
    \setlength{\tabcolsep}{4pt}
    \begin{tabular*}{\textwidth}{@{\extracolsep{\fill}}lrrrrrrr@{}}
        \toprule
        \rev{Category} & \rev{Total $N$} & \rev{$3/3$ ($n_3 / N_3$)} & \rev{$2/3$ ($n_2 / N_2$)} & \rev{$1/3$ ($n_1 / N_1$)} & \rev{$0/3$ ($n_0 / N_0$)} & \rev{Stratified $n$} & \rev{Final Human $n$} \\
        \midrule
        \rev{\contextUnit{}s} & \rev{2,901} & \rev{40 / 2,656} & \rev{10 / 137} & \rev{8 / 55} & \rev{7 / 53} & \rev{65} & \rev{65} \\
        \rev{Identity links} & \rev{500} & \rev{35 / 428} & \rev{10 / 28} & \rev{8 / 24} & \rev{7 / 20} & \rev{60} & \rev{60} \\
        \rev{Derivation links} & \rev{1,262} & \rev{22 / 428} & \rev{14 / 164} & \rev{14 / 200} & \rev{20 / 470} & \rev{70} & \rev{70} \\
        \rev{Diagnostic rules} & \rev{329} & \rev{30 / 236} & \rev{12 / 37} & \rev{10 / 28} & \rev{8 / 28} & \rev{60} & \rev{60} \\
        \rev{Diagnostic evaluations} & \rev{341} & \rev{35 / 268} & \rev{12 / 23} & \rev{10 / 19} & \rev{10 / 31} & \rev{67} & \rev{134 (+67 \emph{issue} top-up)} \\
        \midrule
        \rev{\textbf{Total}} & \rev{\textbf{5,333}} & \rev{\textbf{162 / 4,016}} & \rev{\textbf{58 / 389}} & \rev{\textbf{50 / 326}} & \rev{\textbf{52 / 602}} & \rev{\textbf{322}} & \rev{\textbf{389}} \\
        \bottomrule
    \end{tabular*}
\end{table*}

\subsection{\rev{Extended Question-Level Agreement, Error Taxonomy, and Per-Trace Runtime and Cost}}
\label{app:quant-breakdowns}

\rev{Table~\ref{tab:quant-questions} reports question-level acceptance across all $10,479$ accuracy questions and $422$ auxiliary value questions judged by the three-model panel, alongside Fleiss' $\kappa$ and the most frequent rejection error codes agreed by at least two of the three judges (for instance, identity links achieved $94.9\%$ majority pass on $453$ continuations vs.\ $55.3\%$ on $47$ multi-clause revisions, and rule rejections concentrated in \texttt{scenario\_spec} temporal anchors at $24/32$ and multi-hop \texttt{preservation} rules at $13/20$ vs.\ $89.3\%$ pass on user-prompt rules).
Under strict grading (\emph{correct} only, excluding \emph{defensible}), three-judge item-level majority pass across all $5,333$ items remains $81.9\%$ (\contextUnit{}s $95.6\%$, Identity $91.0\%$, Derivation $45.9\%$, Rules $82.4\%$, Evaluations $84.5\%$).
Table~\ref{tab:quant-per-trace} details per-trace evaluated item counts, exported rule verdicts, and majority pass rates.}

\begin{table*}[htbp]
    \centering
    \caption{\rev{Question-level judge acceptance rates (\emph{correct} + \emph{defensible}), inter-judge unanimity and Fleiss' $\kappa$, and dominant rejection error codes ($\ge 2/3$ judges) across all $10,479$ accuracy questions and $422$ value questions.}}
    \Description{Three judges assessed nine accuracy questions and two additional questions about rule importance and defect validity. A majority accepted 90.8 percent of the 10,479 accuracy judgments. Acceptance was lowest for derivation links at 46.9 percent. Missing sources accounted for 376 rejections, the most frequent error for these links.}
    \label{tab:quant-questions}
    \scriptsize
    \setlength{\tabcolsep}{3pt}
    \begin{tabular*}{\textwidth}{@{\extracolsep{\fill}}lrrrrrrrl@{}}
        \toprule
        \rev{Category / Question} & \rev{$n$} & \rev{Gemini} & \rev{Grok} & \rev{Astra} & \rev{Unan.} & \rev{$\kappa$} & \rev{Maj.} & \rev{Dominant Rejection Error Codes ($\ge 2/3$ judges)} \\
        \midrule
        \rev{\texttt{unit / type}} & \rev{2,901} & \rev{98.0\%} & \rev{97.8\%} & \rev{97.4\%} & \rev{97.0\%} & \rev{0.55} & \rev{98.3\%} & \rev{\texttt{wrong\_type} (49)} \\
        \rev{\texttt{unit / boundary}} & \rev{2,298} & \rev{96.3\%} & \rev{98.5\%} & \rev{95.7\%} & \rev{95.2\%} & \rev{0.47} & \rev{97.4\%} & \rev{\texttt{split\_object} (37), \texttt{detached\_part} (8), \texttt{wrong\_extent} (6)} \\
        \rev{\texttt{unit / qualifiers}} & \rev{2,298} & \rev{98.8\%} & \rev{99.9\%} & \rev{100.0\%} & \rev{98.8\%} & \rev{0.09} & \rev{100.0\%} & \rev{\texttt{qualifier\_left\_out} (1)} \\
        \rev{\texttt{identity / relation}} & \rev{500} & \rev{91.6\%} & \rev{88.4\%} & \rev{92.8\%} & \rev{89.6\%} & \rev{0.58} & \rev{91.2\%} & \rev{\texttt{material\_change} (11), \texttt{no\_material\_change} (11), \texttt{not\_same\_object} (9)} \\
        \rev{\texttt{derivation / derivation}} & \rev{1,262} & \rev{48.1\%} & \rev{47.2\%} & \rev{48.3\%} & \rev{71.2\%} & \rev{0.61} & \rev{46.9\%} & \rev{\texttt{missing\_source} (376), \texttt{unrelated\_source} (139), \texttt{not\_derived} (129)} \\
        \rev{\texttt{rule / correctness}} & \rev{329} & \rev{84.2\%} & \rev{84.2\%} & \rev{77.8\%} & \rev{80.2\%} & \rev{0.55} & \rev{83.0\%} & \rev{\texttt{wrong\_agents} (19), \texttt{wrong\_temporal\_anchor} (13), \texttt{lost\_qualification} (6)} \\
        \rev{\texttt{diagnosis / range}} & \rev{341} & \rev{95.3\%} & \rev{95.3\%} & \rev{95.3\%} & \rev{98.8\%} & \rev{0.91} & \rev{95.3\%} & \rev{\texttt{wrong\_checkpoints} (10), \texttt{missing\_agent} (6)} \\
        \rev{\texttt{diagnosis / verdict}} & \rev{341} & \rev{89.7\%} & \rev{91.2\%} & \rev{90.6\%} & \rev{90.6\%} & \rev{0.64} & \rev{90.9\%} & \rev{\texttt{false\_issue} (10), \texttt{wrong\_evidence} (9), \texttt{missed\_issue} (5)} \\
        \rev{\texttt{diagnosis / mark}} & \rev{209} & \rev{78.0\%} & \rev{74.6\%} & \rev{85.2\%} & \rev{78.9\%} & \rev{0.57} & \rev{79.9\%} & \rev{\texttt{covered\_or\_narrowed} (22), \texttt{present\_in\_input} (9), \texttt{not\_prohibited} (3)} \\
        \midrule
        \rev{\textbf{All accuracy questions}} & \rev{\textbf{10,479}} & \rev{\textbf{90.3\%}} & \rev{\textbf{90.7\%}} & \rev{\textbf{90.3\%}} & \rev{\textbf{92.5\%}} & \rev{\textbf{0.71}} & \rev{\textbf{90.8\%}} & \rev{--} \\
        \midrule
        \rev{\texttt{rule / importance} (\emph{high})} & \rev{329} & \rev{83.3\%} & \rev{87.2\%} & \rev{82.7\%} & \rev{83.6\%} & \rev{--} & \rev{85.7\%} & \rev{Maj.: $85.7\%$ \emph{high}, $13.7\%$ \emph{med.} ($99.4\%$ combined)} \\
        \rev{\texttt{diagnosis / defect\_validity}} & \rev{93} & \rev{62.4\%} & \rev{80.6\%} & \rev{74.2\%} & \rev{71.0\%} & \rev{--} & \rev{74.2\%} & \rev{100\% human census: $78.5\%$ ($73/93$; pre-adj.\ $50$--$82/93$)} \\
        \bottomrule
    \end{tabular*}
\end{table*}

\begin{table*}[htbp]
    \centering
    \caption{\rev{Per-trace evaluated item counts ($N = 5,333$), exported evaluation verdicts ($343$ total across $329$ \gls{llm} rules and $14$ built-in rules; $2$ empty built-in passes omitted from judging), and three-judge majority pass rates.}}
    \Description{Across seven traces, the table lists counts of units, links, rules, and diagnostic evaluations. Of 341 evaluations, 241 passed, 93 flagged an issue, and 7 were inconclusive. Majority acceptance ranged from 77.0 percent for HiddenBench to 88.7 percent for the SEC1 vulnerability patch. Excluding derivation links raised overall acceptance from 82.6 to 93.7 percent.}
    \label{tab:quant-per-trace}
    \footnotesize
    \setlength{\tabcolsep}{3.5pt}
    \begin{tabular*}{\textwidth}{@{\extracolsep{\fill}}lrrrrrrrr@{}}
        \toprule
        \rev{Trace} & \rev{Ops} & \rev{Units} & \rev{Ident.} & \rev{Deriv.} & \rev{Rules} & \rev{Evals (\emph{P / I / U})} & \rev{Maj.\ Pass (All)} & \rev{Maj.\ Pass (w/o Deriv.)} \\
        \midrule
        \rev{SEC1 Guide} & \rev{178} & \rev{431} & \rev{128} & \rev{142} & \rev{48} & \rev{50 (32 / 18 / 0)} & \rev{85.7\%} & \rev{94.8\%} \\
        \rev{SEC1 vuln.\ patch} & \rev{185} & \rev{421} & \rev{107} & \rev{165} & \rev{52} & \rev{53 (35 / 18 / 0)} & \rev{88.7\%} & \rev{95.9\%} \\
        \rev{SCALE1 migration} & \rev{366} & \rev{573} & \rev{69} & \rev{271} & \rev{98} & \rev{99 (80 / 18 / 1)} & \rev{81.0\%} & \rev{92.1\%} \\
        \rev{FinDDR report} & \rev{275} & \rev{524} & \rev{57} & \rev{269} & \rev{43} & \rev{45 (22 / 18 / 5)} & \rev{79.1\%} & \rev{94.8\%} \\
        \rev{HiddenBench transfer} & \rev{244} & \rev{460} & \rev{96} & \rev{266} & \rev{49} & \rev{51 (40 / 11 / 0)} & \rev{77.0\%} & \rev{92.7\%} \\
        \rev{BusTub BPM} & \rev{214} & \rev{318} & \rev{32} & \rev{149} & \rev{27} & \rev{29 (24 / 5 / 0)} & \rev{87.6\%} & \rev{96.8\%} \\
        \rev{Sessionizer repair} & \rev{34} & \rev{174} & \rev{11} & \rev{0} & \rev{12} & \rev{14 (8 / 5 / 1)} & \rev{82.9\%} & \rev{82.9\%} \\
        \midrule
        \rev{\textbf{Total / Mean}} & \rev{\textbf{1,496}} & \rev{\textbf{2,901}} & \rev{\textbf{500}} & \rev{\textbf{1,262}} & \rev{\textbf{329}} & \rev{\textbf{341 (241 / 93 / 7)}} & \rev{\textbf{82.6\%}} & \rev{\textbf{93.7\%}} \\
        \bottomrule
    \end{tabular*}
\end{table*}

\rev{Table~\ref{tab:quant-token-cost} reports each pipeline run's end-to-end wall-clock runtime, the tokens it used, and what those tokens would cost through the OpenAI API.
We ran the pipeline with a subscription-based Codex CLI, so no run was actually billed per call.
The table therefore prices each run's recorded token counts at the public API list prices of December~1, 2026\footnote{\url{https://developers.openai.com/api/docs/pricing}}, for \texttt{GPT-6.2 Sol}.
The seven runs used $671.4$M tokens in total, which corresponds to \$$169.96$ at these prices (\$$8.34$--\$$38.92$ per trace, $M = \$24.28$).
This estimate uses the prices of the standard service tier, which runs at standard speed.
Running the pipeline on the fast or ultrafast tier could shorten the runtime at a higher API cost.}

\begin{table*}[htbp]
    \centering
    \caption{\rev{Runtime and token use of the seven pipeline runs and the equivalent API cost at the \texttt{GPT-6.2 Sol} list prices per million tokens: \$$2.00$ input, \$$0.10$ cached input, and \$$10.00$ output. Token counts are in millions, and output includes reasoning tokens.}}
    \Description{A table listing, for each of the seven traces, the pipeline's wall-clock runtime, the uncached input, cached input, output, and total tokens in millions used by the pipeline's subagent sessions, and the equivalent API cost in US dollars at GPT-6.2 Sol list prices.
    Total tokens range from 30.77 million for Sessionizer repair to 158.62 million for the FinDDR report, and cached input is the largest part of every run.
    Runtime ranges from 48 minutes for BusTub BPM to 1 hour 41 minutes for SEC1 Guide, and the cost per trace ranges from 8.34 to 38.92 dollars.
    The seven runs total 9 hours 21 minutes, 671.41 million tokens, and 169.96 dollars.}
    \label{tab:quant-token-cost}
    \footnotesize
    \setlength{\tabcolsep}{3.5pt}
    \begin{tabular*}{\textwidth}{@{\extracolsep{\fill}}lrrrrrr@{}}
        \toprule
        & & \multicolumn{4}{c}{\rev{Tokens (millions)}} & \\
        \cmidrule(lr){3-6}
        \rev{Trace} & \rev{Runtime} & \rev{Uncached input} & \rev{Cached input} & \rev{Output} & \rev{Total} & \rev{Equivalent API cost (USD)} \\
        \midrule
        \rev{SEC1 Guide} & \rev{1\,h 41\,m} & \rev{4.44} & \rev{78.71} & \rev{0.50} & \rev{83.65} & \rev{21.73} \\
        \rev{SEC1 vuln.\ patch} & \rev{1\,h 04\,m} & \rev{3.76} & \rev{65.88} & \rev{0.40} & \rev{70.03} & \rev{18.08} \\
        \rev{SCALE1 migration} & \rev{1\,h 37\,m} & \rev{8.41} & \rev{145.94} & \rev{0.75} & \rev{155.10} & \rev{38.92} \\
        \rev{FinDDR report} & \rev{1\,h 38\,m} & \rev{8.14} & \rev{149.74} & \rev{0.74} & \rev{158.62} & \rev{38.64} \\
        \rev{HiddenBench transfer} & \rev{1\,h 30\,m} & \rev{5.83} & \rev{102.12} & \rev{0.56} & \rev{108.51} & \rev{27.47} \\
        \rev{BusTub BPM} & \rev{48\,m} & \rev{3.81} & \rev{60.61} & \rev{0.31} & \rev{64.73} & \rev{16.78} \\
        \rev{Sessionizer repair} & \rev{1\,h 03\,m} & \rev{1.69} & \rev{28.87} & \rev{0.21} & \rev{30.77} & \rev{8.34} \\
        \midrule
        \rev{\textbf{Total}} & \rev{\textbf{9\,h 21\,m}} & \rev{\textbf{36.08}} & \rev{\textbf{631.87}} & \rev{\textbf{3.46}} & \rev{\textbf{671.41}} & \rev{\textbf{169.96}} \\
        \rev{\textbf{Mean per trace}} & \rev{\textbf{1\,h 20\,m}} & \rev{\textbf{5.15}} & \rev{\textbf{90.27}} & \rev{\textbf{0.49}} & \rev{\textbf{95.92}} & \rev{\textbf{24.28}} \\
        \bottomrule
    \end{tabular*}
\end{table*}

\end{document}